\documentclass[10pt,aps,prd,groupedaddress,nofootinbib,floatfix]{revtex4-2}

\usepackage{amsmath,amssymb}
\usepackage{graphicx}

\usepackage{xcolor}
\usepackage[colorlinks=true, linkcolor=blue!50!black, citecolor=blue!50!black, urlcolor=blue!60!black]{hyperref}

\newcommand{\dd}{\mathrm d}
\newcommand{\Om}{\Omega_{d-1}}
\newcommand{\M}{\mathcal M}
\newcommand{\GeV}{\mathrm{GeV}}

\begin{document}

\title{Effects of Field-Space Geometry on Bubble Nucleation\\
in Cosmological Phase Transitions}

\author{He-Xu Zhang}\thanks{{\tt zhanghexu@ucas.ac.cn}}
\affiliation{School of Nuclear Science and Technology, University of Chinese Academy of Sciences, Beijing 101408, China}

\author{Mei Huang}\thanks{{\tt huangmei@ucas.ac.cn}}
\affiliation{School of Nuclear Science and Technology, University of Chinese Academy of Sciences, Beijing 101408, China}

\begin{abstract}

Calculations of bubble nucleation in multifield first-order phase transitions commonly assume canonical kinetic terms, although the underlying scalar field space can have nontrivial geometry.
We derive an exact expression for the response of the on-shell bounce action to variations of the field-space metric.
This response consists of a direct kinetic contribution governed by the tangential projection of the metric variation along the bounce trajectory and an indirect contribution arising from the metric dependence of the effective potential.
A covariant fluctuation analysis shows that positive field-space curvature can induce an additional negative mode in geodesic bounces and give rise to new branches of solutions with lower actions.
We demonstrate that the sign of the field-space curvature alone does not determine whether bubble nucleation is enhanced or suppressed.
At fixed effective potential, negative curvature lowers the bounce action in a phenomenological axion–dilaton model but raises it in the singlet-extended Standard Model (xSM) with a dimension-six derivative operator.
In the xSM, the indirect correction to the thermal bounce action can exceed the direct kinetic correction at temperatures relevant for nucleation.
For a benchmark near the percolation boundary, the direct kinetic correction alone prevents thermal percolation when the curvature is negative, whereas positive curvature enhances nucleation and reduces the degree of supercooling.
In the latter case, the combined corrections suppress the estimated peak amplitude of the gravitational-wave spectrum from sound waves by nearly four orders of magnitude relative to the canonical case.
\end{abstract}

\maketitle

\section{Introduction}\label{sec:intro}

Cosmological first-order phase transitions (FOPTs) offer a promising probe of the thermal history of the early Universe and physics beyond the Standard Model (SM)~\cite{Hindmarsh:2020hop,Athron:2023xlk}. Of particular interest are their potential roles in electroweak baryogenesis~\cite{Kuzmin:1985mm,Morrissey:2012db}, gravitational-wave (GW) production~\cite{Witten:1984rs,Caprini:2015zlo,Caprini:2019egz}, and primordial black hole formation~\cite{Hawking:1982ga,Kodama:1982sf,Liu:2021svg,Kawana:2021tde}. As the Universe cools, the transition from a metastable phase to an energetically favorable one proceeds via the nucleation of critical bubbles and their subsequent expansion and collision. In the semiclassical approximation, the bubble nucleation rate depends exponentially on the Euclidean bounce action~\cite{Coleman:1977py,Callan:1977pt,Linde:1980tt,Linde:1981zj}. An accurate calculation of this action is therefore essential for characterizing the dynamics of FOPTs and predicting their cosmological consequences~\cite{Croon:2020cgk,Gould:2024chm,Gould:2026sru}.

The Euclidean bounce action depends on both the
scalar effective potential and the kinetic terms.
Multifield bounce calculations~\cite{Konstandin:2006nd,Wainwright:2011kj,
Masoumi:2016wot,Espinosa:2018szu} have been performed
in various extensions of the SM, such as singlet
extensions~\cite{Beniwal:2017eik,Kurup:2017dzf,Imtiaz:2018dfn},
two-Higgs-doublet models
~\cite{Wang:2019pet,Goncalves:2023svb},
and the next-to-minimal supersymmetric Standard
Model~\cite{Kozaczuk:2014kva,Athron:2019teq,Baum:2020vfl}.
In these studies, radiative and thermal
corrections are included in the effective potential,
whereas the kinetic terms are taken to be canonical.
However, in a general multifield scalar theory,
the two-derivative kinetic Lagrangian takes the
nonlinear sigma model form
$\mathcal L_{\rm kin}
=-\frac12 G_{IJ}(\phi)
\partial_\mu\phi^I\partial^\mu\phi^J$,
where $G_{IJ}$ is the metric of the field-space manifold $\mathcal{M}$. The resulting field space may possess nonvanishing intrinsic curvature, as occurs in composite Higgs models, Higgs effective field theory (HEFT), supergravity, and string-inspired effective theories~\cite{Bian:2019kmg,DeCurtis:2019rxl,Alonso:2015fsp,Alonso:2016oah,Binetruy:2000zx,Cicoli:2011zz}.

The effects of noncanonical kinetic terms on bubble nucleation have been investigated in the context of single-field tunneling, including radiative corrections to the two-derivative kinetic term~\cite{Weinberg:1992ds,Jungnickel:1993te,Bodeker:1993kj,Baacke:1995mj,Metaxas:1995ab,Moore:2000jw,Ai:2020sru,Lofgren:2021ogg} and higher-derivative interactions~\cite{Brown:2007zzh,CarrilloGonzalez:2017eii,Chala:2024xll}. At the two-derivative level, a smooth and positive kinetic coefficient $G(\phi)$ for a single scalar field can always be brought to canonical form by a local field redefinition, $\varphi=\int \sqrt{G(\phi)}\,\dd\phi$, with its effects on the bounce action entirely encoded in the transformed potential. This reflects the fact that the intrinsic curvature of a one-dimensional field space vanishes identically.
In multifield theories, however, if the field-space
Riemann tensor $\mathcal R_{IJKL}$ is nonzero at
any point along the tunneling path, no field
redefinition can bring the field-space metric to
canonical form throughout a neighborhood
of the path~\cite{Alonso:2015fsp,Alonso:2016oah}.
These considerations motivate a systematic
assessment of the role of field-space geometry
in multifield tunneling.

Previous studies have explored the effects of
nontrivial field-space geometry on bubble nucleation in several
theoretical frameworks.
In HEFT, the nontrivial scalar-manifold geometry
affects the effective potential through
field-dependent particle masses, while the
bounce is computed along the Higgs radial
direction with a canonical kinetic term
~\cite{Alonso:2023jsi}.
By contrast, in the $SO(6)/SO(5)$ composite
Higgs model, mixed kinetic interactions between
the Higgs field $h$ and the singlet $\eta$ were
found to have at most percent-level effects on
the bounce trajectory in the parameter region
studied in Ref.~\cite{DeCurtis:2019rxl}.
In type-IIB flux compactifications, strong
warping corrections to the Kähler metric on
complex-structure moduli space near the
conifold play a crucial role in the resulting
tunneling dynamics~\cite{Ahlqvist:2010ki}.
More recently, a numerical package incorporating
field-dependent wave-function factors into
multifield bounce calculations has been developed,
with illustrative examples demonstrating their
effects on both the tunneling trajectory and
the bounce action~\cite{Hua:2025fap}.
While these model studies offer useful insights,
general criteria are still lacking for determining
how field-space geometry enters the bounce action
and what sets the sign and magnitude of the
resulting correction.

In this work, we develop a general framework for
investigating the effects of field-space geometry
on bubble nucleation in multifield theories.
We derive an on-shell response relation for the
bounce action with respect to variations of the
field-space metric and the effective potential,
which allows us to separate the direct effect
of noncanonical kinetic terms from the indirect
effect arising through metric-dependent radiative and thermal
corrections to the effective potential.
At fixed effective potential, the response is
governed by the tangential projection of the metric
deformation along the bounce trajectory, integrated over the bounce profile.
We further investigate the stability of bounce solutions using the covariant fluctuation formalism.
In particular, we show how positive field-space curvature can induce an additional negative mode in geodesic bounces and identify conditions under which new solutions with lower actions bifurcate from the geodesic branch.

To isolate the direct kinetic effect of field-space geometry on quantum tunneling, we consider a phenomenological axion–dilaton model.
In this model, varying the exponential coupling of the dilaton to the axion kinetic term allows us to deform the field-space metric while keeping the scalar potential fixed.
Using the general response relation, we show that the bounce action decreases monotonically with increasing magnitude of the negative field-space curvature. A weak-curvature expansion and numerical calculations further show that this effect is most pronounced in the thin-wall regime.

We then turn to the interplay between the direct and indirect contributions to the thermal bounce action in the singlet-extended Standard Model (xSM) supplemented by a dimension-six derivative operator. This operator allows for both positive and negative field-space curvature, depending on the sign of its Wilson coefficient. Notably, negative curvature increases the bounce action in the xSM at fixed effective potential, in contrast to its effect in the axion–dilaton model. For three xSM benchmarks, we compare the two contributions at different temperatures. We find that the direct kinetic correction dominates at low temperatures, whereas the indirect correction grows with temperature and eventually exceeds it, with the scalar daisy contribution accounting for most of this growth. These corrections can qualitatively alter the outcome of the phase transition. Near the percolation boundary, the direct kinetic correction alone can prevent thermal percolation. For positive field-space curvature, enhanced bubble nucleation leads to less supercooling, a weaker transition, and a smaller mean bubble separation in Hubble units. We estimate that these changes shift the peak of the GW spectrum generated by sound waves to higher frequencies and lower amplitudes.

The paper is organized as follows.
In Sec.~\ref{sec:geometry}, we derive the covariant
bounce equations and the response of the bounce
action to variations of the field-space metric
and the effective potential, and discuss the
stability and bifurcation of bounce solutions.
In Sec.~\ref{sec:axion}, we investigate the effects
of field-space curvature on quantum tunneling
in the axion--dilaton model.
In Sec.~\ref{sec:thermal}, we discuss the
construction of the covariant finite-temperature
effective potential and its dependence on the
field-space metric.
In Sec.~\ref{sec:xsm}, we study electroweak bubble
nucleation and percolation in the xSM with
noncanonical kinetic terms and discuss the
implications for GW production.
Our conclusions and discussion are presented
in Sec.~\ref{sec:conclusions}.
Appendices~\ref{app:matching}--\ref{app:pheno}
provide further details on the effective potential
in the xSM, our numerical methods and consistency
checks, and the theoretical and phenomenological
constraints on the benchmark points, respectively.

Throughout this paper, capital Latin letters
$I,J,\ldots$ and Greek letters $\mu,\nu,\ldots$
denote field-space and spacetime indices,
respectively. We adopt the signature $(-+++)$
for the Lorentzian spacetime metric.

\section{Bubble nucleation in curved field space}
\label{sec:geometry}

\subsection{Covariant bounce equations and action response}
\label{sec:bounce_curved}

Consider a nonlinear sigma model of real scalar fields $\phi^I$, described by the following action
in flat spacetime:
\begin{equation}
    S[\phi;\kappa]
    =
    \int \dd^d x
    \left[
        -\frac{1}{2}G_{IJ}(\phi;\kappa)
        \partial_\mu\phi^I\partial^\mu\phi^J
        -V(\phi;\kappa)
    \right],
\end{equation}
where $G_{IJ}(\phi;\kappa)$ is a positive-definite field-space metric and $\kappa$ is a continuous parameter controlling its deformation.
For vacuum decay, we perform a Wick rotation to Euclidean spacetime and consider an $O(d)$-symmetric
bounce, for which the scalar fields depend only on the radial coordinate $r$.
The corresponding Euclidean action is
\begin{equation}
    S_d[\phi;\kappa]
    =
    \Om\int_0^\infty \dd r\,r^{d-1}
    \left[
        \frac{1}{2}G_{IJ}(\phi;\kappa)
        \phi^{I\prime}\phi^{J\prime}
        +V(\phi;\kappa)-V_F(\kappa)
    \right].
    \label{eq:Sd}
\end{equation}
Here, primes denote radial derivatives, $V_F(\kappa)\equiv
V(\phi_F(\kappa);\kappa)$ is the false-vacuum energy,
and $\Om=2\pi^{d/2}/\Gamma(d/2)$ is the surface area
of the unit $(d-1)$-sphere.
In the semiclassical approximation, when the decay is
dominated by either the $O(3)$-symmetric thermal bounce
or the $O(4)$-symmetric quantum bounce, the nucleation
rate per unit volume can be approximated by~\cite{Coleman:1977py,Linde:1980tt,Linde:1981zj}
\begin{equation}
    \Gamma(T)\simeq
    \max\left[
        A_3(T)e^{-S_3(T)/T},
        A_4e^{-S_4}
    \right],
    \label{eq:nucleation_rate}
\end{equation}
where $A_3(T)$ and $A_4$ are the corresponding prefactors.

Varying Eq.~\eqref{eq:Sd} with respect to the scalar
fields at fixed $\kappa$ yields the covariant bounce
equations
\begin{equation}
    \phi^{I\prime\prime}
    + \frac{d-1}{r}\phi^{I\prime}
    + \Gamma^I{}_{JK}\phi^{J\prime}\phi^{K\prime}
    = G^{IJ}\partial_J V,
    \label{eq:eom}
\end{equation}
where
$\Gamma^I{}_{JK}
    = \frac{1}{2}G^{IL}
    \left(
        \partial_J G_{LK}
        + \partial_K G_{LJ}
        - \partial_L G_{JK}
    \right)$ are the Christoffel symbols associated with the field-space metric.
The above equations are subject to the boundary conditions
\begin{equation}
    \phi^{I\prime}(0)=0,
    \qquad
    \lim_{r\to\infty}\phi^I(r)=\phi_F^I(\kappa).
    \label{eq:bc}
\end{equation}

To investigate the effect of field-space geometry on
bubble nucleation, we consider a smooth one-parameter
family of bounce solutions $\phi_\kappa(r)$ to
Eq.~\eqref{eq:eom}. Differentiating the on-shell action
with respect to $\kappa$ and integrating by parts,
we obtain
\begin{equation}
    \begin{aligned}
        \frac{\dd S_d[\phi_\kappa;\kappa]}{\dd\kappa}
        ={}&
        \frac{\Om}{2}
        \int_0^\infty \dd r\,r^{d-1}
        \partial_\kappa G_{IJ}(\phi_\kappa;\kappa)
        \phi_\kappa^{I\prime}\phi_\kappa^{J\prime}
        \\
        &+\Om
        \int_0^\infty \dd r\,r^{d-1}
        \left[
            \partial_\kappa V(\phi_\kappa;\kappa)
            -\partial_\kappa V(\phi_F;\kappa)
        \right]
        \\
        &+\Om\left[
            r^{d-1}G_{IJ}\phi_\kappa^{J\prime}
            \frac{\partial\phi_\kappa^I}{\partial\kappa}
        \right]_0^\infty,
    \end{aligned}
    \label{eq:response_boundary}
\end{equation}
where the terms proportional to the equations of motion (EOMs) vanish on shell, and we have used
$\dd V_F/\dd\kappa=\partial_\kappa V(\phi_F;\kappa)$
by virtue of the stationarity of the false vacuum.
Here, $\partial_\kappa$ denotes differentiation at
fixed field coordinates. Since the boundary term vanishes at the origin by
regularity and at infinity owing to the exponential
decay of the radial field derivatives toward a massive
false vacuum, Eq.~\eqref{eq:response_boundary} reduces to
\begin{equation}
    \frac{\dd S_d[\phi_\kappa;\kappa]}{\dd\kappa}
    =\mathcal I_G+\mathcal I_V,
    \label{eq:response_general}
\end{equation}
where
\begin{equation}
    \begin{aligned}
        \mathcal I_G
        &\equiv
        \frac{\Om}{2}
        \int_0^\infty \dd r\,r^{d-1}
        \partial_\kappa G_{IJ}(\phi_\kappa;\kappa)
        \phi_\kappa^{I\prime}\phi_\kappa^{J\prime},
        \\
        \mathcal I_V
        &\equiv
        \Om
        \int_0^\infty \dd r\,r^{d-1}
        \left[
            \partial_\kappa V(\phi_\kappa;\kappa)
            -\partial_\kappa V(\phi_F;\kappa)
        \right].
    \end{aligned}
    \label{eq:response_contributions}
\end{equation}

This reveals two
conceptually distinct ways in which field-space geometry
can affect bubble nucleation. On the one hand, the
field-space metric directly affects the bounce action
through the kinetic terms, with the corresponding
response given by $\mathcal I_G$.
On the other hand, even when the tree-level potential is held fixed as $\kappa$ varies, the field-space metric can modify the field-dependent mass spectrum and hence the radiative and finite-temperature corrections to the effective potential, inducing an indirect contribution to $\mathcal I_V$.
These two effects may reinforce or compete with each other, depending on the underlying field theory.

Neglecting the variation of the prefactors,
an infinitesimal increase in $\kappa$ leads to
\begin{itemize}
    \item \textit{Enhancement:}
    $\mathcal I_G+\mathcal I_V<0$,
    corresponding to a decrease in the bounce action
    and hence an enhancement of the nucleation rate.

    \item \textit{Suppression:}
    $\mathcal I_G+\mathcal I_V>0$,
    corresponding to an increase in the bounce action
    and hence a suppression of the nucleation rate.
\end{itemize}

To isolate the direct kinetic effect of the field-space metric, we temporarily hold the
effective potential fixed in the chosen field coordinates as $\kappa$ varies, neglecting its
possible $\kappa$-dependence induced by radiative and thermal corrections. In this case, Eq.~\eqref{eq:response_general} then reduces to
\begin{equation}
    \left.\frac{\dd S_d[\phi_\kappa;\kappa]}{\dd\kappa}\right|_V
    =
    \frac{\Om}{2}
    \int_0^\infty \dd r\,r^{d-1}
    \partial_\kappa G_{IJ}(\phi_\kappa;\kappa)
    \phi_\kappa^{I\prime}\phi_\kappa^{J\prime}.
    \label{eq:response}
\end{equation}
It follows that whether the bounce action increases or decreases with increasing $\kappa$ depends on the tangential projection of the metric deformation along the bounce trajectory, integrated over the bounce profile.
The sign of the intrinsic field-space curvature alone is therefore insufficient to determine whether bubble nucleation is enhanced or suppressed.
Although the effective potential is held fixed, it still influences this response through the bounce solution that it helps determine.

Furthermore, at fixed potential, if $(\partial_\kappa G_{IJ})X^IX^J\geq0$
for any field-space vector $X^I$, increasing $\kappa$
tends to suppress bubble nucleation, whereas the
opposite inequality tends to enhance it.
These two cases are exemplified by nonlinear sigma models based on
the spherical coset $SO(N+1)/SO(N)$, as in composite
Higgs models~\cite{DeCurtis:2019rxl},
and the hyperbolic coset
$O(N,1)/O(N)$~\cite{Alonso:2016btr},
with metrics
$G_{IJ}=\delta_{IJ}+\kappa\phi_I\phi_J/(1-\kappa\phi^2)$
and
$G_{IJ}=\delta_{IJ}-\kappa\phi_I\phi_J/(1+\kappa\phi^2)$,
respectively, where $\kappa=f^{-2}$.

Before closing this subsection, we briefly comment
on the behavior of the response relation under
field redefinitions. Consider a $\kappa$-dependent
field redefinition $\phi^I=F^I(\widetilde\phi;\kappa)$,
under which the field-space metric and the effective
potential transform as
\begin{equation}
    \widetilde G_{AB}
    =
    G_{IJ}
    \frac{\partial F^I}{\partial\widetilde\phi^A}
    \frac{\partial F^J}{\partial\widetilde\phi^B},
    \qquad
    \widetilde V(\widetilde\phi;\kappa)
    =
    V(F(\widetilde\phi;\kappa);\kappa).
    \label{eq:field_redefinition}
\end{equation}
Provided that the metric and potential are transformed
consistently, the bounce action $S_d$ and its total response
$\dd S_d/\dd\kappa$ remain invariant, whereas the
individual contributions $\mathcal I_G$ and
$\mathcal I_V$, including their signs, may change.
In particular, even if $\partial_\kappa V=0$ in the
original field coordinates, one generally has
\begin{equation}
    \partial_\kappa\widetilde V
    =
    \frac{\partial V}{\partial\phi^I}
    \frac{\partial F^I}{\partial\kappa}
    \neq 0.
\end{equation}
Thus, even for the same physical model, considering only the
direct kinetic contribution in different field
parametrizations related by a $\kappa$-dependent
field redefinition can lead to opposite conclusions
about whether bubble nucleation is enhanced or
suppressed.

\subsection{Bounce stability and bifurcation}
\label{sec:bounce_stability}

The response relation derived in the preceding
subsection applies to a smooth branch of bounce
solutions.
Varying the field-space metric, however, can alter
the fluctuation spectrum around the bounce and give rise to new branches.
In the semiclassical description of false vacuum
decay, the relevant bounce is a saddle point of
the Euclidean action with a single negative
mode~\cite{Coleman:1987rm}.
The appearance of an additional negative mode
can thus render a bounce irrelevant for
vacuum decay~\cite{Markkanen:2018pdo,Briaud:2022few,Battarra:2012vu}.

To analyze the stability of the bounce, we employ
a covariant formalism for field fluctuations.
In the conventional expansion
$\phi^I=\bar\phi^I+\Delta\phi^I$ around a background
field $\bar\phi^I$, the coordinate displacement
$\Delta\phi^I$ transforms as a field-space vector
only at linear order.
Consequently, the ordinary second variation of
the action is not generally covariant off shell.
Following Refs.~\cite{Gong:2011uw,Alonso:2015fsp,Alonso:2022ffe,Elliston:2012ab},
we introduce the unique local geodesic
$\gamma^I(\tau)$ connecting $\bar\phi^I$ and
$\phi^I$ in field space.
We define the fluctuation $Q^I$ as the initial tangent
vector to this geodesic,
$Q^I=\left.\mathrm{d}\gamma^I/\mathrm{d}\tau\right|_{\tau=0}$,
where $\tau$ is an affine parameter with
$\gamma^I(0)=\bar\phi^I$ and $\gamma^I(1)=\phi^I$.
Using the geodesic equation, we obtain
\begin{equation}
    \phi^I=\bar\phi^I+Q^I
    -\frac{1}{2}\Gamma^I{}_{JK}(\bar\phi)Q^JQ^K
    +\mathcal{O}(Q^3).
\end{equation}
The resulting covariant and ordinary second variations of the
action differ by terms proportional to the background
EOMs and hence coincide on shell.

We then expand the action in Eq.~\eqref{eq:Sd} around the bounce
solution $\bar\phi^I(r)=\phi_\kappa^I(r)$, restricting
our attention to radial fluctuations $Q^I(r)$,%
\footnote{For general fluctuations, expansion in hyperspherical
harmonics on $S^{d-1}$ introduces an additional centrifugal
term $\ell(\ell+d-2)/r^2$ in the fluctuation operator.
The translational zero modes belong to the $\ell=1$ sector.
If these are the lowest modes in this sector, all negative
modes are confined to the radial sector $(\ell=0)$.}
\begin{equation}
    S_d[\phi;\kappa]
    =S_d[\phi_\kappa;\kappa]
    +S_d^{(2)}[Q;\kappa]
    +\mathcal{O}(Q^3),
\end{equation}
where the linear term vanishes by virtue of the bounce
equations~\eqref{eq:eom}. The quadratic action is given by
\begin{equation}
        S_d^{(2)}[Q;\kappa]
        ={}
        \frac{\Om}{2}
        \int_0^\infty \dd r\,r^{d-1}
        \Big[
            G_{IJ}
            \mathcal D_rQ^I
            \mathcal D_rQ^J
            +(\mathcal M^2)_{IJ}
            Q^IQ^J
        \Big].
    \label{eq:bounce_quadratic_action}
\end{equation}
Here, $\mathcal D_rQ^I=Q^{I\prime}
+\Gamma^I{}_{JK}\phi_\kappa^{J\prime}Q^K$
denotes the covariant radial derivative. The effective mass-squared matrix takes the form
\begin{equation}
    (\mathcal M^2)_{IJ}
    =
    \nabla_I\nabla_J V
    -\mathcal R_{IKJL}
    \phi_\kappa^{K\prime}
    \phi_\kappa^{L\prime},
    \label{eq:bounce_mass_matrix}
\end{equation}
where $\nabla_I\nabla_J V
=\partial_I\partial_J V
-\Gamma^K{}_{IJ}\partial_K V$
is the covariant Hessian of the potential and
$\mathcal R_{IJKL}=G_{IM}\mathcal R^M{}_{JKL}$
is the field-space Riemann tensor.
We use the convention
$\mathcal R^I{}_{JKL}
=\partial_K\Gamma^I{}_{JL}
-\partial_L\Gamma^I{}_{JK}
+\Gamma^I{}_{KM}\Gamma^M{}_{JL}
-\Gamma^I{}_{LM}\Gamma^M{}_{JK}$.
All field-dependent quantities are evaluated along the bounce solution $\phi_\kappa(r)$.
The corresponding eigenvalue equation reads
\begin{equation}
    -\mathcal D_r^2Q^I
    -\frac{d-1}{r}\mathcal D_rQ^I
    +(\mathcal M^2)^I{}_JQ^J
    =
    \lambda Q^I,
    \label{eq:bounce_fluctuation_equation}
\end{equation}
where $(\mathcal M^2)^I{}_J
\equiv G^{IK}(\mathcal M^2)_{KJ}$, and $\lambda$
is an eigenvalue of the radial fluctuation operator.
The regular, normalizable modes satisfy the boundary conditions
$\mathcal D_rQ^I(0)=0$ and $Q^I(\infty)=0$.
Negative eigenvalues correspond to negative modes
of the bounce.

We now specialize to a two-dimensional field space. Along the bounce trajectory, we define the unit
tangent vector $t^I=\phi_\kappa^{I\prime}/\sigma'$,
where $\sigma'=\sqrt{G_{IJ}\phi_\kappa^{I\prime}
\phi_\kappa^{J\prime}}$, and the unit normal
vector $n^I$ satisfying $G_{IJ}t^In^J=0$.
The fluctuations can then be decomposed as
\begin{equation}
    Q^I=t^IQ_\parallel+n^IQ_\perp,
\end{equation}
where $Q_\parallel=t_IQ^I$ and $Q_\perp=n_IQ^I$
are the longitudinal and transverse components,
respectively.
For a general bounce, these two components are coupled.

Of particular interest is a bounce whose trajectory
is a geodesic in field space, hereafter referred to
as a \emph{geodesic bounce}.
Its unit tangent vector satisfies $\mathcal D_r t^I=0$,
which in two dimensions also implies
$\mathcal D_r n^I=0$.
Projecting the bounce equation onto $n^I$ gives
$n^I\partial_I V=0$, and differentiating this condition
along the geodesic yields $t^In^J\nabla_I\nabla_JV=0$.
Owing to the antisymmetry of the Riemann tensor,
the curvature term in
Eq.~\eqref{eq:bounce_mass_matrix}
contributes only to the transverse component of
the mass-squared matrix.
Consequently, the transverse and longitudinal
fluctuations decouple at quadratic order.
The eigenvalue equation for transverse fluctuations,
$Q^I=n^IQ_\perp$, then reduces to
\begin{equation}
    \left[
        -\frac{\dd^2}{\dd r^2}
        -\frac{d-1}{r}\frac{\dd}{\dd r}
        +m_\perp^2(r)
    \right]Q_\perp
    =
    \lambda_\perp Q_\perp,
    \label{eq:bounce_transverse_fluctuation}
\end{equation}
where the effective transverse mass squared is
given by
\begin{equation}
m_\perp^2
\equiv n^In^J(\mathcal M^2)_{IJ}
= n^In^J\nabla_I\nabla_J V
-\frac12\mathcal R \sigma'^2.
\label{eq:bounce_transverse_mass}
\end{equation}
Here $\mathcal R$ denotes the field-space Ricci scalar.

Positive field-space curvature gives a negative
contribution to the transverse mass squared.
This contribution can be particularly significant
in the bubble wall, where the field gradients are large.
If sufficiently large, it can overcome the stabilizing
effect of the potential and render $m_\perp^2$
locally negative.
A locally negative $m_\perp^2$, however, does not
necessarily imply the existence of a transverse
negative mode.
To determine whether such a mode exists, we construct the Rayleigh–Ritz functional,
\begin{equation}
    \mathcal F[Q_\perp;\kappa]
    =
    \frac{
        \displaystyle
        \int_0^\infty \dd r\,r^{d-1}
        \left[
            (Q_\perp')^2
            +m_\perp^2Q_\perp^2
        \right]
    }{
        \displaystyle
        \int_0^\infty \dd r\,r^{d-1}
        Q_\perp^2
    }.
    \label{eq:rayleigh_ritz_functional}
\end{equation}
The existence of an admissible trial function with
$\mathcal F<0$ implies the presence of a transverse
negative mode.
The lowest transverse eigenvalue, when it exists,
is given by
\begin{equation}
    \lambda_\perp(\kappa)
    =
    \inf_{Q_\perp\neq0}
    \mathcal F[Q_\perp;\kappa],
    \label{eq:bounce_transverse_eigenvalue}
\end{equation}
where the infimum is taken over regular, normalizable
fluctuations with finite quadratic action.
When $\lambda_\perp$ becomes negative, the geodesic
bounce acquires an additional negative mode in the
transverse direction.
This mechanism is analogous to the geometrical
destabilization of multifield
inflation~\cite{Renaux-Petel:2015mga,Garcia-Saenz:2018ifx},
but the curvature contribution to the transverse
mass squared has the opposite sign.
At the critical point $\kappa_c$, where
$\lambda_\perp(\kappa_c)=0$, new bounce solutions
may bifurcate from the geodesic
branch~\cite{Brown:2011um,Battarra:2013rba}.

Suppose that the theory has a reflection symmetry under
which $Q_\perp\to-Q_\perp$ and
$Q_\parallel\to Q_\parallel$.
We consider the case in which a single transverse
eigenvalue crosses zero at $\kappa_c$, with
$\lambda_\perp'(\kappa_c)\neq0$, while all other
radial eigenvalues remain nonzero.
Near the critical point, the reduced action can be
expanded as
\begin{equation}
    S_d^{\rm red}(\alpha;\kappa)
    =
    S_d^{\rm geo}(\kappa)
    +\frac{1}{2}
    \lambda_\perp(\kappa)\alpha^2
    +\frac{1}{4}c_4(\kappa)\alpha^4
    +\mathcal{O}(\alpha^6),
    \label{eq:bounce_reduced_action}
\end{equation}
where $S_d^{\rm geo}(\kappa)$ is the action of the geodesic bounce and $\alpha$ is the amplitude of the normalized critical mode.
The effective quartic coefficient $c_4$ is obtained
by eliminating the remaining radial modes through
their stationarity conditions.
Reflection symmetry ensures that the reduced
action is even in $\alpha$.

For $c_4(\kappa_c)>0$, the geodesic branch undergoes a supercritical pitchfork
bifurcation: two symmetry-related bounce branches
emerge continuously for $\lambda_\perp<0$, with amplitudes $\alpha_\pm\simeq\pm\sqrt{-\lambda_\perp/c_4}$.
The corresponding bounce actions, $S_d^\pm(\kappa)\equiv S_d^{\rm red}(\alpha_\pm;\kappa)$, are lower than
that of the geodesic bounce,
\begin{equation}
    S_d^\pm
    -S_d^{\rm geo}
    =
    -\frac{\lambda_\perp^2}{4c_4}
    +\mathcal{O}(\lambda_\perp^3).
    \label{eq:bounce_bifurcated_action}
\end{equation}
Near the bifurcation, the reduced action has a
local minimum at each of $\alpha_\pm$, since
$\left.\partial_\alpha^2 S_d^{\rm red}
\right|_{\alpha_\pm}\simeq-2\lambda_\perp>0$.
Provided that the remaining fluctuations
contribute just one negative direction, each
new bounce is a saddle point of the full
Euclidean action with exactly one negative mode.

\begin{figure}[hbp]
    \centering
    \includegraphics[width=\linewidth]{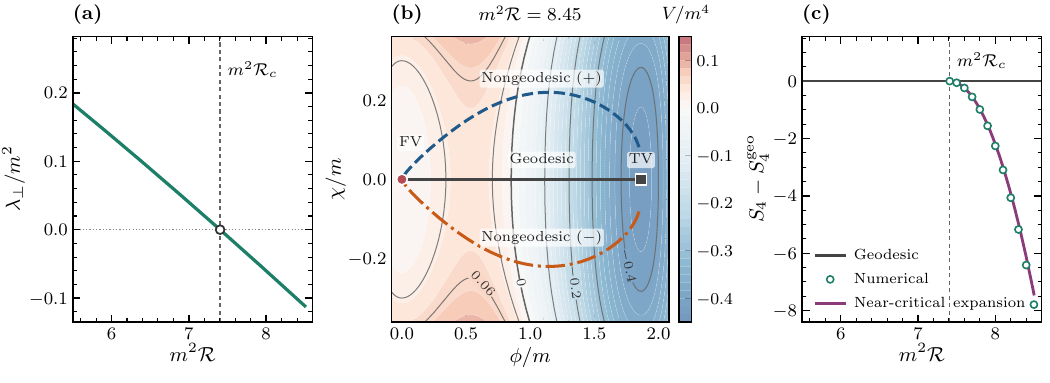}
    \caption{Curvature-induced bifurcation of $O(4)$-symmetric bounces.
In all panels, $\mathcal R=2\kappa$ denotes the
field-space Ricci scalar evaluated at $\chi=0$.
(a) Lowest transverse eigenvalue $\lambda_\perp$
of the geodesic bounce as a function of $\mathcal R$.
(b) Bounce trajectories at $m^2\mathcal R=8.45$
superimposed on contours of $V/m^4$.
The red circle and gray square mark the false (FV)
and true (TV) vacua, respectively.
The labels $(+)$ and $(-)$ indicate the sign of $\chi(0)$.
(c) Action difference $S_4-S_4^{\rm geo}$, which is
the same for both nongeodesic branches by reflection
symmetry.
The open circles denote numerical results,
and the purple curve shows the prediction of
Eq.~\eqref{eq:bounce_bifurcated_action}
with $\lambda_\perp$ expanded to first order
about $\kappa_c$.
The vertical dashed lines in (a) and (c) mark
the critical curvature $m^2\mathcal R_c\simeq7.404$.}
    \label{fig:bifurcation}
\end{figure}

To illustrate this curvature-induced bifurcation, consider two real scalar fields with
\begin{align}
    \mathcal L_{\rm kin}
    &=-\frac{1}{2}e^{-\kappa\chi^2}
    \partial_\mu\phi\,\partial^\mu\phi
    -\frac{1}{2}\partial_\mu\chi\,\partial^\mu\chi,
    \label{eq:bif_kin}\\
    V(\phi,\chi)
    &=\frac{1}{2}m^2\phi^2
    -\frac{\mu}{3}\phi^3
    +\frac{\lambda_\phi}{4}\phi^4
    +\frac{1}{2}m_\chi^2\chi^2
    +\frac{\lambda_\chi}{4}\chi^4.
    \label{eq:bif_pot}
\end{align}
We choose the parameter values $\mu/m=2.4$,
$\lambda_\phi=1$, $m_\chi/m=0.7$, and $\lambda_\chi=4$,
and vary $\kappa$ while keeping the scalar potential fixed.

Both vacua lie on the geodesic $\chi=0$.
Owing to reflection symmetry $\chi\to-\chi$ and
$G_{\phi\phi}(\phi,0)=1$, the bounce equation along this geodesic reduces to the canonical
single-field equation, independently of $\kappa$.
The action $S_4^{\rm geo}$ of the resulting
$O(4)$ bounce $(\phi_{\rm b}(r),0)$ is also
independent of $\kappa$, as follows from
Eq.~\eqref{eq:response} with
$\partial_\kappa G_{\phi\phi}(\phi,0)=0$.
The transverse stability of the geodesic bounce, however,
depends on $\kappa$.
Along the geodesic, the field-space Ricci scalar
is $\mathcal R=2\kappa$, and
Eq.~\eqref{eq:bounce_transverse_mass} gives
\begin{equation}
    m_\perp^2(r)
    =m_\chi^2-\kappa[\phi_{\rm b}'(r)]^2.
    \label{eq:bif_mass}
\end{equation}
Increasing the curvature thus lowers the effective transverse mass squared, particularly in the
bubble wall.

As shown in Fig.~\ref{fig:bifurcation}(a), the
lowest eigenvalue in the transverse radial sector crosses zero at
$m^2\mathcal R_c\simeq7.404$.
We find that $c_4>0$ at the critical point, implying that
two nongeodesic bounce branches related by reflection
symmetry emerge continuously from the geodesic branch
for $\mathcal R>\mathcal R_c$.
Figure~\ref{fig:bifurcation}(b) shows the three
bounce trajectories at $m^2\mathcal R=8.45$.
The geodesic bounce persists but now has two
negative modes, the original longitudinal mode
and the curvature-induced transverse mode.
In contrast, the two nongeodesic bounces each have a
single negative mode,\footnote{For all three bounces,
we have verified numerically that the lowest eigenvalue
in the $\ell=1$ sector is zero at this curvature.}
with $S_4^+=S_4^-<S_4^{\rm geo}$.
Since $\partial_\kappa G_{\phi\phi}
=-\chi^2e^{-\kappa\chi^2}\leq0$,
Eq.~\eqref{eq:response} implies that their common action
decreases monotonically with increasing curvature.
Near the bifurcation, the numerical results for the
action difference $S_4^\pm - S_4^{\rm geo}$ agree with the prediction of
Eq.~\eqref{eq:bounce_bifurcated_action}, as shown in
Fig.~\ref{fig:bifurcation}(c).

Thus, even at fixed effective potential, field-space geometry
can modify the action along a given bounce branch and give
rise to new branches through a transverse instability.
In this example, the geodesic bounce ceases to mediate
vacuum decay once it acquires a second negative mode, even though its action remains unchanged.

\section{A phenomenologically motivated axion--dilaton model}\label{sec:axion}

To illustrate the dependence of the bounce action on field-space geometry at fixed potential, we consider a phenomenological two-field axion--dilaton model.
The kinetic structure of our model is motivated
by the axion--dilaton sector of type IIB supergravity,
in which the kinetic term of the Ramond--Ramond axion
couples exponentially to the
dilaton~\cite{Schwarz:1983wa,Grana:2005jc}.
More generally, this structure can be extended to
hyperbolic field spaces with different curvatures
in four-dimensional $\mathcal{N}=1$ supergravity
through the K\"ahler potential
$K=-3\alpha\ln(T+\bar T)$
~\cite{Kallosh:2007ig,Kallosh:2022vha}.
We therefore consider the following kinetic Lagrangian
\begin{equation}
    \mathcal{L}_{\rm kin}
    =
    -\frac{1}{2}\partial_\mu\varphi\partial^\mu\varphi
    -\frac{1}{2}e^{2b\varphi}\partial_\mu a\partial^\mu a,
    \label{eq:axkinetic}
\end{equation}
where $\varphi$ is the dilaton, $a$ is the axion
with periodicity $2\pi f$, and $b$ is a free parameter
controlling the field-space curvature.

For the axion potential, we consider two sinusoidal
terms with different periodicities.
Such terms can arise from nonperturbative effects in
two non-Abelian gauge sectors with different anomaly
coefficients, which explicitly break the axion shift
symmetry~\cite{Czerny:2014xja}.
Including a mass term for the dilaton, we take
the scalar potential to be
\begin{equation}
    V(a,\varphi)
    =
    \frac12m_\varphi^2\varphi^2
    +\Lambda_a^4
    \left[
    \eta\bigl(1-\cos(a/f)\bigr)
    +1-\cos(2a/f)
    \right],
    \label{eq:axpotential}
\end{equation}
where the parameters are chosen such that the interplay
between the two sinusoidal terms gives rise to two
nondegenerate minima separated by a potential barrier.

In the field coordinates $\phi^I=(a,\varphi)$,
the field-space metric and its nonvanishing
Christoffel symbols are given by
\begin{equation}
G_{IJ}=\mathrm{diag}(e^{2b\varphi},1),
\qquad
\Gamma^a{}_{\varphi a}
=\Gamma^a{}_{a\varphi}=b,
\qquad
\Gamma^\varphi{}_{aa}=-be^{2b\varphi}.
\end{equation}
Using the definition of the Ricci tensor in terms of
the Christoffel symbols,
\begin{equation}
R_{JL}= 
\partial_I\Gamma^I{}_{LJ}
-\partial_L\Gamma^I{}_{IJ}+\Gamma^I{}_{IM}\Gamma^M{}_{LJ}
-\Gamma^I{}_{LM}\Gamma^M{}_{IJ},
\end{equation}
we obtain $R_{aa}=-b^2e^{2b\varphi}$ and
$R_{\varphi\varphi}=-b^2$.
Contracting with the inverse metric then gives
the Ricci scalar
\begin{equation}
\mathcal R=G^{IJ}R_{IJ}=-2b^2.
\end{equation}

For $m_\varphi^2>0$ and $0<\eta<4$, the true
and false vacua are located at
$(a,\varphi)=(0,0)$ and $(\pi f,0)$, respectively.
The vacuum energy difference is
$\Delta V_{\rm vac}=2\eta\Lambda_a^4$, and the
axion squared masses at the two minima are
$(4+\eta)\Lambda_a^4/f^2$ and
$(4-\eta)\Lambda_a^4/f^2$, respectively.

We consider an $O(4)$-symmetric bounce, for which the EOMs take the form
\begin{align}
    \varphi''+\frac{3}{r}\varphi'
    -b e^{2b\varphi}a'^2
    &=m_\varphi^2\varphi,
    \nonumber\\
    a''+\frac{3}{r}a'
    +2b\varphi'a'
    &=e^{-2b\varphi}\partial_a V,
    \label{eq:axphysicalEOM}
\end{align}
with the boundary conditions given by
\begin{equation}
\begin{aligned}
    \varphi'(0)&=a'(0)=0,\\
    \lim_{r\to\infty}\varphi(r)&=0,\qquad \lim_{r\to\infty}a(r)=\pi f.
\end{aligned}
\label{eq:axboundary}
\end{equation}

For numerical calculations, we introduce the dimensionless
variables
\begin{equation}
 x = \frac{a}{f}, \quad y = \frac{\varphi}{f}, \quad z = \frac{\Lambda_a^2 r}{f}, \quad
 \beta = b f, \quad \mu = \frac{m_\varphi f}{\Lambda_a^2}, \quad r_\Lambda = \frac{\Lambda_a}{f}.
 \label{eq:axdimless}
\end{equation}
The potential, shifted to vanish at the false vacuum
and expressed in units of $\Lambda_a^4$, is
\begin{equation}
\widehat V(x,y)
=
\frac{1}{2}\mu^2 y^2
+(1+\cos x)\bigl[2(1-\cos x)-\eta\bigr].
\label{eq:axpotentialhat}
\end{equation}
At the true and false vacua,
$\widehat V_T\equiv\widehat V(0,0)=-2\eta$
and $\widehat V_F\equiv\widehat V(\pi,0)=0$,
respectively, while the barrier height relative to the false
vacuum is $\widehat V_B=(4-\eta)^2/8$.
The $O(4)$-symmetric Euclidean action  is related to its dimensionless
form by $S_4=r_\Lambda^{-4}\widehat S_4$, with
\begin{equation}
\widehat S_4(\beta)
=
2\pi^2\int_0^\infty\mathrm dz\,z^3
\left[
\frac12 y'^2
+\frac12 e^{2\beta y}x'^2
+\widehat V
\right],
\label{eq:axnorm}
\end{equation}
where primes denote derivatives with respect to $z$.

Multiplying the dilaton equation by $z^3y$ and integrating by parts, we
obtain from Eq.~\eqref{eq:response}
\begin{equation}
    \left.\beta\frac{\mathrm d\widehat S_4}{\mathrm d\beta}\right|_{\widehat V}
    =-2\pi^2\int_0^\infty\mathrm dz\,z^3
    \left(y'^2+\mu^2y^2\right)\leq0.
    \label{eq:axidentity}
\end{equation}
Equivalently, in terms of the Ricci scalar $\mathcal R=-2b^2$, one has $\left.\mathrm{d} S_4/\mathrm{d}\mathcal{R}\right|_V \ge 0$. 
This shows that
increasing the magnitude of the negative field-space
curvature lowers the bounce action when the potential
is held fixed in the chosen horospherical coordinates.

We solve the coupled bounce equations numerically
for each choice of the parameters $(\eta,\mu,\beta)$
using an adaptive collocation method.
Here, $\eta$ determines both the vacuum energy
difference and the barrier height relative to
the false vacuum, $\mu$ is the dimensionless
dilaton mass, and $\beta$ controls the magnitude
of the negative field-space curvature.
Details of the numerical method and consistency
checks are given in Appendix~\ref{app:numerics}.

\begin{figure}[htbp]
 \centering
    \includegraphics[width=0.80\linewidth]{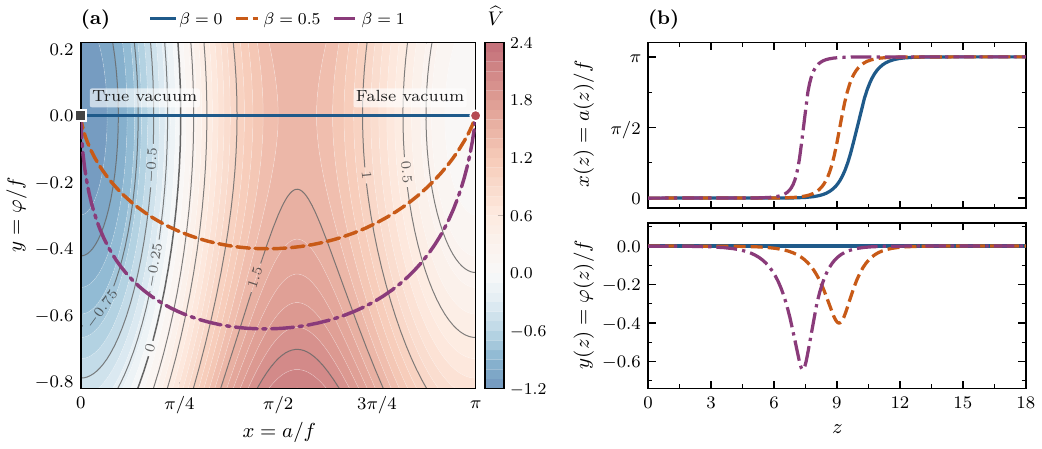}
 \caption{Field-space trajectories and radial profiles of the
$O(4)$-symmetric bounce solutions for different values
of $\beta$, with $\eta=0.6$ and $\mu=1.5$.
 (a) Bounce trajectories in the $(x,y)$ plane, overlaid on contours of the dimensionless potential $\widehat V(x,y)$.
 (b) Radial profiles of the axion field $x(z)$ (upper panel) and the dilaton field $y(z)$ (lower panel).}
    \label{fig:axion-bounce}
\end{figure}

\begin{figure}[htbp]
    \centering
    \includegraphics[width=0.80\linewidth]{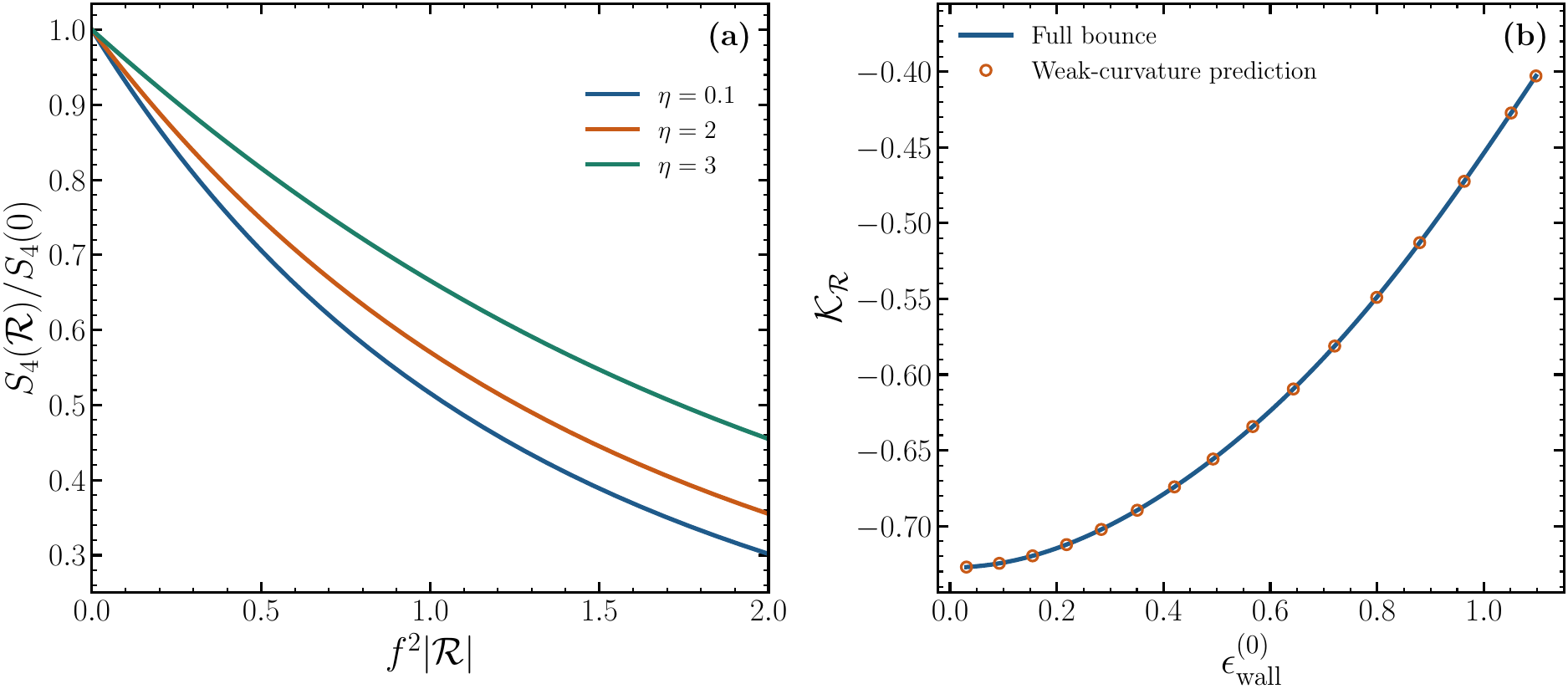}
    \caption{Dependence of the $O(4)$ bounce action on field-space curvature in the axion--dilaton
model with $\mu=1.5$.
        (a) $S_4(\mathcal R)/S_4(0)$ as a
        function of $f^2|\mathcal R|=2\beta^2$ for
        $\eta=0.1$, $2$, and $3$.
        (b) Linear response coefficient $\mathcal K_{\mathcal R}$ as a function of the relative wall thickness $\epsilon_{\rm wall}^{(0)}$ in the canonical limit.
        The solid line and open circles correspond to the full numerical bounce solutions and the
weak-curvature expansion, respectively.}
    \label{fig:axion-curvature}
\end{figure}

For the representative benchmark $(\eta,\mu) = (0.6, 1.5)$, Fig.~\ref{fig:axion-bounce} compares the
bounce solutions for $\beta=0,\ 0.5,\ 1.0$. In the
canonical limit $\beta=0$, the dilaton remains at
$y=0$, and the bounce trajectory follows the axion
direction. For $\beta>0$, the axion gradients source
the dilaton field, inducing a negative excursion
near the bubble wall.
As $\beta$ increases, the bounce trajectory
deviates further from the $y=0$ line, where
the dilaton potential is minimized, as shown
in Fig.~\ref{fig:axion-bounce}(a).
The axion profile also becomes steeper, and the
wall midpoint shifts to smaller radii
[Fig.~\ref{fig:axion-bounce}(b)].

Figure~\ref{fig:axion-curvature} shows the effects
of field-space curvature on the bounce action and
their dependence on the relative bubble-wall thickness.
In Fig.~\ref{fig:axion-curvature}(a), we plot the ratio
$S_4(\mathcal R)/S_4(0)$ as a function of
$f^2|\mathcal R|$ for three representative values
of $\eta$, with $\mu=1.5$ fixed.
In all three cases, the bounce action decreases
monotonically with increasing magnitude of the
negative field-space curvature, as predicted by
Eq.~\eqref{eq:axidentity}, which follows from the
general response relation in Eq.~\eqref{eq:response}.
At $f^2|\mathcal R|=2$, the bounce action is reduced
by approximately $70\%$, $64\%$, and $55\%$ for
$\eta=0.1$, $2$, and $3$, respectively.

This reduction can be readily understood in the
thin-wall limit, where the bounce action scales
as the fourth power of the wall tension at fixed
vacuum energy difference.
For $\beta>0$, a small displacement of the dilaton
toward negative $y$ leads to a linear decrease in
the axion gradient energy through the factor
$e^{2\beta y}$, whereas the dilaton gradient and
potential energies increase quadratically.
The resulting decrease in the wall tension reduces
both the bubble radius and the bounce action.
Given the exponential dependence of the nucleation
rate on the bounce action, these results demonstrate
that negative field-space curvature can substantially
enhance bubble nucleation in the axion--dilaton model.

Moreover, the fractional reduction in the bounce
action is more pronounced for smaller values of
$\eta$, suggesting that the curvature correction
depends on the relative thickness of the bubble wall.
To quantify this dependence, we introduce the relative
wall thickness in the canonical limit,
$\epsilon_{\rm wall}^{(0)}
=[(z_{90}-z_{10})/z_{50}]_{\beta=0}$,
where $z_p$ denotes the radial coordinate at which
$p\%$ of the total field-space arc length of the
bounce trajectory has been traversed from the bubble
center, with
$\mathrm d\ell^2/f^2
=e^{2\beta y}\mathrm dx^2+\mathrm dy^2$.
We characterize the linear response of the bounce
action to field-space curvature by the dimensionless
coefficient
\begin{equation}
    \mathcal K_{\mathcal R}
    \equiv
    \left.
    \frac{\partial\ln S_4}
    {\partial(f^2|\mathcal R|)}
    \right|_{\mathcal R=0}.
    \label{eq:axion-curvature-response}
\end{equation}
In the weak-curvature limit, the reflection symmetry
$(\beta,y)\mapsto(-\beta,-y)$ implies that
$x=x_0+O(\beta^2)$ and $y=\beta y_1+O(\beta^3)$,
where $x_0$ is the canonical bounce solution at
$\beta=0$ and $y_1$ is determined by the dilaton
equation at linear order in $\beta$,
\begin{equation}
    y_1''+\frac{3}{z}y_1'-\mu^2y_1=x_0^{\prime 2},
    \label{eq:axlinearEOM}
\end{equation}
with the boundary conditions $y_1'(0)=0$ and
$y_1(\infty)=0$.
Combining this equation with
Eq.~\eqref{eq:axidentity} and the virial
relation~\eqref{eq:virial}, we obtain, after
integration by parts,
\begin{equation}
    \mathcal K_{\mathcal R}
    =-\frac{\displaystyle
    \int_0^\infty\mathrm dz\,z^3x_0^{\prime 2}|y_1|}
    {\displaystyle
    \int_0^\infty\mathrm dz\,z^3x_0^{\prime 2}}.
    \label{eq:axweak}
\end{equation}

Figure~\ref{fig:axion-curvature}(b) shows the
dependence of $\mathcal K_{\mathcal R}$ on
$\epsilon_{\rm wall}^{(0)}$, obtained by varying
$\eta$ over the range $0.1\leq\eta\leq3$.
For an independent numerical determination of
$\mathcal K_{\mathcal R}$, we use Richardson
extrapolation of finite-difference estimates
obtained from the full numerical bounce solutions.
The numerical results are in excellent agreement
with the prediction of the weak-curvature expansion.
The magnitude of $\mathcal K_{\mathcal R}$ decreases
monotonically with increasing relative wall thickness,
from approximately $0.73$ in the thin-wall regime
to $0.40$ in the thick-wall regime.
This trend can be traced to the coupling between
the axion gradients and the dilaton.
Since $e^{2\beta y}=1+f^2|\mathcal R|y_1+O(\beta^4)$,
$y_1$ measures the local fractional response of the
axion kinetic coefficient to field-space curvature.
Equation~\eqref{eq:axweak} then shows
that the fractional response of the bounce action
is the average of this local response weighted by
the axion gradient energy.
As seen from Eq.~\eqref{eq:axlinearEOM}, the axion
gradients themselves source the dilaton.
For smaller $\eta$, the stronger axion gradients
in the bubble wall therefore induce a more pronounced
negative dilaton response, leading to a larger
$|\mathcal K_{\mathcal R}|$.

\section{Covariant finite-temperature effective potential}
\label{sec:thermal}

The analysis in Sec.~\ref{sec:geometry} shows that
field-space geometry can affect bubble nucleation
through both the kinetic terms and the effective
potential.
While the former effect is already present in the
classical action, the latter can arise from the
dependence of radiative and thermal corrections on
the field-space metric, even when the tree-level
potential is held fixed.
In this section, we investigate how this dependence
enters the effective potential and contributes to
the response of the bounce action in Eq.~\eqref{eq:response_general}.

\subsection{One-loop potential in curved field space}
\label{sec:covariant_one_loop}

We now apply the covariant background-field expansion
introduced in Sec.~\ref{sec:bounce_stability} to the
calculation of the one-loop effective potential.
Unlike the bounce background considered earlier,
the homogeneous background $\bar\phi^I$ need not
satisfy the classical EOMs.
In the covariant construction of the effective action, the external source coupled to $Q^I$
cancels the linear term at tree
level~\cite{Alonso:2015fsp,Alonso:2022ffe,Alonso:2023jsi}.
In this case, the quadratic action takes the form
\begin{equation}
    S_d^{(2)}[Q;\kappa]
    =
    \frac{1}{2}\int\dd^dx
    \left[
        G_{IJ}\partial_\mu Q^I\partial_\mu Q^J
        +(\nabla_I\nabla_J V_0)Q^IQ^J
    \right],
    \label{eq:thermal_quadratic_action}
\end{equation}
where $V_0$ denotes the tree-level scalar potential
and all field-dependent quantities are evaluated
at $\bar\phi^I$.
The explicit curvature term in
Eq.~\eqref{eq:bounce_mass_matrix} vanishes because the background is homogeneous, $\partial_\mu\bar\phi^I=0$.
The field-dependent scalar squared masses
$m_i^2(\bar\phi;\kappa)$ are given by the eigenvalues
of the mass-squared matrix
\begin{equation}
    (\mathcal M^2)^I{}_J
    =
    G^{IK}\nabla_K\nabla_JV_0
    =
    G^{IK}
    \left(
        \partial_K\partial_JV_0
        -\Gamma^M{}_{KJ}\partial_MV_0
    \right).
    \label{eq:covariant_mass_matrix}
\end{equation}
Under field redefinitions, $(\mathcal M^2)^I{}_J$
transforms by similarity, leaving its eigenvalues
and hence the scalar contribution to the one-loop
effective potential invariant.
Although the connection term vanishes at the
tree-level vacua, it cannot in general be neglected
when computing the covariant effective potential
away from these vacua.

With the invariant measure in field space
$\mathcal D\phi\propto
\prod_x\sqrt{\det G}\,\dd^N\phi$,
the factor $\sqrt{\det G}$ cancels the factor
$(\det G)^{-1/2}$ arising from the Gaussian
integral over the fluctuations.
In four spacetime dimensions, the scalar contribution to the one-loop
effective potential at finite temperature is then
given by~\cite{Alonso:2022ffe,Alonso:2023jsi}
\begin{equation}
        V_1^{(s)}(\bar\phi,T;\kappa)
        =
        \frac{T}{2}
        \sum_{n=-\infty}^{\infty}
        \int\frac{\dd^3p}{(2\pi)^3}\,
       \operatorname{tr}
        \ln\left[
            (\omega_n^2+\mathbf p^2)\mathbf 1
            +\mathcal M^2
        \right],
    \label{eq:covariant_thermal_determinant}
\end{equation}
where $\omega_n=2\pi nT$ are the bosonic Matsubara
frequencies, and the trace is taken over the scalar
degrees of freedom (d.o.f.).
Including the contributions from the other particle
species, the one-loop effective potential can be
separated into the zero-temperature Coleman--Weinberg
contribution and the finite-temperature correction,
$V_1(\bar\phi,T;\kappa)
=V_{\rm CW}(\bar\phi;\kappa)
+V_T(\bar\phi,T;\kappa)$.
These terms take the usual
form~\cite{Coleman:1973jx,Dolan:1973qd,Quiros:1999jp}
\begin{equation}
    V_{\rm CW}
    =
    \sum_i
    \frac{n_i m_i^4}{64\pi^2}
    \left(
        \ln\frac{m_i^2}{\mu_R^2}-c_i
    \right),
    \label{eq:CW_potential}
\end{equation}
and
\begin{equation}
    V_T
    =
    \frac{T^4}{2\pi^2}
    \sum_i n_i
    J_{B/F}\left(\frac{m_i^2}{T^2}\right),
    \label{eq:thermal_potential}
\end{equation}
where $n_i$ denotes the number of d.o.f. with a positive
sign for bosons and a negative sign for fermions, and $\mu_R$ is the
renormalization scale.
In the $\overline{\rm MS}$ scheme and Landau gauge,
$c_i=3/2$ for scalars and fermions and $c_i=5/6$
for gauge bosons.
The thermal functions are defined by
\begin{equation}
    J_{B/F}(u)
    =
    \int_0^\infty\dd x\,x^2
    \ln\left(1\mp e^{-\sqrt{x^2+u}}\right),
    \label{eq:thermal_functions}
\end{equation}
where the upper and lower signs correspond to bosons
and fermions, respectively.
For gauge theories, the full field-dependent spectrum
is obtained from the corresponding gauge-fixed
quadratic action.

Although Eqs.~\eqref{eq:CW_potential}
and~\eqref{eq:thermal_potential} have the same form
as in theories with canonical kinetic terms,
the field-dependent masses entering these expressions
generally depend on the field-space geometry.
At fixed $V_0$ in the chosen field coordinates,
differentiation of Eq.~\eqref{eq:covariant_mass_matrix}
with respect to $\kappa$ yields
\begin{equation}
        \left.
        \partial_\kappa(\mathcal M^2)^I{}_J
        \right|_{V_0}
        =
        (\partial_\kappa G^{IK})
        \nabla_K\nabla_JV_0
       -G^{IK}
        (\partial_\kappa\Gamma^M{}_{KJ})
        \partial_MV_0.
    \label{eq:covariant_mass_response}
\end{equation}
Using the trace identity
$\partial_\kappa\operatorname{tr}f(A)
=\operatorname{tr}[f'(A)\partial_\kappa A]$
for a differentiable scalar function $f$,
the corresponding response of the scalar contribution
to the one-loop potential is
\begin{equation}
        \left.
        \partial_\kappa
        \left(V_{\rm CW}^{(s)}+V_T^{(s)}\right)
        \right|_{V_0}
       \quad=
        \operatorname{tr}
        \Bigg\{
        \Bigg[
            \frac{\mathcal M^2}{32\pi^2}
            \left(
                \ln\frac{\mathcal M^2}{\mu_R^2}
                -\mathbf 1
            \right)
            +\frac{T^2}{2\pi^2}
            J_B'\left(\frac{\mathcal M^2}{T^2}\right)
        \Bigg]
        \partial_\kappa\mathcal M^2
        \Bigg\},
    \label{eq:one_loop_potential_response}
\end{equation}
where matrix functions are defined in terms of the
eigenvalues of $\mathcal M^2$, and $J_B'$ denotes
differentiation with respect to its argument.
Thus, even when the tree-level potential $V_0$
is independent of $\kappa$, a deformation of the
field-space metric can modify the one-loop
effective potential through the scalar mass spectrum.

In the high-temperature limit $|m_i^2|/T^2\ll1$,
the leading field-dependent term in the scalar
thermal potential is given by
\begin{equation}
    V_T^{(s)}
    \simeq
    \frac{T^2}{24}\operatorname{tr}\mathcal M^2
    =
    \frac{T^2}{24}\Delta_GV_0,
    \label{eq:thermal_laplace_beltrami}
\end{equation}
where $\Delta_G=G^{IJ}\nabla_I\nabla_J$ is the
Laplace--Beltrami operator on the field manifold.
At fixed $V_0$, the response of the scalar thermal potential
to $\kappa$ is therefore
\begin{equation}
        \left.
        \partial_\kappa V_T^{(s)}
        \right|_{V_0}
        \simeq
        \frac{T^2}{24}
        \Big[
            (\partial_\kappa G^{IJ})
            \nabla_I\nabla_JV_0
            -G^{IJ}
            (\partial_\kappa\Gamma^K{}_{IJ})
            \partial_KV_0
        \Big].
    \label{eq:high_temperature_metric_response}
\end{equation}
Substituting this result into
Eq.~\eqref{eq:response_contributions} gives
the leading scalar thermal contribution to
$\mathcal I_V$ in the high-temperature limit,
\begin{equation}
        \mathcal I_V^{(s,T)}
        \simeq
        \frac{\Om T^2}{24}
        \int_0^\infty\dd r\,r^{d-1}
        \left[
            \partial_\kappa(\Delta_GV_0)(\phi_\kappa)
            -
            \partial_\kappa(\Delta_GV_0)(\phi_F)
        \right],
    \label{eq:indirect_thermal_response}
\end{equation}
where the partial derivatives are taken at fixed
field coordinates and temperature.

In contrast to the direct contribution $\mathcal I_G$,
which is weighted by the field gradients along the bounce, the scalar
thermal contribution in Eq.~\eqref{eq:indirect_thermal_response} depends
on the difference between the responses of the mass spectrum along the
bounce and at the false vacuum.
Even when
$\partial_\kappa G_{IJ}
\phi_\kappa^{I\prime}\phi_\kappa^{J\prime}\geq0$
along the entire bounce trajectory, which implies
$\mathcal I_G\geq0$, the sign of $\mathcal I_V$
is not fixed.
The two contributions can therefore have opposite
signs, and the sign of $\dd S_d/\dd\kappa$
is determined by their sum.

The high-temperature approximation, however, need
not be valid along the entire bounce trajectory.
In the numerical analysis below, we therefore retain
the full thermal functions in
Eq.~\eqref{eq:thermal_potential}.

\subsection{Thermal resummation and renormalization}
\label{sec:thermal_resummation}

At finite temperature, infrared-enhanced contributions
from the bosonic zero Matsubara modes require
resummation~\cite{Carrington:1991hz,Schicho:2021gca}.
In the Arnold--Espinosa prescription
~\cite{Arnold:1992rz}, these contributions are
accounted for by the daisy correction.
For the scalar sector, we define the thermally
corrected mass-squared matrix
\begin{equation}
    \overline{\mathcal M}^{\,2}
    =
    \mathcal M^2+\Pi,
    \label{eq:resummed_mass_matrix}
\end{equation}
where $\Pi^I{}_J(\bar\phi,T;\kappa)$ is the static
thermal self-energy matrix with one index raised
by the inverse field-space metric.
The scalar daisy contribution is then given by
\begin{equation}
    V_{\rm daisy}^{(s)}
    =
    -\frac{T}{12\pi}
    \operatorname{tr}
    \left[
        (\overline{\mathcal M}^{\,2})^{3/2}
        -(\mathcal M^2)^{3/2}
    \right].
    \label{eq:covariant_daisy}
\end{equation}

Since $\mathcal M^2$ and $\Pi$ need not commute,
we diagonalize their sum to obtain the thermally
corrected squared masses.
In the xSM application below, we approximate the
scalar thermal self-energies by the covariant Hessian
of the $T^2$ term in the high-temperature expansion
of $V_T$, as described in Appendix~\ref{app:matching}.
In gauge theories, the daisy contributions from
the longitudinal modes of the gauge bosons are
included separately.

The full effective potential is given by
\begin{equation}
    V_{\rm eff}(\bar\phi,T;\kappa)
    =
    V_0+V_{\rm CW}+V_{\rm CT}
    +V_T+V_{\rm daisy},
    \label{eq:full_thermal_potential}
\end{equation}
where $V_{\rm CT}$ denotes the counterterm potential.
In a scalar effective field theory (EFT) with a nontrivial field-space
metric, one-loop divergences may require counterterms for operators
absent from the tree-level potential.
In particular, the scalar contribution to the
ultraviolet divergence of the potential is
proportional to $\operatorname{tr}[(\mathcal M^2)^2]$,
whose field dependence is determined by both the
tree-level potential and the field-space
geometry~\cite{Alonso:2015fsp,Alonso:2016btr}.
The counterterms must therefore include the operators required at the
order considered in the EFT.

The renormalization conditions must be specified
when comparing theories with different values of
$\kappa$.
Fixing the coefficients of $V_0$ does not generally
preserve the zero-temperature vacuum structure
and mass spectrum once radiative corrections are
included.
Imposing the same zero-temperature renormalization conditions
at different values of $\kappa$ can therefore
introduce additional $\kappa$ dependence into the
potential parameters or counterterms.
This dependence must be included in $\mathcal I_V$
when evaluating the response of the bounce action.
The explicit counterterms and renormalization
conditions are specified for the phenomenological
model considered below.

In the following analysis, we calculate the bounce using the tree-level
field-space metric and the effective potential including radiative and
thermal corrections.
Loop-induced corrections to the derivative terms
in the effective action are neglected.
Within this approximation, the direct and indirect
contributions of field-space geometry to the bounce
action can be examined separately in the chosen
field coordinates.
A systematic calculation of the nucleation rate
beyond this approximation requires a consistent
treatment of derivative corrections and fluctuation
determinants~\cite{Gould:2021ccf,Ekstedt:2022tqk,Bernardo:2026tki}.
In gauge theories, covariance under scalar field
redefinitions should also be distinguished from
gauge independence, which requires the nucleation
rate to be independent of the gauge-fixing parameter
up to higher-order corrections~\cite{Nielsen:1975fs,Hirvonen:2021zej}.

\section{Singlet-extended Standard Model with noncanonical kinetic terms}
\label{sec:xsm}

In this section, we investigate the effects of field-space
geometry on electroweak bubble nucleation in the
xSM.
We introduce a dimension-six derivative operator that generates a
nontrivial field-space metric and specify the renormalization
conditions, phenomenological constraints, and benchmarks used to compare
the direct and indirect contributions to the bounce action.

\subsection{Model and field-space geometry}

The xSM is a minimal extension of the SM that can
accommodate a strong first-order electroweak phase
transition~\cite{Profumo:2007wc,Espinosa:2011ax,
Curtin:2014jma,Profumo:2014opa,Gould:2019qek,
Niemi:2021qvp,Niemi:2024axp,Niemi:2024vzw,Braathen:2025svl}.
Higher-dimensional
derivative operators can generate nonzero
field-space curvature, as has been demonstrated in
the context of multifield inflation~\cite{Renaux-Petel:2015mga}.
Motivated by this observation, we extend the xSM
by introducing the gauge-invariant dimension-six
derivative operator $S^2(D_\mu H)^\dagger D^\mu H$,
where $D_\mu$ is the electroweak covariant derivative.
The scalar sector consists of the Higgs doublet $H$
and a real singlet $S$, with the Lagrangian
\begin{align}
 \mathcal{L}_{\rm scalar}
 &= -A(S)(D_\mu H)^\dagger D^\mu H
 - \frac{1}{2}\partial_\mu S\partial^\mu S
 - V_0(H,S), \qquad
 A(S) = 1 + \frac{c_{SH} S^2}{\Lambda^2},
 \label{eq:A}\\
 V_0
 &= -\mu_h^2 H^\dagger H
 + \lambda_h(H^\dagger H)^2
 + \frac{1}{2}\mu_s^2 S^2
 + \frac{1}{4}\lambda_s S^4
 + \lambda_{hs}(H^\dagger H)S^2
 + \frac{a_1}{2}
 \left(H^\dagger H-\frac{v^2}{2}\right)S.
 \label{eq:xpotential}
\end{align}
Here $c_{SH}$ is a dimensionless Wilson coefficient
and $\Lambda$ is the EFT cutoff scale.
The dimension-six derivative operator preserves
the $\mathbb{Z}_2$ symmetry $S\to-S$, which is
softly broken by the term proportional to $a_1$.
The coefficient of the term linear in $S$ is chosen so that
$(h,s)=(v,0)$ is a stationary point of the
tree-level potential for $\mu_h^2=\lambda_hv^2$.
For simplicity, we set the coefficient of the
cubic term $S^3$ to zero at tree level.

For the neutral background fields
$H=(0,h/\sqrt{2})^T$ and $S=s$, with the gauge
fields set to zero, the kinetic terms and the
tree-level potential reduce to
\begin{align}
 \mathcal{L}_{\rm kin}
 &= -\frac{1}{2}A(s)(\partial h)^2
 - \frac{1}{2}(\partial s)^2,\\
 V_0(h,s)
 &= -\frac{1}{2}\mu_h^2 h^2
 + \frac{1}{4}\lambda_h h^4
 + \frac{1}{2}\mu_s^2 s^2
 + \frac{1}{4}\lambda_s s^4
 + \frac{1}{2}\lambda_{hs} h^2 s^2
 + \frac{a_1}{4}(h^2-v^2)s.
 \label{eq:neutralV}
\end{align}
The corresponding field-space metric is
$G_{IJ}=\operatorname{diag}(A,1)$, with nonzero
Christoffel symbols
$\Gamma^h{}_{hs}=\Gamma^h{}_{sh}=\partial_s A/(2A)$
and $\Gamma^s{}_{hh}=-\partial_s A/2$.
The Ricci scalar of the two-dimensional field space
spanned by $h$ and $s$ is
\begin{equation}
    \mathcal{R}
    =
    -\frac{2}{\sqrt{A}}
    \frac{\dd^2\sqrt{A}}{\dd s^2}
    =
    -\frac{2c_{SH}}{\Lambda^2 A^2}.
    \label{eq:xcurvature}
\end{equation}
Thus, for $A(s)>0$, the field space has negative
curvature for $c_{SH}>0$ and positive curvature
for $c_{SH}<0$.
The three Higgs Goldstone modes are included in the calculation of the
field-dependent scalar masses in Appendix~\ref{app:matching}.

The coupled bounce equations in
Eq.~\eqref{eq:eom} take the explicit form
\begin{align}
 h''+\frac{d-1}{r}h'
 +\frac{\partial_s A}{A}h's'
 &=\frac{1}{A}\partial_h V_{\rm eff},\nonumber\\
 s''+\frac{d-1}{r}s'
 -\frac{\partial_s A}{2}h^{\prime 2}
 &=\partial_s V_{\rm eff},
 \label{eq:xeom}
\end{align}
with $h'(0)=s'(0)=0$ and both fields approaching
their false vacuum values as $r\to\infty$.
For the field-space metric to be positive definite, we require $A(s)>0$.
For $c_{SH}<0$, this condition restricts the singlet
field to $|s|<\Lambda/\sqrt{|c_{SH}|}$,
independently of the boundedness of the scalar
potential.
All bounce solutions considered below satisfy
this condition.

If the effective potential is held fixed, the response
of the bounce action to $c_{SH}$ follows directly
from Eq.~\eqref{eq:response}.
Since
$\partial_{c_{SH}}G_{IJ}
\phi^{I\prime}\phi^{J\prime}
=s^2h^{\prime 2}/\Lambda^2$,
we obtain
\begin{equation}
    \left.
    \frac{\dd S_d}{\dd c_{SH}}
    \right|_{V_{\rm eff}}
    =
    \frac{\Om}{2\Lambda^2}
    \int_0^\infty\dd r\,r^{d-1}s^2h^{\prime 2}
    \geq0.
    \label{eq:xresponse}
\end{equation}
Therefore, at fixed effective potential, both
the thermal bounce action $S_3/T$ and the
quantum bounce action $S_4$ are
nondecreasing functions of $c_{SH}$ along
any smooth branch of bounce solutions.
When the metric dependence of the effective
potential is taken into account, however, the
potential contribution $\mathcal I_V$ must also
be included.
These two contributions will be examined separately
in the following analysis.

In contrast to the axion--dilaton model,
negative field-space curvature in the present
model is associated with an increase in the
bounce action at fixed effective potential.
This illustrates that the sign of the
field-space curvature alone does not determine
whether vacuum decay is enhanced or suppressed.

\subsection{Benchmark setup and effective potential}

The electroweak minimum of $V_0$ is located at
$(h,s)=(v,0)$, with $v=\sqrt{\mu_h^2/\lambda_h}$.
Since $A(0)=1$, the neutral scalar fluctuations are
canonically normalized at this minimum, and their
tree-level mass-squared matrix reads
\begin{equation}
        \mathcal{M}_0^2
        =
        \begin{pmatrix}
            2\lambda_hv^2 & a_1v/2 \\
            a_1v/2 & \mu_s^2+\lambda_{hs}v^2
        \end{pmatrix}
        \equiv
        \begin{pmatrix}
            m_h^2 & a_1v/2 \\
            a_1v/2 & m_s^2
        \end{pmatrix}.
\end{equation}
The Higgs--singlet mixing angle satisfies
$\tan 2\theta=a_1v/(m_s^2-m_h^2)$.
We fix $m_h=125\,\GeV$ and $v=246\,\GeV$,
and express the parameters of the scalar
potential as
\begin{equation}
    \lambda_h=\frac{m_h^2}{2v^2},
    \qquad
    \mu_h^2=\lambda_hv^2,
    \qquad
    \mu_s^2=m_s^2-\lambda_{hs}v^2.
    \label{eq:tree_matching}
\end{equation}
The remaining input parameters are $m_s$,
$\lambda_s$, $\lambda_{hs}$, $a_1$,
$c_{SH}$, and $\Lambda$.
For our numerical analysis, we fix
\begin{equation}
    (m_s,\lambda_s,a_1,\Lambda)
    =
    (218\,\GeV,\,2,\,1\,\GeV,\,800\,\GeV),
    \label{eq:inputs}
\end{equation}
leaving $\lambda_{hs}$ and $c_{SH}$ as the
varying parameters.
With these parameters, the Higgs--singlet mixing
is small, $|\sin\theta|\simeq3.9\times10^{-3}$,
so that $m_h$ and $m_s$ closely approximate the
tree-level masses of the SM-like Higgs boson
and the singlet-like scalar, respectively.

For the benchmarks considered here,
$\mu_s^2<0$, and the tree-level potential
exhibits two singlet minima along the $h=0$
direction.
The soft $\mathbb{Z}_2$-breaking term proportional
to $a_1$ lifts their degeneracy, favoring the
minimum with positive $s$.
We focus on the FOPT from
this singlet phase to the electroweak phase.
Increasing $\lambda_{hs}$ reduces the tree-level
energy difference between the two phases and
increases the barrier height relative to the
singlet minimum, while leaving the scalar mass
matrix at the electroweak vacuum unchanged.
To investigate the effects of noncanonical
kinetic terms for different potential barriers,
we select three benchmark points:
\begin{equation*}
    \text{BP1}:~\lambda_{hs}=1.1045,\quad
    \text{BP2}:~\lambda_{hs}=1.1445,\quad
    \text{BP3}:~\lambda_{hs}=1.1500.
\end{equation*}

All three benchmarks satisfy the tree-level
boundedness conditions,
$\lambda_h,\lambda_s>0$ and
$\lambda_{hs}>-\sqrt{\lambda_h\lambda_s}$~\cite{Kannike:2012pe},
as well as the tree-level perturbative unitarity
bounds on the scalar quartic couplings
~\cite{Robens:2015gla,Chen:2017qcz}.
The small Higgs--singlet mixing results in
negligible tree-level deviations in the couplings
of the SM-like Higgs boson to fermions and gauge
bosons.
Even in the absence of mixing, the Higgs portal
interaction can mediate pair production of
singlet-like scalars via gluon fusion, while the
dimension-six derivative operator contributes to
their pair production via vector boson fusion.
Further theoretical and phenomenological
constraints are discussed in
Appendix~\ref{app:pheno}.

We calculate the one-loop finite-temperature
effective potential~\eqref{eq:full_thermal_potential}
in the Landau gauge at the renormalization scale
$\mu_R=m_t=173\,\GeV$, including the contributions from the neutral
scalars, Goldstone bosons, electroweak gauge
bosons, and charged SM fermions.
The full thermal functions are retained, and
daisy resummation is performed following the
Arnold--Espinosa prescription~\cite{Arnold:1992rz}.
The infrared singularities associated with massless
Goldstone bosons at the electroweak vacuum~\cite{Martin:2014bca,Elias-Miro:2014pca} are
regulated using an infrared scale
$m_{\rm IR}=m_h$~\cite{Friedlander:2020tnq,Zhou:2022mlz}.
We retain the real part of the effective potential
when field-dependent squared masses become
negative~\cite{Alonso:2023jsi,Oikonomou:2024jms}.

Following Ref.~\cite{Chen:2017qcz}, we impose eight
zero-momentum renormalization conditions on the
zero-temperature effective potential at
$(h,s)=(v,0)$, requiring that the vacuum expectation
values, the neutral scalar mass-squared matrix,
and the $hss$, $sss$, and $ssss$ couplings
retain their tree-level values.
The field-dependent mass spectra, thermal
self-energies, infrared regularization prescription,
and explicit expressions for the counterterms
are given in Appendix~\ref{app:matching}.

\subsection{Direct kinetic effects on bounce actions and percolation}
\label{sec:direct_effects}

To distinguish the direct kinetic effects of
the field-space metric from its indirect effects
through the effective potential, we consider
three computational setups.
Here and hereafter, $V_{\rm eff}^{(c_{SH})}$
denotes the effective potential~\eqref{eq:full_thermal_potential} evaluated at
the indicated value of $c_{SH}$.

\begin{itemize}
    \item Setup I:
    $G_{IJ}=\operatorname{diag}(1,1)$, with
    the reference effective potential
    $V_{\rm eff}^{(0)}$;

    \item Setup II:
    $G_{IJ}=\operatorname{diag}(A,1)$, with
    the reference effective potential
    $V_{\rm eff}^{(0)}$ held fixed as
    $c_{SH}$ varies;

    \item Setup III:
    $G_{IJ}=\operatorname{diag}(A,1)$, with
    the covariant one-loop effective potential
    $V_{\rm eff}^{(c_{SH})}$.
\end{itemize}
The comparison between Setups I and II
isolates the direct kinetic effect of the
field-space metric at fixed effective potential,
while that between Setups II and III at the
same value of $c_{SH}$ isolates the additional
contribution from the metric dependence of
the effective potential.

\begin{figure}[tbp]
    \centering
    \includegraphics[width=0.80\linewidth]{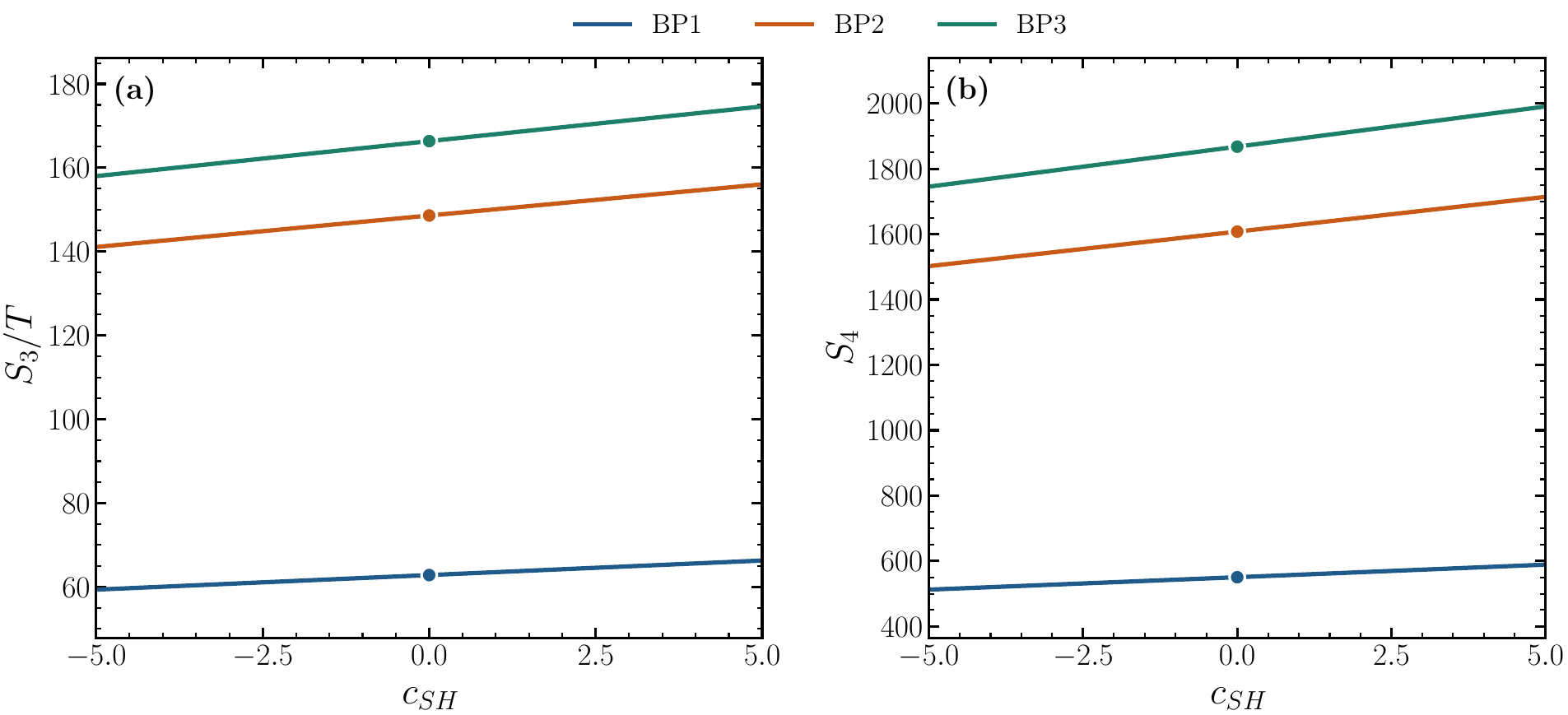}
    \caption{Dependence of the bounce actions on the Wilson coefficient $c_{SH}$ for BP1--BP3 at $T=60\,\GeV$. For each benchmark, the effective potential is held fixed at $V_{\rm eff}^{(0)}$. The filled circles indicate the canonical limit ($c_{SH}=0$).
    (a) $O(3)$-symmetric thermal bounce action $S_3/T$.
    (b) $O(4)$-symmetric action estimate $S_4$.}
    \label{fig:xresponse}
\end{figure}

In this subsection, we compare Setups I and II
for all three benchmarks.
We solve the coupled bounce equations~\eqref{eq:xeom}
using the numerical method described in
Appendix~\ref{app:numerics}.
According to Eq.~\eqref{eq:xresponse}, both
the $O(3)$ thermal bounce action $S_3/T$ and
the $O(4)$-symmetric action estimate $S_4$ are nondecreasing functions
of $c_{SH}$ at fixed effective potential
and temperature.
To test this prediction, we fix $T=60\,\GeV$
and vary $c_{SH}$ over the interval $[-5,5]$.
As shown in Fig.~\ref{fig:xresponse}, both
actions increase monotonically with $c_{SH}$, exhibiting an approximately linear dependence over the range considered.

To understand this behavior, we perform a
weak-curvature expansion of the bounce action
around $c_{SH}=0$ and obtain
\begin{equation}
    S_d(c_{SH})-S_d(0)
    =
    \frac{\Omega_{d-1}c_{SH}}{2\Lambda^2}
    \int_0^\infty dr\,r^{d-1}s_0^2h_0'^2
    +\mathcal O(c_{SH}^2),
    \label{eq:xlinear}
\end{equation}
where $h_0(r)$ and $s_0(r)$ denote the
bounce profiles in the canonical limit.
The coefficient of the linear term is
nonnegative, and its magnitude is determined
by the overlap between the singlet-field
profile and the Higgs-field gradients.
A direct numerical comparison further confirms
that the action derivatives obtained from
Eq.~\eqref{eq:xresponse} are in excellent
agreement with centered finite differences
of the numerical bounce actions for both
the $O(3)$ and $O(4)$ cases.

\begin{figure}[tbp]
    \centering
    \includegraphics[width=\linewidth]
    {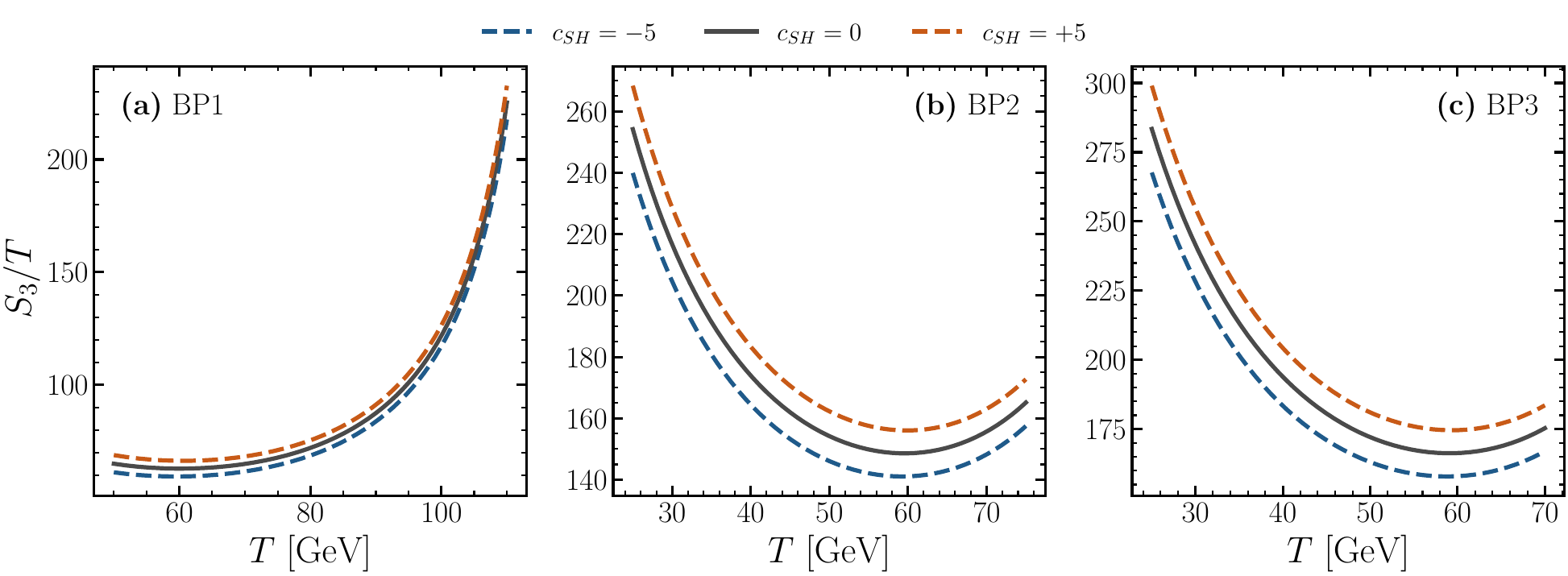}
    \caption{Temperature dependence of the thermal bounce action $S_3/T$ for BP1--BP3 with $c_{SH}=-5,0,+5$. For each benchmark, all three curves are computed using the same reference effective potential $V_{\rm eff}^{(0)}$.}
    \label{fig:xactions}
\end{figure}

Figure~\ref{fig:xactions} shows the temperature
dependence of the thermal bounce actions $S_3/T$
for BP1--BP3 with $c_{SH}=-5,0,+5$.
The actions exhibit a U-shaped dependence on temperature, associated with the persistence of the
potential barrier between the metastable singlet
phase and the electroweak phase down to zero
temperature~\cite{Megevand:2016lpr,Kanemura:2024pae}.
For all three benchmarks, the ordering of the
curves remains unchanged throughout the
temperature range considered, with larger
$c_{SH}$ corresponding to larger bounce actions.
At $T=60\,\GeV$, setting
$c_{SH}=-5$ ($+5$) reduces (increases) $S_3/T$
by approximately $5\%$ relative to the canonical
case.
The corresponding changes in the $O(4)$ action
estimates are somewhat larger, amounting to
approximately $6.5\%$--$7\%$.
However, $S_4$ remains substantially larger than
$S_3/T$, indicating that thermal nucleation
dominates over quantum tunneling under these
conditions.
We therefore focus on thermal nucleation
in the subsequent percolation analysis.

\begin{figure}[tbp]
    \centering
    \includegraphics[width=\linewidth]
    {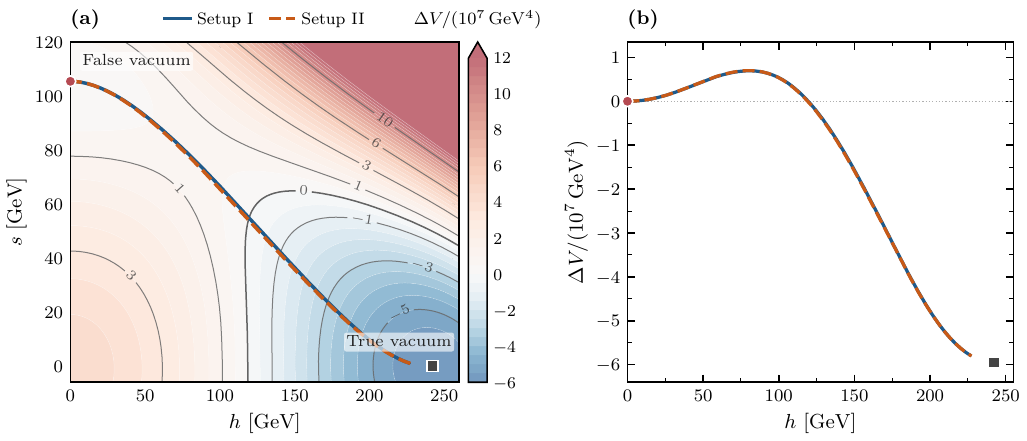}
    \caption{Comparison of the $O(3)$-symmetric bounce solutions in Setups I and II for BP2 at $T=60\,\GeV$, with $c_{SH}=+5$ in Setup II. Here, $\Delta V=V_{\rm eff}^{(0)}-V_F$ denotes the reference effective potential relative to the false vacuum. The red circles and black squares mark the false and true vacua, respectively.
    (a) Bounce trajectories in the $(h,s)$ plane, overlaid on contours of $\Delta V$.
    (b) $\Delta V$ along the two bounce trajectories as a function of $h$.}
    \label{fig:threecontours}
\end{figure}

To gain further insight into the direct kinetic effects, we
compare the $O(3)$ bounce solutions for BP2
at $T=60\,\GeV$, with $c_{SH}=+5$ in Setup II.
As shown in Fig.~\ref{fig:threecontours}(a), the
two bounce trajectories nearly coincide in
the $(h,s)$ field space.
The values of the reference effective potential
along the two trajectories also nearly coincide,
as shown in Fig.~\ref{fig:threecontours}(b).
Despite these similarities, the bounce actions
differ appreciably.
As follows from Eq.~\eqref{eq:xresponse},
the action response is determined by the
overlap between the singlet-field profile
and the Higgs-field gradients across the
bubble wall.
This illustrates that the field-space metric
can modify the bounce action even when the bounce
trajectories in field space and the corresponding potential
profiles remain nearly unchanged.

Although the relative changes in the thermal
bounce action are moderate, their effects on
bubble nucleation can be substantial.
The thermal nucleation rate per unit volume
is approximated by
\begin{equation}
    \Gamma_3(T)\simeq T^4 e^{-B(T)},
    \label{eq:rate}
\end{equation}
where $B(T)\equiv S_3(T)/T$ is the thermal
bounce action.
At fixed temperature, the ratio of the nucleation
rates for noncanonical and canonical kinetic
terms is therefore
\begin{equation}
    \frac{\Gamma_3^{(c_{SH})}}{\Gamma_3^{(0)}}
    \simeq
    \exp\left[-\left(B^{(c_{SH})}-B^{(0)}\right)\right],
    \label{eq:rate_ratio}
\end{equation}
where the superscripts indicate the values of $c_{SH}$.
For $c_{SH}=-5$ at $T=60\,\GeV$, the approximately
$5\%$ reductions in the bounce action enhance
the nucleation rate by factors of $32$,
$1.8\times10^3$, and $4.2\times10^3$ for BP1,
BP2, and BP3, respectively.

To determine whether the phase transition percolates, we calculate the probability of finding a point still in the false vacuum~\cite{Guth:1979bh,Guth:1981uk,Guth:1982pn,Enqvist:1991xw,Turner:1992tz},
\begin{equation}
    P(t)=e^{-I(t)},
\end{equation}
where $I(t)$ is the fractional extended volume
of true vacuum bubbles.
Using the adiabatic time--temperature relation
$\dd t=-\dd T/[TH(T)]$ and assuming a constant bubble wall
velocity $v_w$, we obtain
\begin{equation}
    I(T)
    =
    \frac{4\pi v_w^3}{3}
    \int_T^{T_c}
    \frac{\dd T'\,\Gamma_3(T')}
    {H(T')T^{\prime 4}}
    \left[
        \int_T^{T'}
        \frac{\dd T''}{H(T'')}
    \right]^3,
    \label{eq:IT}
\end{equation}
where $T_c$ is the critical temperature at which
the two phases are degenerate.
Including the radiation and vacuum energy
contributions, we approximate the Hubble
expansion rate by
\begin{equation}
    H^2(T)
    \simeq
    \frac{
        (\pi^2/30)g_*T^4+\Delta V_{\rm vac}(T)
    }{3 M_{\rm Pl}^2},
    \label{eq:H}
\end{equation}
where $g_*=106.75$ is the number of relativistic d.o.f. in the plasma,
$M_{\rm Pl}=2.435\times10^{18}\,\GeV$ is the
reduced Planck mass, and
$\Delta V_{\rm vac}(T)=V_F(T)-V_T(T)$ denotes the
potential difference between the false and true vacua.
We set the bubble wall velocity to $v_w=1$,
corresponding to maximal bubble growth and
hence the most favorable conditions for percolation.

To estimate the percolation temperature $T_p$, we use
the conventional threshold for the formation of an
infinite connected cluster of bubbles~\cite{Rintoul:1997tze},
\begin{equation}
    I(T_p)=0.34.
    \label{eq:percolation_condition}
\end{equation}
In the presence of significant supercooling,
percolation alone does not guarantee the
completion of the phase transition.
The physical volume of the false vacuum
scales as $V_\text{false}\propto a^3(t)P(t)$,
where $a(t)$ is the cosmological scale factor.
This volume must also decrease~\cite{Ellis:2018mja,Athron:2023mer},
requiring~\cite{Turner:1992tz}
\begin{equation}
    \frac{1}{V_\text{false}}\frac{\dd V_\text{false}}{\dd t} < 0
    \quad\Longleftrightarrow\quad
    \frac{\dot I}{H}
    =-T\frac{\dd I}{\dd T}>3,
    \label{eq:volume}
\end{equation}
where the dot denotes differentiation with respect
to cosmic time.
In this work, we adopt this
condition at $T_p$ as a
conservative criterion for transition
completion~\cite{Athron:2022mmm}.

\begin{figure}[tbp]
    \centering
    \includegraphics[width=\linewidth]{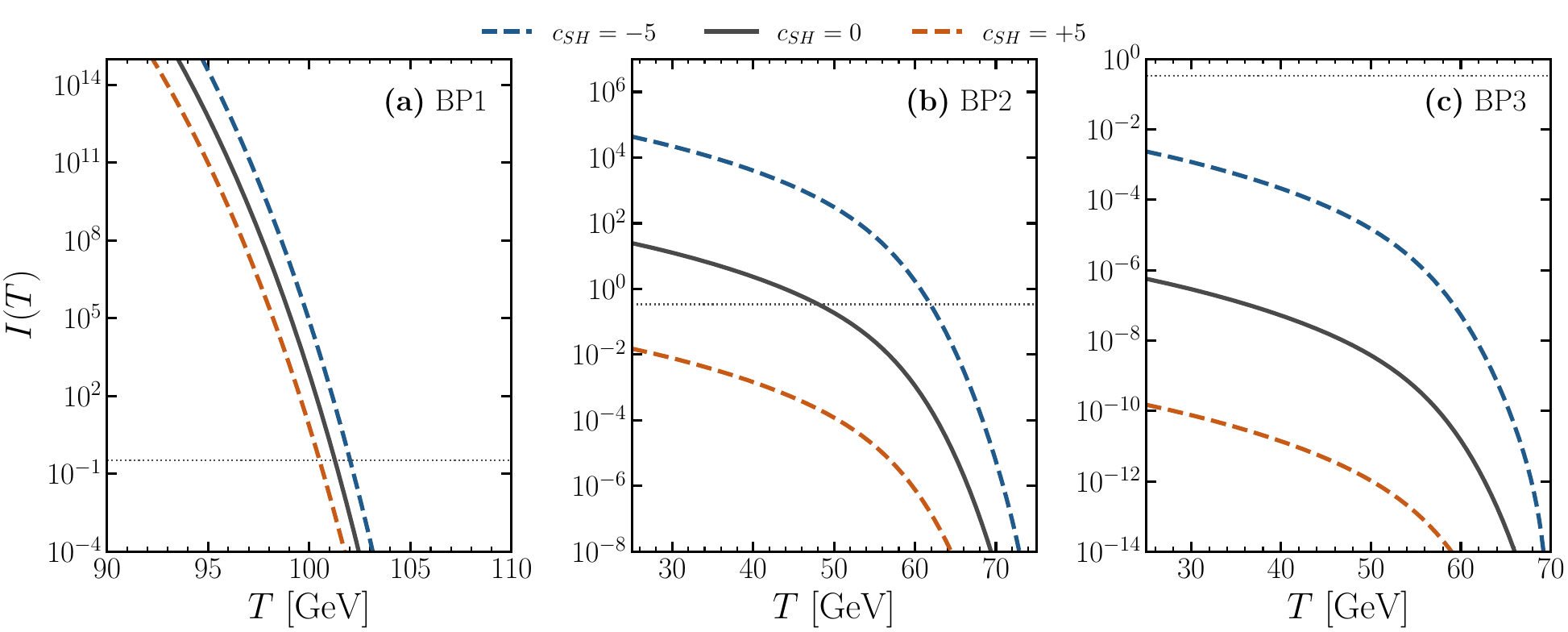}
    \caption{Temperature dependence of the percolation integral $I(T)$ for BP1--BP3 at fixed effective potential, with $c_{SH}=-5,0,+5$ and $v_w=1$. The horizontal dotted lines indicate the percolation threshold $I=0.34$.}
    \label{fig:percolation}
\end{figure}

\begin{table}[tbp]
    \caption{Percolation temperatures $T_p$ in
    GeV for the three benchmarks at fixed
    effective potential.
    A dash indicates that the percolation
    threshold is not reached.}
    \label{tab:Tp}
    \begin{ruledtabular}
    \begin{tabular}{crrr}
        Benchmark
        & $c_{SH}=-5$
        & $c_{SH}=0$
        & $c_{SH}=+5$ \\
        \hline
        BP1 & $102.02$ & $101.27$ & $100.50$ \\
        BP2 & $61.90$  & $48.08$  & --- \\
        BP3 & ---     & ---     & --- \\
    \end{tabular}
    \end{ruledtabular}
\end{table}

Figure~\ref{fig:percolation} shows the temperature
dependence of $I(T)$ for the three benchmarks,
with the corresponding percolation temperatures
listed in Table~\ref{tab:Tp}.
For BP1, percolation occurs for all three choices
of $c_{SH}$, with $T_p$ varying only between
$100.50$ and $102.02\,\GeV$.
All three cases also satisfy the completion
criterion in Eq.~\eqref{eq:volume}.
In contrast, BP3 fails to reach the percolation
threshold in all three cases, despite the
enhancement of the nucleation rate for
$c_{SH}=-5$.

The effects of noncanonical kinetic terms are
particularly pronounced for BP2.
In the canonical case, percolation occurs at
$T_p=48.08\,\GeV$, while setting $c_{SH}=-5$
raises the percolation temperature to
$T_p=61.90\,\GeV$.
Both cases satisfy the completion criterion
in Eq.~\eqref{eq:volume}.
For $c_{SH}=+5$, however, $I(T)$ remains below
the percolation threshold even in the
zero-temperature limit, indicating that
thermal nucleation is insufficient to achieve
percolation.

These results show that, even at fixed effective
potential, noncanonical kinetic terms can change
the nucleation rate by orders of magnitude while
modifying the bounce action by only a few percent,
thereby qualitatively altering the outcome of
the phase transition.

\subsection{Metric-dependent corrections to the effective potential}
\label{sec:indirect_effects}

We now examine the indirect effects arising from
the metric dependence of the effective potential by
comparing Setups II and III for all three benchmarks
at $c_{SH}=+5$.
Using Setup I as the canonical reference, we define
\begin{equation}
\begin{aligned}
    \Delta B_G(T)&=B_{\rm II}(T)-B_{\rm I}(T),\\
    \Delta B_V(T)&=B_{\rm III}(T)-B_{\rm II}(T).
\end{aligned}
\label{eq:deltaB_setups}
\end{equation}
Thus $\Delta B_G$ measures the change in the bounce
action when the field-space metric is varied at fixed effective
potential, and $\Delta B_V$ measures the change when the
potential is varied at fixed metric.

\begin{figure*}[tbp]
    \centering
    \includegraphics[width=\textwidth]{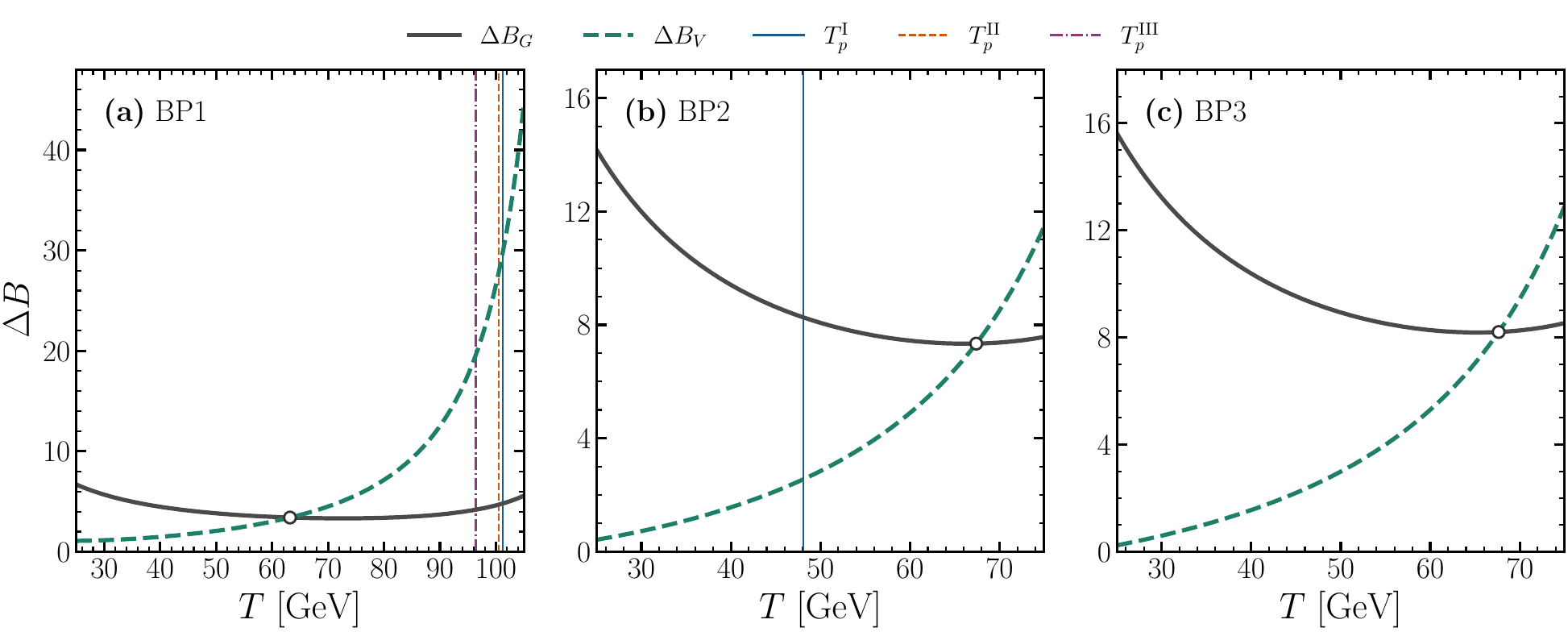}
    \caption{Temperature dependence of the direct kinetic
correction $\Delta B_G$ and the indirect potential
correction $\Delta B_V$ to $S_3/T$ for (a) BP1,
(b) BP2, and (c) BP3, with $c_{SH}=+5$ in
Setups II and III.
Open circles mark the temperatures at which
$\Delta B_G=\Delta B_V$.
Vertical lines indicate the percolation temperatures
in Setups I--III.
For BP2, percolation occurs only in Setup I,
while BP3 does not percolate in any of the
three setups.}
    \label{fig:deltaB_temperature}
\end{figure*}

Figure~\ref{fig:deltaB_temperature} shows that the direct
kinetic and indirect potential corrections are both positive
over the temperature ranges considered.
For all three benchmarks, $\Delta B_G$ dominates at low temperatures, whereas $\Delta B_V$ grows
with temperature and eventually exceeds $\Delta B_G$.
The increase in $\Delta B_G$ with decreasing
temperature has the same origin as the
low-temperature behavior of the U-shaped
$S_3/T$ curves in Fig.~\ref{fig:xactions}.
As the effective potential approaches its
zero-temperature form, the kinetic correction
to $S_3$ becomes nearly constant, leading to
an approximate $1/T$ dependence of $\Delta B_G$ in this regime.
In contrast, $\Delta B_V$ acquires an additional
explicit temperature dependence through the
thermal and daisy corrections to the effective
potential.

To identify the dominant contribution to the
growth of $\Delta B_V$ with temperature, we write
$\delta V_{\rm eff}\equiv V_{\rm eff}^{(+5)}
-V_{\rm eff}^{(0)}=\sum_j\delta V_j$,
where $j$ labels the contributions listed in
Table~\ref{tab:deltaB_components}.
At fixed field-space metric, we interpolate between the
two potentials using $V_u=V_{\rm eff}^{(0)}
+u\,\delta V_{\rm eff}$ with $0\leq u\leq1$.
Integrating Eq.~\eqref{eq:response_general} along this
path gives $\Delta B_V=\sum_j\Delta B_j$, with
\begin{equation}
    \Delta B_j=\frac{4\pi}{T}\int_0^1\dd u
    \int_0^\infty\dd r\,r^2
    \left[\delta V_j(\phi_u(r);T)
    -\delta V_j(\phi_{F,u};T)\right].
    \label{eq:deltaB_components}
\end{equation}
Here $\phi_u$ and $\phi_{F,u}$ denote the bounce solution
and the false vacuum of $V_u$, respectively.

\begin{table*}[tbp]
    \caption{Direct kinetic correction $\Delta B_G$
and indirect potential correction $\Delta B_V$
to $S_3/T$ at two temperatures for each benchmark,
with $c_{SH}=+5$ in Setups II and III.
The four contributions to $\Delta B_V$ are
evaluated using Eq.~\eqref{eq:deltaB_components}.
CW + CT denotes the sum of the Coleman--Weinberg
and counterterm contributions.
The thermal contribution excludes the daisy
terms, while the scalar daisy contribution
includes the Goldstone modes.}
    \label{tab:deltaB_components}
    \begin{ruledtabular}
    \begin{tabular}{ccrrrrrr}
     & & & \multicolumn{4}{c}{Contributions to $\Delta B_V$} & \\
     \cline{4-7}
     Benchmark & $T\,[\GeV]$ & $\Delta B_G$
        & CW + CT & Thermal & Scalar daisy & Gauge daisy
        & $\Delta B_V$ \\
        \hline
        BP1 & $60$ & $3.47$
        & $0.51$ & $0.72$ & $1.85$ & $-0.07$ & $3.00$ \\
            & $97$ & $4.24$
        & $1.87$ & $3.71$ & $15.18$ & $-0.24$ & $20.52$ \\
        BP2 & $25$ & $14.17$
        & $-0.05$ & $0.08$ & $0.41$ & $-0.02$ & $0.42$ \\
            & $75$ & $7.57$
        & $0.53$ & $2.80$ & $8.32$ & $-0.18$ & $11.47$ \\
        BP3 & $25$ & $15.62$
        & $-0.27$ & $0.08$ & $0.45$ & $-0.02$ & $0.24$ \\
            & $70$ & $8.26$
        & $0.27$ & $2.43$ & $6.89$ & $-0.16$ & $9.44$ \\
    \end{tabular}
    \end{ruledtabular}
\end{table*}

As shown in Table~\ref{tab:deltaB_components},
the scalar daisy contribution accounts for
approximately $70\%$--$76\%$ of the increase
in $\Delta B_V$ between the two temperatures
considered for each benchmark.
The field-space metric enters this contribution through both the field-dependent mass matrix
$\mathcal M^2$ and the thermal self-energy
matrix $\Pi$ [Eqs.~\eqref{eq:resummed_mass_matrix}
and \eqref{eq:covariant_daisy}].
While $\mathcal M^2$ appears in both terms of
Eq.~\eqref{eq:covariant_daisy}, $\Pi$ enters only
through the resummed mass matrix
$\overline{\mathcal M}^{\,2}=\mathcal M^2+\Pi$.
In the approximation adopted here, the
metric-induced shift in the thermal self-energies,
$\delta\Pi$, scales as $T^2$ at fixed background
fields, contributing to the rapid growth of
the scalar daisy contribution to $\Delta B_V$
with temperature.

\begin{figure*}[tbp]
    \centering
    \includegraphics[width=\textwidth]{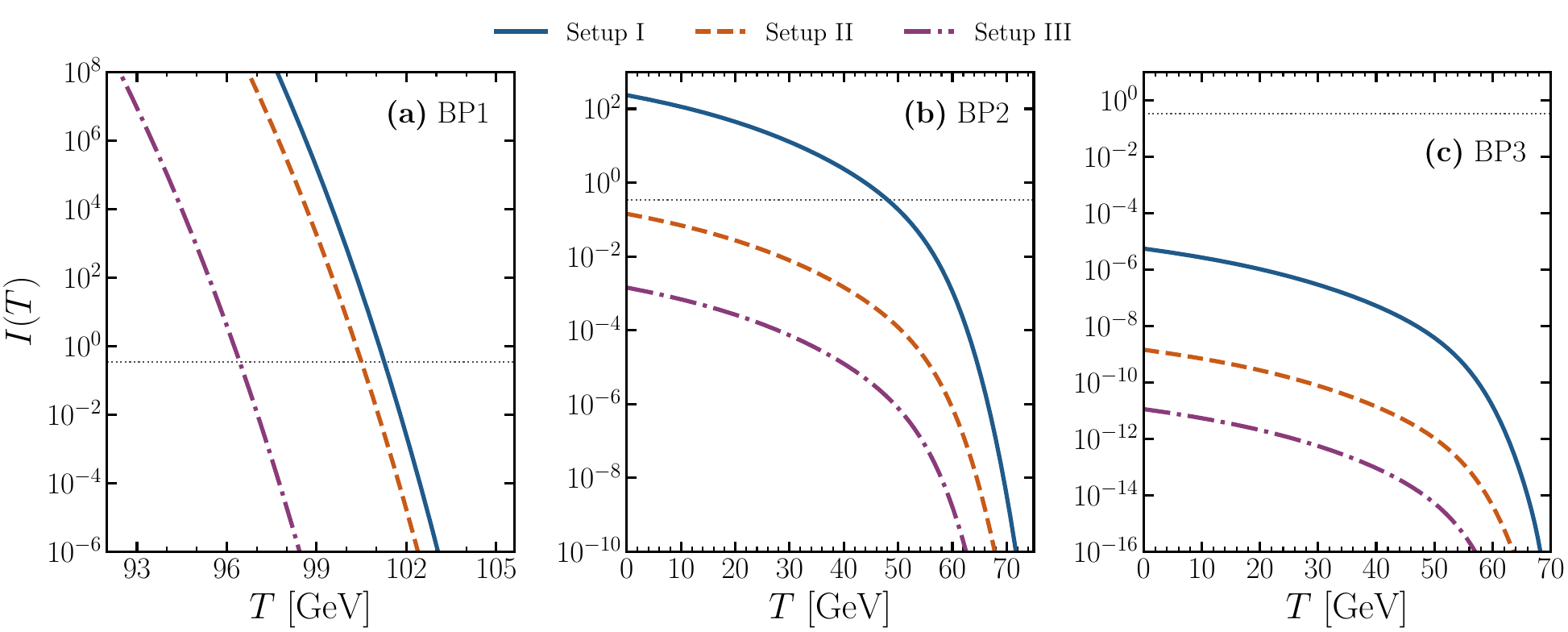}
    \caption{Temperature dependence of the percolation
integral $I(T)$ for (a) BP1, (b) BP2, and (c) BP3
in Setups I--III.
We take $v_w=1$ throughout and $c_{SH}=+5$
in Setups II and III.
The horizontal dotted lines mark the percolation
threshold $I=0.34$.}
    \label{fig:threeactions_percolation}
\end{figure*}

Owing to the exponential dependence of the
nucleation rate on $S_3/T$, these corrections
can have a significant impact on the outcome
of the phase transition.
At the respective percolation temperatures of
Setup I, $T_p^{\rm I}$, the combined corrections
increase $S_3/T$ by approximately $35$ for BP1
and $11$ for BP2, suppressing the nucleation
rate by approximately 15 and 5 orders of
magnitude, respectively.
As shown in Fig.~\ref{fig:threeactions_percolation},
despite the much stronger suppression of the
nucleation rate for BP1, the percolation
temperature decreases by only about $5\,\GeV$
from Setup I to Setup III.
This is because $T_p^{\rm I}$ lies on the
steep high-temperature branch of the U-shaped
$S_3/T$ curve shown in Fig.~\ref{fig:xactions}(a),
where a modest decrease in temperature can
compensate for the increase in the bounce
action induced by the field-space metric.
The transition also satisfies the completion
criterion in all three setups.

For BP2, however, $T_p^{\rm I}$ lies on the
low-temperature branch of the U-shaped curve,
where further cooling increases $S_3/T$ and
suppresses the nucleation rate.
In this case, the direct kinetic correction
alone is sufficient to prevent percolation.
For BP3, which already fails to reach the
percolation threshold in Setup I, the positive
corrections to $S_3/T$ further suppress $I(T)$
in Setups II and III.

Taken together, these results show that the
metric-dependent corrections to the effective
potential can be comparable to or even exceed
the direct kinetic corrections at temperatures
relevant for bubble nucleation.
Although the two effects reinforce each other
for the benchmarks considered here, their
signs need not coincide in general, as discussed
in Secs.~\ref{sec:geometry} and \ref{sec:thermal}.
Even when the phase transition completes,
modifications to the nucleation history can
affect both the transition strength and the
mean bubble separation at percolation, with
important implications for GW production.

\subsection{Implications for gravitational-wave production}
\label{sec:gw}

Finally, we turn to the impact of the field-space
metric on the peak frequency and amplitude of the
GW spectrum generated by sound waves~\cite{Hindmarsh:2013xza,Hindmarsh:2015qta}.
For both BP1 and BP2, we take $c_{SH}=-5$
in Setups II and III.
With this choice, both benchmarks
satisfy the percolation and completion criteria in all
three setups.

For BP2 in Setup I, the thermal nucleation rate peaks
before percolation, so an exponentially growing rate
is a poor approximation near $T_p$.
We therefore compute the mean bubble separation at
percolation from the bubble nucleation
history~\cite{Turner:1992tz,Enqvist:1991xw,Athron:2023rfq},
\begin{equation}
    R_* = n_B(T_p)^{-1/3}, \qquad
    n_B(T) = T^3 \int_T^{T_c}
    \frac{\dd T'\,\Gamma_3(T')P(T')}{T'^4 H(T')},
    \label{eq:gw_nb}
\end{equation}
where $n_B$ is the bubble number density.
The transition strength is defined in terms of the
difference in the trace anomaly between the two
phases~\cite{Hindmarsh:2017gnf,Hindmarsh:2019phv},
\begin{equation}
    \alpha_p = \alpha(T_p), \qquad
    \alpha(T) = \frac{1}{\rho_{\rm rad}(T)}
    \left[\Delta V_{\rm vac}(T)-\frac{T}{4}
    \frac{\dd\Delta V_{\rm vac}(T)}{\dd T}\right],
    \label{eq:gw_alpha}
\end{equation}
where $\rho_{\rm rad}(T)=(\pi^2/30)g_*T^4$.

\begin{table*}[bp]
    \caption{Transition parameters at percolation
for BP1 and BP2 in Setups I--III.
For each benchmark, the estimated peak frequency
and amplitude of the GW spectrum generated by
sound waves are normalized to their respective
values in Setup I.}
    \label{tab:gw_peaks}
    \begin{ruledtabular}
    \begin{tabular}{cccrrrrr}
        Benchmark & Setup & $c_{SH}$ & $T_p\,[\GeV]$
        & $\alpha_p$ & $H_pR_*$
        & $f_{\rm sw}^{\rm peak}/(f_{\rm sw}^{\rm peak})_{\rm I}$
        & $\Omega_{\rm sw}^{\rm peak}/
        (\Omega_{\rm sw}^{\rm peak})_{\rm I}$ \\
        \hline
        BP1 & I & $0$
        & $101.27$ & $0.0165$ & $0.00691$
        & $1$ & $1$ \\

        & II & $-5$
        & $102.02$ & $0.0158$ & $0.00651$
        & $1.07$ & $0.795$ \\

        & III & $-5$
        & $108.06$ & $0.0115$ & $0.00541$
        & $1.36$ & $0.205$ \\
        \hline
        BP2 & I & $0$
        & $48.08$ & $0.381$ & $0.475$
        & $1$ & $1$ \\

        & II & $-5$
        & $61.90$ & $0.134$ & $0.0877$
        & $6.65$ & $4.88\times10^{-3}$ \\

        & III & $-5$
        & $72.66$ & $0.0679$ & $0.0400$
        & $16.9$ & $1.79\times10^{-4}$ \\
    \end{tabular}
    \end{ruledtabular}
\end{table*}

Taking $R_*$ as the characteristic length scale
of the fluid flow, we use the following scalings for the
present-day peak frequency and amplitude~\cite{Hindmarsh:2017gnf},
\begin{equation}
    f_{\rm sw}^{\rm peak}\propto
    \frac{T_{\rm reh}}{H_pR_*}, \qquad
    \Omega_{\rm sw}^{\rm peak}\propto
    (H_pR_*)K^2\Upsilon,
    \label{eq:gw_scaling}
\end{equation}
where $H_p=H(T_p)$, $K$ is the fraction of the total
energy density in bulk fluid motion, and $\Upsilon$
accounts for the finite lifetime of the sound waves.
We take the speed of sound to be $c_s=1/\sqrt{3}$ and assume instantaneous
reheating~\cite{Athron:2023mer}. The reheating temperature is then estimated
from Eq.~\eqref{eq:H} as
$T_{\rm reh}\simeq T_p[1+\Delta V_{\rm vac}(T_p)/
\rho_{\rm rad}(T_p)]^{1/4}$.
The kinetic energy fraction $K$ is related to the
efficiency factor $\kappa_v$ for the conversion of
released energy into bulk fluid
motion~\cite{Kamionkowski:1993fg,Espinosa:2010hh,Giese:2020znk}.
For nonrunaway bubble walls in the limit $v_w\to1$,
the numerical fit of Ref.~\cite{Espinosa:2010hh} evaluated at
$\alpha_p$ gives
\begin{equation}
    K \simeq \frac{\kappa_v(\alpha_p)\alpha_p}{1+\alpha_p}
    \simeq\frac{\alpha_p^2}
    {(1+\alpha_p)(0.73+0.083\sqrt{\alpha_p}+\alpha_p)}.
    \label{eq:gw_K}
\end{equation}
During radiation domination, the suppression factor
is $\Upsilon=1-(1+2H_p\tau_{\rm sw})^{-1/2}$
~\cite{Guo:2020grp}.
The lifetime of the acoustic source is taken to be
the shock formation time,
$\tau_{\rm sw}\simeq R_*/\bar U_f$
~\cite{Hindmarsh:2017gnf,Pen:2015qta,Hindmarsh:2019phv,Ellis:2020awk},
where $\bar U_f$ is the enthalpy-weighted root-mean-square fluid
velocity and $\bar U_f^2\simeq 3K/4$.
For weak transitions ($\alpha_p\ll1$), as in BP1,
Eq.~\eqref{eq:gw_K} gives $K\simeq\alpha_p^2/0.73$,
so that the peak amplitude scales as
$\Omega_{\rm sw}^{\rm peak}
\propto(H_pR_*)\alpha_p^4\Upsilon$.

As shown in Table~\ref{tab:gw_peaks}, the enhanced nucleation rate in Setup II raises the percolation temperature and reduces the degree of supercooling for both benchmarks.
The decrease in $H_pR_*$ shifts the peak
to higher frequencies and, together with the reduction in $\alpha_p$,
suppresses the peak amplitude.
At fixed effective potential, the peak amplitude
decreases by approximately $20\%$ for BP1 and
by more than two orders of magnitude for BP2.
The metric-dependent corrections to the effective
potential further suppress the GW
signal.
For BP1, their impact on both the peak frequency
and amplitude exceeds that of the direct kinetic
effect.
For BP2, the combined effects suppress the peak
amplitude by nearly four orders of magnitude
relative to the canonical case.

\section{Conclusions and discussion}
\label{sec:conclusions}

Field-space geometry affects bubble nucleation in multifield FOPTs both directly through noncanonical kinetic terms and indirectly through the metric dependence of the effective potential. We have derived an exact on-shell response relation for the bounce action that separates these two contributions. At fixed effective potential, the response is determined by the tangential projection of the metric deformation along the bounce trajectory, integrated over the bounce profile. Although the two contributions can be examined separately in a given field parametrization, only their sum is invariant under parameter-dependent field redefinitions.

Beyond corrections to the bounce action, field-space geometry can affect the stability of tunneling solutions.
The covariant fluctuation operator contains an
explicit contribution from the field-space
Riemann tensor, which can modify the spectrum
of fluctuations around the bounce.
In particular, for a geodesic bounce in a
two-dimensional field space, positive curvature lowers the transverse fluctuation mass squared and can induce an additional negative mode.
In a two-field example, we have shown that the geodesic bounce acquires a second negative mode as the curvature increases, even though its action remains unchanged. Two symmetry-related branches of nongeodesic bounces bifurcate from the geodesic branch, each with a lower action and a single negative mode.
The validity of the canonical kinetic
approximation therefore depends not only on
the correction to the action of an existing
bounce but also on whether the relevant
tunneling solutions are preserved.

The sign of the field-space curvature alone
does not determine whether bubble nucleation
is enhanced or suppressed.
In the phenomenological axion--dilaton model,
the bounce action decreases monotonically as
the magnitude of the negative field-space
curvature increases.
This reduction arises from the dilaton
excursion induced by the axion gradients and
reaches $55\%$--$70\%$ at $f^2|\mathcal R|=2$
for the three representative values of $\eta$
considered.
Both the weak-curvature expansion and the
numerical results show that thin-wall bounces
are more sensitive to curvature than thick-wall
bounces in this model.
In the xSM with a dimension-six derivative
operator, by contrast, negative curvature
increases the bounce action at fixed effective
potential.

In the xSM, the indirect correction to the thermal bounce action can exceed the direct kinetic correction at temperatures relevant for bubble nucleation. For $c_{SH}=+5$, both corrections are positive for all three benchmarks over the temperature ranges considered. The direct kinetic correction dominates at low temperatures, whereas the indirect correction grows with temperature and eventually outweighs the direct kinetic correction. The scalar daisy contribution accounts for most of this growth, with the explicit $T^2$ dependence of the metric-induced shift in the scalar thermal self-energies playing an important role.

The cosmological consequences of nontrivial
field-space geometry are particularly pronounced
near the percolation boundary.
A stronger suppression of the nucleation rate
at a given temperature does not necessarily
imply a greater impact on percolation.
At the respective percolation temperatures of
Setup I, the combined corrections suppress the
nucleation rate by approximately 15 orders of
magnitude for BP1 and five orders of magnitude
for BP2.
For BP1, the rapid decrease of $S_3/T$ as the Universe cools compensates for this suppression, leading to a decrease in the percolation temperature of only about $5\,\mathrm{GeV}$. For BP2, however, percolation in the canonical limit occurs on the low-temperature branch of the U-shaped $S_3/T$ curve, where further cooling suppresses bubble nucleation. In this case, the direct kinetic correction alone is sufficient to prevent thermal percolation. For the cases in which thermal nucleation fails to achieve percolation, our estimates indicate that quantum nucleation is also insufficient to complete the transition.

The modified nucleation history can also significantly change the GW spectrum generated by sound waves.
For $c_{SH}=-5$, enhanced bubble nucleation raises the percolation temperature and reduces the degree of supercooling in both BP1 and BP2. The resulting transitions are weaker, with smaller mean bubble separations in Hubble units. Consequently, the GW spectrum peaks at higher frequencies with a smaller amplitude. For BP2, including both the direct and indirect corrections increases the estimated peak frequency by a factor of about 17 and suppresses the peak amplitude by nearly four orders of magnitude relative to the canonical case.

Neglecting field-space geometry can qualitatively alter the predicted outcome of a multifield FOPT and substantially modify the associated GW spectrum. For the xSM, we have retained the tree-level field-space metric and the one-loop effective potential with daisy resummation. A more systematic calculation of the nucleation rate would require a consistent treatment of loop-induced derivative corrections and fluctuation determinants. Our GW estimates assume a fixed bubble wall velocity and the same prescription for the efficiency factor in all three setups. An important direction for future work is to determine how field-space geometry affects bubble wall dynamics and energy transfer to the plasma. The cosmological implications of curvature-induced bifurcations of bounce solutions also remain to be explored.

\section*{Acknowledgments} 

We thank Qi-Shu Yan, Jinger Wu, Zheng-Wei Li, and Jingdong Shao for helpful discussions. This work was supported in part by the National Natural Science Foundation of China (NSFC) under Grants No.~12235016 and No.~12221005, and by the Fundamental Research Funds for the Central Universities.

\appendix
\section{Effective potential in the xSM}
\label{app:matching}

For a homogeneous background $(h,s)$, the neutral scalar
mass-squared matrix is the covariant Hessian of $V_0$
expressed in an orthonormal basis,
\begin{equation}
    \M_{hs}^2=
    \begin{pmatrix}
        \dfrac{V_{hh}+\tfrac12 A_s V_s}{A} &
        \dfrac{V_{hs}-\tfrac{A_s}{2A}V_h}{\sqrt A} \\[7pt]
        \dfrac{V_{hs}-\tfrac{A_s}{2A}V_h}{\sqrt A} & V_{ss}
    \end{pmatrix}.
    \label{eq:xmass}
\end{equation}
Here $V_i=\partial_i V_0$, $V_{ij}=\partial_i\partial_j V_0$,
and $A_s=\partial_s A$. We denote the eigenvalues by $m_1^2$
and $m_2^2$. At $(v,0)$, $\M_{hs}^2$ reduces to $\M_0^2$.
In Landau gauge, the remaining field-dependent squared masses are
\begin{equation}
 \begin{aligned}
  m_G^2&=\frac{1}{A}\left(\frac{V_h}{h}+\frac{A_s}{2}V_s\right),
  &m_f^2&=\frac{y_f^2h^2}{2}, &
  m_W^2&=\frac{g^2Ah^2}{4},
  &m_Z^2&=\frac{(g^2+g'^2)Ah^2}{4}.
 \end{aligned}
\end{equation}
Here $g$ and $g'$ are the electroweak gauge couplings
and $y_f$ denotes the Yukawa coupling of fermion $f$.
We use $\lim_{h\to0} V_h/h=V_{hh}(0,s)$ and take
$g=0.65$, $g'=0.36$, and $y_t=1$.

The term proportional to $T^2$ in the high-temperature
expansion of $V_T$ is
\begin{equation}
 \begin{gathered}
 V_T^{(2)}=\frac{T^2}{24}
 \biggl(3m_G^2+m_1^2+m_2^2
 +6m_W^2+3m_Z^2+\frac12\sum_f |n_f|m_f^2\biggr).
 \end{gathered}
 \label{eq:hardF2}
\end{equation}
Here $3m_G^2+m_1^2+m_2^2=\Delta_G V_0$, where $\Delta_G$
acts on the field space of the four real components of $H$
and the singlet $s$. The sum runs over quarks and charged
leptons, with $|n_f|=12$ and $4$, respectively.
For the Arnold--Espinosa resummation~\cite{Arnold:1992rz},
we approximate the scalar thermal self-energies
at zero momentum by the covariant Hessian of $V_T^{(2)}$,
\begin{equation}
 \begin{aligned}
  \Pi_{hs}&\simeq G^{-1/2}
   \bigl[\nabla_I\nabla_J V_T^{(2)}\bigr]_{I,J=h,s}G^{-1/2},&
  \Pi_G&\simeq\frac{1}{A}
   \left(\frac{\partial_h V_T^{(2)}}{h}
   +\frac{A_s}{2}\partial_s V_T^{(2)}\right).
 \end{aligned}
\end{equation}
We diagonalize $\M_{hs}^2+\Pi_{hs}$ in Eq.~\eqref{eq:covariant_daisy}
and retain the full thermal functions in Eq.~\eqref{eq:thermal_potential}.

For the longitudinal gauge bosons, we use the leading-order
SM thermal self-energies $\Pi_W=11g^2T^2/6$ and
$\Pi_B=11g'^2T^2/6$. The charged modes have squared mass
$m_W^2+\Pi_W$. For the neutral modes, the mass-squared matrix
in the $(W^3,B)$ basis is
\begin{equation}
    \overline{\M}_L^{\,2}=\frac{Ah^2}{4}
    \begin{pmatrix}g^2&-gg'\\-gg'&g'^2\end{pmatrix}
    +\begin{pmatrix}\Pi_W&0\\0&\Pi_B\end{pmatrix}.
\end{equation}

To regulate the infrared divergences in the derivatives of
$V_{\rm CW}$, we replace the logarithm in the Goldstone
contribution by
\begin{equation}
    \ln\frac{|m_G^2|}{\mu_R^2}
    \ \longrightarrow\
    \ln\frac{\sqrt{(m_G^2)^2+m_{\rm IR}^4}}{\mu_R^2}.
    \label{eq:IR}
\end{equation}
The infrared scale is chosen to be $m_{\rm IR}=m_h$, as in
Ref.~\cite{Friedlander:2020tnq}.
Introducing $X=H^\dagger H-v^2/2=(h^2-v^2)/2$, we write
the counterterm potential as
\begin{equation}
 \begin{gathered}
 V_{\rm CT}^{(8)}=t_X X+t_S s+\lambda_X X^2+\kappa_{XS}Xs
 +\frac12\delta m_s^2s^2+\frac12\delta a_2 Xs^2
 +\frac13\delta b_3s^3+\frac14\delta b_4s^4 .
 \end{gathered}
 \label{eq:CT}
\end{equation}
Following Ref.~\cite{Chen:2017qcz}, we impose eight
renormalization conditions at zero external momenta. At the
electroweak vacuum $(v,0)$, they read
\begin{equation}
 \begin{aligned}
     \partial_h(V_{\rm CW}+V_{\rm CT}^{(8)}) &= 0, &
     \partial_s(V_{\rm CW}+V_{\rm CT}^{(8)}) &= 0, &
     \partial_h^2(V_{\rm CW}+V_{\rm CT}^{(8)}) &= 0, &
     \partial_h\partial_s(V_{\rm CW}+V_{\rm CT}^{(8)}) &= 0,
     \\
     \partial_s^2(V_{\rm CW}+V_{\rm CT}^{(8)}) &= 0, &
     \partial_h\partial_s^2(V_{\rm CW}+V_{\rm CT}^{(8)}) &= 0, &
     \partial_s^3(V_{\rm CW}+V_{\rm CT}^{(8)}) &= 0, &
     \partial_s^4(V_{\rm CW}+V_{\rm CT}^{(8)}) &= 0.
 \end{aligned}
 \label{eq:eight}
\end{equation}
The resulting counterterms are
\begin{equation}
 \begin{aligned}
     t_X &= -\frac{V^{\rm CW}_h}{v}, &
     t_S &= -V^{\rm CW}_s, &
     \lambda_X &= \frac{V^{\rm CW}_h/v-V^{\rm CW}_{hh}}{2v^2}, &
     \kappa_{XS} &= -\frac{V^{\rm CW}_{hs}}{v},
     \\
     \delta m_s^2 &= -V^{\rm CW}_{ss}, &
     \delta a_2 &= -\frac{V^{\rm CW}_{hss}}{v}, &
     \delta b_3 &= -\frac{V^{\rm CW}_{sss}}{2}, &
     \delta b_4 &= -\frac{V^{\rm CW}_{ssss}}{6}.
 \end{aligned}
 \label{eq:CTsolution}
\end{equation}
All derivatives of $V_{\rm CW}$ in Eq.~\eqref{eq:CTsolution}
are evaluated at $(v,0)$.
Setups I and II use the counterterms at $c_{SH}=0$.
In Setup III we recompute them at the chosen value of $c_{SH}$.
Since $A(0)=1$, $A_s(0)=0$, and $V_h=V_s=0$ at $(v,0)$,
$t_X$, $t_S$, and $\lambda_X$ are independent of $c_{SH}$.

At first order in $c_{SH}/\Lambda^2$, the one-loop ultraviolet divergence
of the effective potential also contains the operators
$X^2s$, $Xs^3$, $s^5$, $X^2s^2$, $Xs^4$, and $s^6$.
The coefficients of the terms odd in $s$ are proportional
to $a_1$. The renormalization conditions in Eq.~\eqref{eq:eight}
do not fix the coefficients of these operators.
For our benchmarks, we set their renormalized coefficients to
zero at $\mu_R=173\,\GeV$. We use this expansion only to
identify the additional operators; the masses in the numerical
calculation are not expanded in $c_{SH}/\Lambda^2$.

\section{Numerical methods and consistency checks}
\label{app:numerics}

We rewrite the coupled bounce equations as a system of first-order ordinary
differential equations and solve the boundary-value problem using an adaptive
collocation method~\cite{Kierzenka:2001bvp}. The field profiles are approximated by piecewise cubic
polynomials on a radial mesh, which is refined according to the residuals of
the differential equations. We impose regularity at the origin and fix the
fields to their false-vacuum values at a finite outer radius. To facilitate
convergence to nontrivial bounce solutions, we use parameter continuation,
taking the solution at one parameter point as the initial guess at the next.
To check the solutions, we write the action in Eq.~\eqref{eq:Sd} as
$S_d=\mathcal T+\mathcal U$, where
\begin{equation}
    \mathcal T=\frac{\Om}{2}\int_0^\infty \dd r\,r^{d-1}
    G_{IJ}\phi^{I\prime}\phi^{J\prime},
    \qquad
    \mathcal U=\Om\int_0^\infty \dd r\,r^{d-1}(V-V_F).
    \label{eq:TU}
\end{equation}
Stationarity under the rescaling $\phi(r)\to\phi(r/\lambda)$ gives the virial
relation
\begin{equation}
    (d-2)\mathcal T+d\mathcal U=0,
    \qquad S_d=\frac{2\mathcal T}{d}.
    \label{eq:virial}
\end{equation}
The normalized virial residual $\epsilon_{\rm vir}=|1+d\mathcal
U/[(d-2)\mathcal T]|$ is below $7\times10^{-8}$ for the axion--dilaton
solutions in Fig.~\ref{fig:axion-curvature}(a) and below $6\times10^{-6}$ for
the thermal bounces used in
Figs.~\ref{fig:percolation}--\ref{fig:threeactions_percolation} and
Table~\ref{tab:gw_peaks}.

For each value of $\eta$ in the axion--dilaton model, we start from the $O(4)$
bounce at $\beta=0$ and continue the solution to nonzero $\beta$. Since
$f^2|\mathcal R|=2\beta^2$, we use Richardson extrapolation to remove the
leading $\mathcal O(\beta^2)$ error in the slope of $\ln\widehat S_4$ with
respect to $f^2|\mathcal R|$ at zero curvature,
\begin{equation}
    D(\beta)=\frac{\ln[\widehat S_4(\beta)/\widehat S_4(0)]}{2\beta^2},
    \qquad
    \mathcal K_{\mathcal R}
    =\frac{4D(\beta/2)-D(\beta)}{3}+\mathcal O(\beta^4).
    \label{eq:axrichardson}
\end{equation}
With $\beta=0.02$, the extrapolated slopes agree with Eq.~\eqref{eq:axweak} to
within $1.5\times10^{-6}$ in relative terms for all 59 values of $\eta$ in
Fig.~\ref{fig:axion-curvature}(b).

In the xSM, we interpolate the thermal functions in
Eq.~\eqref{eq:thermal_potential} with cubic splines over $-20\leq
m_i^2/T^2\leq1000$ and evaluate the series in modified Bessel functions
directly outside this range. The minimum of $m_i^2/T^2$ along the bounce
profiles in Figs.~\ref{fig:percolation} and~\ref{fig:threeactions_percolation}
is approximately $-14.74$. For Fig.~\ref{fig:xresponse}, we estimate $S_4$ at
$T=60\,\GeV$ by continuing the $O(3)$ bounce at $c_{SH}=0$ from $d=3$ to $d=4$
at fixed temperature. We then vary $c_{SH}$ at fixed effective potential for
both values of $d$. At $c_{SH}=0,\pm5$, both actions change by less than
$3\times10^{-8}$ in relative terms when we increase the outer radius and
tighten the solver tolerance.

We test Eq.~\eqref{eq:xresponse} using centered finite differences at the
interior points of the scans in Fig.~\ref{fig:xresponse}, with $\Delta
c_{SH}=0.5$ for $S_3/T$ and $0.25$ for $S_4$. For $d=3$, we divide the
right-hand side of Eq.~\eqref{eq:xresponse} by $T$. The maximum relative
discrepancy is below $2.2\times10^{-6}$ for both $d=3$ and $d=4$. To evaluate
Eq.~\eqref{eq:deltaB_components}, we solve the bounce equations at five
equally spaced values of $u$ from 0 to 1 and integrate over $u$ using
Simpson's rule. For all six points in Table~\ref{tab:deltaB_components}, the
sum of the four contributions agrees with $B_{\rm III}-B_{\rm II}$, computed
from the actions at $u=1$ and $u=0$, to within $10^{-5}$ in relative terms.

For Figs.~\ref{fig:percolation} and~\ref{fig:threeactions_percolation}, we
restrict the integration over $T'$ in Eq.~\eqref{eq:IT} to $50$--$110\,\GeV$,
$25$--$75\,\GeV$, and $25$--$70\,\GeV$ for BP1, BP2, and BP3, respectively.
The only exception is BP1 in Setup~III, for which we use $60$--$105\,\GeV$. We
interpolate $B(T)=S_3(T)/T$ with cubic splines. For the nine curves in
Fig.~\ref{fig:percolation} and for BP2 in Setup~III at $c_{SH}=+5$, the
initial grid spacing is $1.25\,\GeV$, with finer spacing near the upper
endpoint for BP1. Solving the bounce equations at the midpoints of the
temperature intervals gives a maximum absolute interpolation error below
$8.7\times10^{-4}$. Including these midpoints in the interpolation shifts
$T_p$ by less than $1.5\times10^{-5}\,\GeV$ wherever percolation occurs.

Below these intervals, we include bubble growth but no further thermal
nucleation. To compute $H(T)$, we interpolate $\Delta V_{\rm vac}(T)$ linearly between
$T=0$ and the lower endpoint. For the six cases that do not reach percolation
through thermal nucleation, we extend the integration interval by $2.5\,\GeV$
at both ends while keeping $H(T)$ fixed. The relative change in $I(0)$ is
below $10^{-5}$. Replacing the linear interpolation below $25\,\GeV$ with
values of $\Delta V_{\rm vac}(T)$ computed at $1.25\,\GeV$ intervals changes $I(0)$ by
about $0.2\%$. The largest value, $I(0)\simeq0.143$ for BP2 in Setup~II at
$c_{SH}=+5$, remains well below the percolation threshold of $0.34$.

For these six cases, we also solve the $O(4)$ bounce equations at $T=0$ and
estimate the quantum nucleation rate as $\Gamma_4\simeq
R_4^{-4}[S_4(0)/(2\pi)]^2 e^{-S_4(0)}$, where $R_4$ is the radius at which
$G_{IJ}\phi^{I\prime}\phi^{J\prime}/2$ is maximal. For constant $\Gamma_4$ and
$v_w=1$ during vacuum domination, the contribution $I_4$ from quantum
nucleation satisfies
\begin{equation}
    \lim_{t\to\infty}\frac{\dot I_4}{H_V}
    =\frac{4\pi\Gamma_4}{3H_V^4},
    \qquad H_V^2=\frac{\Delta V_{\rm vac}(0)}{3M_{\rm Pl}^2}.
    \label{eq:quantum_late}
\end{equation}
By Eq.~\eqref{eq:volume}, the physical volume of the false vacuum decreases at
late times only if $\Gamma_4/H_V^4>9/(4\pi)$~\cite{Arkani-Hamed:2008mpk}. Our estimate gives
$\Gamma_4/H_V^4<10^{-371}$ in all six cases, so quantum nucleation alone
cannot complete the transition within this approximation.

For the GW estimates, we compute $\alpha_p$ in
Eq.~\eqref{eq:gw_alpha} by differentiating the cubic spline for $\Delta V_{\rm vac}(T)$
at $T_p$. Repeating the calculation with every other temperature point changes
$\alpha_p$ by less than $10^{-6}$ and $H_pR_*$ by less than $2\times10^{-5}$
in relative terms for all six cases in Table~\ref{tab:gw_peaks}.

\section{Theoretical and phenomenological constraints}
\label{app:pheno}

For BP1--BP3, the tree-level potential $V_0$ is bounded from
below. Solving the stationarity conditions, we find two
minima along $h=0$, with the deeper one at $(0,s_+)$,
where $s_+$ is the positive solution of
$\partial_s V_0(0,s)=0$.
For $h>0$, we find the electroweak minimum $(v,0)$
and two saddle points. As shown in Table~\ref{tab:xsm_checks},
$\Delta V_0=V_0(0,s_+)-V_0(v,0)$ is positive for all three
benchmarks, so $(v,0)$ is the global minimum.

We first test perturbative unitarity for the quartic
interactions in $V_0$ using the $J=0$ partial-wave
matrix for scalar scattering~\cite{Robens:2015gla,Chen:2017qcz}.
For BP1--BP3, the eigenvalue of largest magnitude belongs to
the $O(4)$ singlet sector. Denoting the four real components
of $H$ by $\phi_i$, we use the basis
$\{\sum_{i=1}^4|\phi_i\phi_i\rangle/\sqrt{8},
|ss\rangle/\sqrt{2}\}$. The corresponding block is
\begin{equation}
    a_0^{(4)}=-\frac{1}{16\pi}
    \begin{pmatrix}
        6\lambda_h & 2\lambda_{hs} \\
        2\lambda_{hs} & 3\lambda_s
    \end{pmatrix}.
    \label{eq:xsm_partial_wave}
\end{equation}
The remaining eigenvalues are $-\lambda_h/(8\pi)$ and
$-\lambda_{hs}/(8\pi)$, with multiplicities nine and four,
respectively. All eigenvalues satisfy $|\operatorname{Re}a_0|<1/2$.

\begin{table}[htb]
    \caption{Vacuum structure, perturbative unitarity, and Higgs
    couplings for BP1--BP3. The last row gives the maximum of
    $|A(s)-1|$ over all bounce profiles considered for each
    benchmark.}
    \label{tab:xsm_checks}
    \begin{ruledtabular}
    \begin{tabular}{lccc}
        Quantity & BP1 & BP2 & BP3 \\
        \hline
        $s_+\,[\GeV]$ & 98.66 & 104.60 & 105.39 \\
        $\Delta V_0\,[10^7\,\GeV^4]$ & 7.007 & 5.756 & 5.572 \\
        $\max_i |a_{0,i}^{(4)}|$ & 0.1355 & 0.1365 & 0.1366 \\
        $g_{122}\,[\GeV]$ & 543.4 & 563.1 & 565.8 \\
        $10^3|\delta Z_{h_1}^{(h_2h_2)}|$ & 3.51 & 3.77 & 3.81 \\
        $\max |A(s)-1|$ & 0.07656 & 0.08746 & 0.08895
    \end{tabular}
    \end{ruledtabular}
\end{table}

For the inputs in Eq.~\eqref{eq:inputs}, the SM-like scalar
$h_1$ and the singlet-like scalar $h_2$ have masses of
approximately $125$ and $218\,\GeV$, respectively.
Both $h_1\to h_2h_2$ and $h_2\to h_1h_1$ are kinematically
forbidden. Since $A(0)=1$ and $A_s(0)=0$, the tree-level
coupling modifiers are $\kappa_V=\kappa_f=\cos\theta$.
For BP1--BP3, $\sin^2\theta=1.49\times10^{-5}$ gives a Higgs
signal strength of $\mu_{\rm tree}=\cos^2\theta\simeq0.999985$,
within one standard deviation of the ATLAS Run~2 measurement
$\mu=0.990^{+0.053}_{-0.051}$~\cite{ATLAS:2026pdi}.

We evaluate the one-loop contributions of scalar mixing to
the oblique parameters~\cite{Grimus:2008nb,Peskin:1991sw} using the definitions
in Eq.~(10.84) of Ref.~\cite{ParticleDataGroup:2026mpi}.
Taking $m_{h_1}$ as the reference SM Higgs mass and
$\sin^2\theta_W=1-m_W^2/m_Z^2$, we find
\begin{equation}
    (\Delta S,\Delta T,\Delta U)_{\rm mix}
    \simeq (6.6,-7.2,-0.28)\times10^{-7}.
    \label{eq:xsm_oblique_mix}
\end{equation}
Using the results of the electroweak fit with all three
oblique parameters allowed to vary~
\cite[Table~10.8]{ParticleDataGroup:2026mpi},
we obtain $\chi^2\simeq0.69$ for the SM and for each benchmark.

For an SM Higgs boson of mass $218\,\GeV$, interpolation of
the results in Ref.~\cite{LHCHiggsCrossSectionWorkingGroup:2016ypw}
gives gluon fusion and vector boson fusion cross sections of
$15.6$ and $2.03\,\mathrm{pb}$, respectively, at $13\,\mathrm{TeV}$.
For $h_2$, both cross sections are suppressed by $\sin^2\theta$.
In the narrow-width approximation, the branching ratio $\mathrm{BR}(h_2\to ZZ)\leq1$
then implies
$\sigma(pp\to h_2\to ZZ)\leq2.63\times10^{-4}\,\mathrm{pb}$
for these two production modes combined. This is well below
the observed CMS upper limit of order $0.1\,\mathrm{pb}$
at 95\% confidence level near this mass in the four-lepton channel,
with the vector boson fusion fraction treated as a free
parameter in the fit~\cite[Fig.~8]{CMS:2026xbb}.

Even at $\theta=0$, the trilinear coupling
$g_{122}\simeq2\lambda_{hs}v$, defined by
$V_0\supset g_{122}h_1h_2^2/2$, mediates
$gg\to h_1^*\to h_2h_2$ and modifies the couplings of $h_1$
through wave-function renormalization. The $h_2$ loop
contributes~\cite{Chen:2017qcz}
\begin{equation}
    \delta Z_{h_1}^{(h_2h_2)}
    \simeq -\frac{g_{122}^2}{32\pi^2}
    \int_0^1\dd x\,
    \frac{x(1-x)}{m_{h_2}^2-m_{h_1}^2x(1-x)} .
    \label{eq:dZh}
\end{equation}
For BP2, the resulting shift in $\kappa_V$ and $\kappa_f$ is
$\delta Z_{h_1}^{(h_2h_2)}/2\simeq-1.9\times10^{-3}$,
compared with $\cos\theta-1\simeq-7.4\times10^{-6}$ from mixing.
This contribution rescales all partial decay widths of $h_1$
by the same factor, leaving the branching fractions unchanged.
It reduces the Higgs signal strength by $0.35$--$0.38\%$
for BP1--BP3, well below the roughly $5\%$ uncertainty
in the ATLAS measurement~\cite{ATLAS:2026pdi}.

The derivative interaction in Eq.~\eqref{eq:A}
contributes to $h_2$ pair production via vector
boson fusion even at $\theta=0$, through the
contact term obtained by expanding around the
electroweak vacuum,
\begin{equation}
    \Delta\mathcal L\supset
    -\frac{c_{SH}}{\Lambda^2}s^2
    \left(m_W^2 W_\mu^+ W^{\mu-}
    +\frac{m_Z^2}{2}Z_\mu Z^\mu\right).
    \label{eq:VVss}
\end{equation}
The ATLAS limits on resonant scalar pair
production~\cite{ATLAS:2018ili} do not apply directly to this
nonresonant process. We do not derive a collider bound on $c_{SH}$.

At high energies, the contribution of the derivative interaction
to the $\phi_i\phi_i\to ss$ scattering amplitude has magnitude
$|c_{SH}|\hat s/\Lambda^2$, where $\hat s$ is the squared
center-of-mass energy. The off-diagonal element in
Eq.~\eqref{eq:xsm_partial_wave} is then bounded in magnitude by
$(2\lambda_{hs}+|c_{SH}|\hat s/\Lambda^2)/(16\pi)$.
For $|c_{SH}|\leq5$ and $\hat s\leq\Lambda^2$, both eigenvalues
of this block are smaller than $0.222$ in magnitude for BP1--BP3.
This unitarity check alone does not establish the validity of
the EFT near the cutoff.

For each bounce solution, we determine the maximum of
$|A(s(r))-1|=|c_{SH}|s^2(r)/\Lambda^2$ along the profile,
including its asymptotic value in the false vacuum.
The largest deviation, $8.895\%$, occurs for BP3 in Setup~II
at $T\simeq29.2\,\GeV$ and $c_{SH}=\pm5$.
The field-space metric thus remains positive definite along
all the profiles considered, with $0.911\leq A(s)\leq1.089$.
We define the wall thickness $L_{\rm w}$ as the radial interval
over which the arc length along the bounce trajectory, measured
with $G_{IJ}$, increases from $10\%$ to $90\%$ of its total value.
The inverse wall thickness satisfies
$L_{\rm w}^{-1}\lesssim25\,\GeV$, well below $\Lambda=800\,\GeV$.

\bibliographystyle{apsrev4-2}
\bibliography{references}

\begin{thebibliography}{126}%
\makeatletter
\providecommand \@ifxundefined [1]{%
 \@ifx{#1\undefined}
}%
\providecommand \@ifnum [1]{%
 \ifnum #1\expandafter \@firstoftwo
 \else \expandafter \@secondoftwo
 \fi
}%
\providecommand \@ifx [1]{%
 \ifx #1\expandafter \@firstoftwo
 \else \expandafter \@secondoftwo
 \fi
}%
\providecommand \natexlab [1]{#1}%
\providecommand \enquote  [1]{``#1''}%
\providecommand \bibnamefont  [1]{#1}%
\providecommand \bibfnamefont [1]{#1}%
\providecommand \citenamefont [1]{#1}%
\providecommand \href@noop [0]{\@secondoftwo}%
\providecommand \href [0]{\begingroup \@sanitize@url \@href}%
\providecommand \@href[1]{\@@startlink{#1}\@@href}%
\providecommand \@@href[1]{\endgroup#1\@@endlink}%
\providecommand \@sanitize@url [0]{\catcode `\\12\catcode `\$12\catcode
  `\&12\catcode `\#12\catcode `\^12\catcode `\_12\catcode `\%12\relax}%
\providecommand \@@startlink[1]{}%
\providecommand \@@endlink[0]{}%
\providecommand \url  [0]{\begingroup\@sanitize@url \@url }%
\providecommand \@url [1]{\endgroup\@href {#1}{\urlprefix }}%
\providecommand \urlprefix  [0]{URL }%
\providecommand \Eprint [0]{\href }%
\providecommand \doibase [0]{https://doi.org/}%
\providecommand \selectlanguage [0]{\@gobble}%
\providecommand \bibinfo  [0]{\@secondoftwo}%
\providecommand \bibfield  [0]{\@secondoftwo}%
\providecommand \translation [1]{[#1]}%
\providecommand \BibitemOpen [0]{}%
\providecommand \bibitemStop [0]{}%
\providecommand \bibitemNoStop [0]{.\EOS\space}%
\providecommand \EOS [0]{\spacefactor3000\relax}%
\providecommand \BibitemShut  [1]{\csname bibitem#1\endcsname}%
\let\auto@bib@innerbib\@empty
\bibitem [{\citenamefont {Hindmarsh}\ \emph {et~al.}(2021)\citenamefont
  {Hindmarsh}, \citenamefont {L{\"u}ben}, \citenamefont {Lumma},\ and\
  \citenamefont {Pauly}}]{Hindmarsh:2020hop}%
  \BibitemOpen
  \bibfield  {author} {\bibinfo {author} {\bibfnamefont {M.~B.}\ \bibnamefont
  {Hindmarsh}}, \bibinfo {author} {\bibfnamefont {M.}~\bibnamefont
  {L{\"u}ben}}, \bibinfo {author} {\bibfnamefont {J.}~\bibnamefont {Lumma}},\
  and\ \bibinfo {author} {\bibfnamefont {M.}~\bibnamefont {Pauly}},\ }\href
  {https://doi.org/10.21468/SciPostPhysLectNotes.24} {\bibfield  {journal}
  {\bibinfo  {journal} {SciPost Phys. Lect. Notes}\ }\textbf {\bibinfo {volume}
  {24}},\ \bibinfo {pages} {1} (\bibinfo {year} {2021})},\ \Eprint
  {https://arxiv.org/abs/2008.09136} {arXiv:2008.09136 [astro-ph.CO]}
  \BibitemShut {NoStop}%
\bibitem [{\citenamefont {Athron}\ \emph
  {et~al.}(2024{\natexlab{a}})\citenamefont {Athron}, \citenamefont
  {Bal{\'a}zs}, \citenamefont {Fowlie}, \citenamefont {Morris},\ and\
  \citenamefont {Wu}}]{Athron:2023xlk}%
  \BibitemOpen
  \bibfield  {author} {\bibinfo {author} {\bibfnamefont {P.}~\bibnamefont
  {Athron}}, \bibinfo {author} {\bibfnamefont {C.}~\bibnamefont {Bal{\'a}zs}},
  \bibinfo {author} {\bibfnamefont {A.}~\bibnamefont {Fowlie}}, \bibinfo
  {author} {\bibfnamefont {L.}~\bibnamefont {Morris}},\ and\ \bibinfo {author}
  {\bibfnamefont {L.}~\bibnamefont {Wu}},\ }\href
  {https://doi.org/10.1016/j.ppnp.2023.104094} {\bibfield  {journal} {\bibinfo
  {journal} {Prog. Part. Nucl. Phys.}\ }\textbf {\bibinfo {volume} {135}},\
  \bibinfo {pages} {104094} (\bibinfo {year} {2024}{\natexlab{a}})},\ \Eprint
  {https://arxiv.org/abs/2305.02357} {arXiv:2305.02357 [hep-ph]} \BibitemShut
  {NoStop}%
\bibitem [{\citenamefont {Kuzmin}\ \emph {et~al.}(1985)\citenamefont {Kuzmin},
  \citenamefont {Rubakov},\ and\ \citenamefont {Shaposhnikov}}]{Kuzmin:1985mm}%
  \BibitemOpen
  \bibfield  {author} {\bibinfo {author} {\bibfnamefont {V.~A.}\ \bibnamefont
  {Kuzmin}}, \bibinfo {author} {\bibfnamefont {V.~A.}\ \bibnamefont
  {Rubakov}},\ and\ \bibinfo {author} {\bibfnamefont {M.~E.}\ \bibnamefont
  {Shaposhnikov}},\ }\href {https://doi.org/10.1016/0370-2693(85)91028-7}
  {\bibfield  {journal} {\bibinfo  {journal} {Phys. Lett. B}\ }\textbf
  {\bibinfo {volume} {155}},\ \bibinfo {pages} {36} (\bibinfo {year}
  {1985})}\BibitemShut {NoStop}%
\bibitem [{\citenamefont {Morrissey}\ and\ \citenamefont
  {Ramsey-Musolf}(2012)}]{Morrissey:2012db}%
  \BibitemOpen
  \bibfield  {author} {\bibinfo {author} {\bibfnamefont {D.~E.}\ \bibnamefont
  {Morrissey}}\ and\ \bibinfo {author} {\bibfnamefont {M.~J.}\ \bibnamefont
  {Ramsey-Musolf}},\ }\href {https://doi.org/10.1088/1367-2630/14/12/125003}
  {\bibfield  {journal} {\bibinfo  {journal} {New J. Phys.}\ }\textbf {\bibinfo
  {volume} {14}},\ \bibinfo {pages} {125003} (\bibinfo {year} {2012})},\
  \Eprint {https://arxiv.org/abs/1206.2942} {arXiv:1206.2942 [hep-ph]}
  \BibitemShut {NoStop}%
\bibitem [{\citenamefont {Witten}(1984)}]{Witten:1984rs}%
  \BibitemOpen
  \bibfield  {author} {\bibinfo {author} {\bibfnamefont {E.}~\bibnamefont
  {Witten}},\ }\href {https://doi.org/10.1103/PhysRevD.30.272} {\bibfield
  {journal} {\bibinfo  {journal} {Phys. Rev. D}\ }\textbf {\bibinfo {volume}
  {30}},\ \bibinfo {pages} {272} (\bibinfo {year} {1984})}\BibitemShut
  {NoStop}%
\bibitem [{\citenamefont {Caprini}\ \emph {et~al.}(2016)\citenamefont {Caprini}
  \emph {et~al.}}]{Caprini:2015zlo}%
  \BibitemOpen
  \bibfield  {author} {\bibinfo {author} {\bibfnamefont {C.}~\bibnamefont
  {Caprini}} \emph {et~al.},\ }\href
  {https://doi.org/10.1088/1475-7516/2016/04/001} {\bibfield  {journal}
  {\bibinfo  {journal} {JCAP}\ }\textbf {\bibinfo {volume} {2016}}\bibfield
  {number} {\bibinfo  {number} { (04)},\ \bibinfo {pages} {001}},\ }\Eprint
  {https://arxiv.org/abs/1512.06239} {arXiv:1512.06239 [astro-ph.CO]}
  \BibitemShut {NoStop}%
\bibitem [{\citenamefont {Caprini}\ \emph {et~al.}(2020)\citenamefont {Caprini}
  \emph {et~al.}}]{Caprini:2019egz}%
  \BibitemOpen
  \bibfield  {author} {\bibinfo {author} {\bibfnamefont {C.}~\bibnamefont
  {Caprini}} \emph {et~al.},\ }\href
  {https://doi.org/10.1088/1475-7516/2020/03/024} {\bibfield  {journal}
  {\bibinfo  {journal} {JCAP}\ }\textbf {\bibinfo {volume} {2020}}\bibfield
  {number} {\bibinfo  {number} { (03)},\ \bibinfo {pages} {024}},\ }\Eprint
  {https://arxiv.org/abs/1910.13125} {arXiv:1910.13125 [astro-ph.CO]}
  \BibitemShut {NoStop}%
\bibitem [{\citenamefont {Hawking}\ \emph {et~al.}(1982)\citenamefont
  {Hawking}, \citenamefont {Moss},\ and\ \citenamefont
  {Stewart}}]{Hawking:1982ga}%
  \BibitemOpen
  \bibfield  {author} {\bibinfo {author} {\bibfnamefont {S.~W.}\ \bibnamefont
  {Hawking}}, \bibinfo {author} {\bibfnamefont {I.~G.}\ \bibnamefont {Moss}},\
  and\ \bibinfo {author} {\bibfnamefont {J.~M.}\ \bibnamefont {Stewart}},\
  }\href {https://doi.org/10.1103/PhysRevD.26.2681} {\bibfield  {journal}
  {\bibinfo  {journal} {Phys. Rev. D}\ }\textbf {\bibinfo {volume} {26}},\
  \bibinfo {pages} {2681} (\bibinfo {year} {1982})}\BibitemShut {NoStop}%
\bibitem [{\citenamefont {Kodama}\ \emph {et~al.}(1982)\citenamefont {Kodama},
  \citenamefont {Sasaki},\ and\ \citenamefont {Sato}}]{Kodama:1982sf}%
  \BibitemOpen
  \bibfield  {author} {\bibinfo {author} {\bibfnamefont {H.}~\bibnamefont
  {Kodama}}, \bibinfo {author} {\bibfnamefont {M.}~\bibnamefont {Sasaki}},\
  and\ \bibinfo {author} {\bibfnamefont {K.}~\bibnamefont {Sato}},\ }\href
  {https://doi.org/10.1143/PTP.68.1979} {\bibfield  {journal} {\bibinfo
  {journal} {Prog. Theor. Phys.}\ }\textbf {\bibinfo {volume} {68}},\ \bibinfo
  {pages} {1979} (\bibinfo {year} {1982})}\BibitemShut {NoStop}%
\bibitem [{\citenamefont {Liu}\ \emph {et~al.}(2022)\citenamefont {Liu},
  \citenamefont {Bian}, \citenamefont {Cai}, \citenamefont {Guo},\ and\
  \citenamefont {Wang}}]{Liu:2021svg}%
  \BibitemOpen
  \bibfield  {author} {\bibinfo {author} {\bibfnamefont {J.}~\bibnamefont
  {Liu}}, \bibinfo {author} {\bibfnamefont {L.}~\bibnamefont {Bian}}, \bibinfo
  {author} {\bibfnamefont {R.-G.}\ \bibnamefont {Cai}}, \bibinfo {author}
  {\bibfnamefont {Z.-K.}\ \bibnamefont {Guo}},\ and\ \bibinfo {author}
  {\bibfnamefont {S.-J.}\ \bibnamefont {Wang}},\ }\href
  {https://doi.org/10.1103/PhysRevD.105.L021303} {\bibfield  {journal}
  {\bibinfo  {journal} {Phys. Rev. D}\ }\textbf {\bibinfo {volume} {105}},\
  \bibinfo {pages} {L021303} (\bibinfo {year} {2022})},\ \Eprint
  {https://arxiv.org/abs/2106.05637} {arXiv:2106.05637 [astro-ph.CO]}
  \BibitemShut {NoStop}%
\bibitem [{\citenamefont {Kawana}\ and\ \citenamefont
  {Xie}(2022)}]{Kawana:2021tde}%
  \BibitemOpen
  \bibfield  {author} {\bibinfo {author} {\bibfnamefont {K.}~\bibnamefont
  {Kawana}}\ and\ \bibinfo {author} {\bibfnamefont {K.-P.}\ \bibnamefont
  {Xie}},\ }\href {https://doi.org/10.1016/j.physletb.2021.136791} {\bibfield
  {journal} {\bibinfo  {journal} {Phys. Lett. B}\ }\textbf {\bibinfo {volume}
  {824}},\ \bibinfo {pages} {136791} (\bibinfo {year} {2022})},\ \Eprint
  {https://arxiv.org/abs/2106.00111} {arXiv:2106.00111 [astro-ph.CO]}
  \BibitemShut {NoStop}%
\bibitem [{\citenamefont {Coleman}(1977)}]{Coleman:1977py}%
  \BibitemOpen
  \bibfield  {author} {\bibinfo {author} {\bibfnamefont {S.~R.}\ \bibnamefont
  {Coleman}},\ }\href {https://doi.org/10.1103/PhysRevD.15.2929} {\bibfield
  {journal} {\bibinfo  {journal} {Phys. Rev. D}\ }\textbf {\bibinfo {volume}
  {15}},\ \bibinfo {pages} {2929} (\bibinfo {year} {1977})},\ \bibinfo {note}
  {[Erratum: Phys.Rev.D 16, 1248 (1977)]}\BibitemShut {NoStop}%
\bibitem [{\citenamefont {Callan}\ and\ \citenamefont
  {Coleman}(1977)}]{Callan:1977pt}%
  \BibitemOpen
  \bibfield  {author} {\bibinfo {author} {\bibfnamefont {C.~G.}\ \bibnamefont
  {Callan}, \bibfnamefont {Jr.}}\ and\ \bibinfo {author} {\bibfnamefont
  {S.~R.}\ \bibnamefont {Coleman}},\ }\href
  {https://doi.org/10.1103/PhysRevD.16.1762} {\bibfield  {journal} {\bibinfo
  {journal} {Phys. Rev. D}\ }\textbf {\bibinfo {volume} {16}},\ \bibinfo
  {pages} {1762} (\bibinfo {year} {1977})}\BibitemShut {NoStop}%
\bibitem [{\citenamefont {Linde}(1981)}]{Linde:1980tt}%
  \BibitemOpen
  \bibfield  {author} {\bibinfo {author} {\bibfnamefont {A.~D.}\ \bibnamefont
  {Linde}},\ }\href {https://doi.org/10.1016/0370-2693(81)90281-1} {\bibfield
  {journal} {\bibinfo  {journal} {Phys. Lett. B}\ }\textbf {\bibinfo {volume}
  {100}},\ \bibinfo {pages} {37} (\bibinfo {year} {1981})}\BibitemShut
  {NoStop}%
\bibitem [{\citenamefont {Linde}(1983)}]{Linde:1981zj}%
  \BibitemOpen
  \bibfield  {author} {\bibinfo {author} {\bibfnamefont {A.~D.}\ \bibnamefont
  {Linde}},\ }\href {https://doi.org/10.1016/0550-3213(83)90293-6} {\bibfield
  {journal} {\bibinfo  {journal} {Nucl. Phys. B}\ }\textbf {\bibinfo {volume}
  {216}},\ \bibinfo {pages} {421} (\bibinfo {year} {1983})},\ \bibinfo {note}
  {[Erratum: Nucl.Phys.B 223, 544 (1983)]}\BibitemShut {NoStop}%
\bibitem [{\citenamefont {Croon}\ \emph {et~al.}(2021)\citenamefont {Croon},
  \citenamefont {Gould}, \citenamefont {Schicho}, \citenamefont {Tenkanen},\
  and\ \citenamefont {White}}]{Croon:2020cgk}%
  \BibitemOpen
  \bibfield  {author} {\bibinfo {author} {\bibfnamefont {D.}~\bibnamefont
  {Croon}}, \bibinfo {author} {\bibfnamefont {O.}~\bibnamefont {Gould}},
  \bibinfo {author} {\bibfnamefont {P.}~\bibnamefont {Schicho}}, \bibinfo
  {author} {\bibfnamefont {T.~V.~I.}\ \bibnamefont {Tenkanen}},\ and\ \bibinfo
  {author} {\bibfnamefont {G.}~\bibnamefont {White}},\ }\href
  {https://doi.org/10.1007/JHEP04(2021)055} {\bibfield  {journal} {\bibinfo
  {journal} {JHEP}\ }\textbf {\bibinfo {volume} {2021}}\bibfield  {number}
  {\bibinfo  {number} { (04)},\ \bibinfo {pages} {055}},\ }\Eprint
  {https://arxiv.org/abs/2009.10080} {arXiv:2009.10080 [hep-ph]} \BibitemShut
  {NoStop}%
\bibitem [{\citenamefont {Gould}\ \emph {et~al.}(2025)\citenamefont {Gould},
  \citenamefont {Kormu},\ and\ \citenamefont {Weir}}]{Gould:2024chm}%
  \BibitemOpen
  \bibfield  {author} {\bibinfo {author} {\bibfnamefont {O.}~\bibnamefont
  {Gould}}, \bibinfo {author} {\bibfnamefont {A.}~\bibnamefont {Kormu}},\ and\
  \bibinfo {author} {\bibfnamefont {D.~J.}\ \bibnamefont {Weir}},\ }\href
  {https://doi.org/10.1103/PhysRevD.111.L051901} {\bibfield  {journal}
  {\bibinfo  {journal} {Phys. Rev. D}\ }\textbf {\bibinfo {volume} {111}},\
  \bibinfo {pages} {L051901} (\bibinfo {year} {2025})},\ \bibinfo {note}
  {[Erratum: Phys.Rev.D 114, 099902 (2026)]},\ \Eprint
  {https://arxiv.org/abs/2404.01876} {arXiv:2404.01876 [hep-th]} \BibitemShut
  {NoStop}%
\bibitem [{\citenamefont {Gould}\ \emph {et~al.}(2026)\citenamefont {Gould},
  \citenamefont {Kormu},\ and\ \citenamefont {Weir}}]{Gould:2026sru}%
  \BibitemOpen
  \bibfield  {author} {\bibinfo {author} {\bibfnamefont {O.}~\bibnamefont
  {Gould}}, \bibinfo {author} {\bibfnamefont {A.}~\bibnamefont {Kormu}},\ and\
  \bibinfo {author} {\bibfnamefont {D.~J.}\ \bibnamefont {Weir}},\ }\href@noop
  {} {\bibinfo {title} {{Convergence of nucleation rate calculations for
  first-order phase transitions}}} (\bibinfo {year} {2026}),\ \Eprint
  {https://arxiv.org/abs/2612.15173} {arXiv:2612.15173 [hep-ph]} \BibitemShut
  {NoStop}%
\bibitem [{\citenamefont {Konstandin}\ and\ \citenamefont
  {Huber}(2006)}]{Konstandin:2006nd}%
  \BibitemOpen
  \bibfield  {author} {\bibinfo {author} {\bibfnamefont {T.}~\bibnamefont
  {Konstandin}}\ and\ \bibinfo {author} {\bibfnamefont {S.~J.}\ \bibnamefont
  {Huber}},\ }\href {https://doi.org/10.1088/1475-7516/2006/06/021} {\bibfield
  {journal} {\bibinfo  {journal} {JCAP}\ }\textbf {\bibinfo {volume}
  {2006}}\bibfield  {number} {\bibinfo  {number} { (06)},\ \bibinfo {pages}
  {021}},\ }\Eprint {https://arxiv.org/abs/hep-ph/0603081}
  {arXiv:hep-ph/0603081} \BibitemShut {NoStop}%
\bibitem [{\citenamefont {Wainwright}(2012)}]{Wainwright:2011kj}%
  \BibitemOpen
  \bibfield  {author} {\bibinfo {author} {\bibfnamefont {C.~L.}\ \bibnamefont
  {Wainwright}},\ }\href {https://doi.org/10.1016/j.cpc.2012.04.004} {\bibfield
   {journal} {\bibinfo  {journal} {Comput. Phys. Commun.}\ }\textbf {\bibinfo
  {volume} {183}},\ \bibinfo {pages} {2006} (\bibinfo {year} {2012})},\ \Eprint
  {https://arxiv.org/abs/1109.4189} {arXiv:1109.4189 [hep-ph]} \BibitemShut
  {NoStop}%
\bibitem [{\citenamefont {Masoumi}\ \emph {et~al.}(2017)\citenamefont
  {Masoumi}, \citenamefont {Olum},\ and\ \citenamefont
  {Shlaer}}]{Masoumi:2016wot}%
  \BibitemOpen
  \bibfield  {author} {\bibinfo {author} {\bibfnamefont {A.}~\bibnamefont
  {Masoumi}}, \bibinfo {author} {\bibfnamefont {K.~D.}\ \bibnamefont {Olum}},\
  and\ \bibinfo {author} {\bibfnamefont {B.}~\bibnamefont {Shlaer}},\ }\href
  {https://doi.org/10.1088/1475-7516/2017/01/051} {\bibfield  {journal}
  {\bibinfo  {journal} {JCAP}\ }\textbf {\bibinfo {volume} {2017}}\bibfield
  {number} {\bibinfo  {number} { (01)},\ \bibinfo {pages} {051}},\ }\Eprint
  {https://arxiv.org/abs/1610.06594} {arXiv:1610.06594 [gr-qc]} \BibitemShut
  {NoStop}%
\bibitem [{\citenamefont {Espinosa}\ and\ \citenamefont
  {Konstandin}(2019)}]{Espinosa:2018szu}%
  \BibitemOpen
  \bibfield  {author} {\bibinfo {author} {\bibfnamefont {J.~R.}\ \bibnamefont
  {Espinosa}}\ and\ \bibinfo {author} {\bibfnamefont {T.}~\bibnamefont
  {Konstandin}},\ }\href {https://doi.org/10.1088/1475-7516/2019/01/051}
  {\bibfield  {journal} {\bibinfo  {journal} {JCAP}\ }\textbf {\bibinfo
  {volume} {2019}}\bibfield  {number} {\bibinfo  {number} { (01)},\ \bibinfo
  {pages} {051}},\ }\Eprint {https://arxiv.org/abs/1811.09185}
  {arXiv:1811.09185 [hep-th]} \BibitemShut {NoStop}%
\bibitem [{\citenamefont {Beniwal}\ \emph {et~al.}(2017)\citenamefont
  {Beniwal}, \citenamefont {Lewicki}, \citenamefont {Wells}, \citenamefont
  {White},\ and\ \citenamefont {Williams}}]{Beniwal:2017eik}%
  \BibitemOpen
  \bibfield  {author} {\bibinfo {author} {\bibfnamefont {A.}~\bibnamefont
  {Beniwal}}, \bibinfo {author} {\bibfnamefont {M.}~\bibnamefont {Lewicki}},
  \bibinfo {author} {\bibfnamefont {J.~D.}\ \bibnamefont {Wells}}, \bibinfo
  {author} {\bibfnamefont {M.}~\bibnamefont {White}},\ and\ \bibinfo {author}
  {\bibfnamefont {A.~G.}\ \bibnamefont {Williams}},\ }\href
  {https://doi.org/10.1007/JHEP08(2017)108} {\bibfield  {journal} {\bibinfo
  {journal} {JHEP}\ }\textbf {\bibinfo {volume} {2017}}\bibfield  {number}
  {\bibinfo  {number} { (08)},\ \bibinfo {pages} {108}},\ }\Eprint
  {https://arxiv.org/abs/1702.06124} {arXiv:1702.06124 [hep-ph]} \BibitemShut
  {NoStop}%
\bibitem [{\citenamefont {Kurup}\ and\ \citenamefont
  {Perelstein}(2017)}]{Kurup:2017dzf}%
  \BibitemOpen
  \bibfield  {author} {\bibinfo {author} {\bibfnamefont {G.}~\bibnamefont
  {Kurup}}\ and\ \bibinfo {author} {\bibfnamefont {M.}~\bibnamefont
  {Perelstein}},\ }\href {https://doi.org/10.1103/PhysRevD.96.015036}
  {\bibfield  {journal} {\bibinfo  {journal} {Phys. Rev. D}\ }\textbf {\bibinfo
  {volume} {96}},\ \bibinfo {pages} {015036} (\bibinfo {year} {2017})},\
  \Eprint {https://arxiv.org/abs/1704.03381} {arXiv:1704.03381 [hep-ph]}
  \BibitemShut {NoStop}%
\bibitem [{\citenamefont {Imtiaz}\ \emph {et~al.}(2019)\citenamefont {Imtiaz},
  \citenamefont {Cai},\ and\ \citenamefont {Wan}}]{Imtiaz:2018dfn}%
  \BibitemOpen
  \bibfield  {author} {\bibinfo {author} {\bibfnamefont {B.}~\bibnamefont
  {Imtiaz}}, \bibinfo {author} {\bibfnamefont {Y.-F.}\ \bibnamefont {Cai}},\
  and\ \bibinfo {author} {\bibfnamefont {Y.}~\bibnamefont {Wan}},\ }\href
  {https://doi.org/10.1140/epjc/s10052-019-6532-y} {\bibfield  {journal}
  {\bibinfo  {journal} {Eur. Phys. J. C}\ }\textbf {\bibinfo {volume} {79}},\
  \bibinfo {pages} {25} (\bibinfo {year} {2019})},\ \Eprint
  {https://arxiv.org/abs/1804.05835} {arXiv:1804.05835 [hep-ph]} \BibitemShut
  {NoStop}%
\bibitem [{\citenamefont {Wang}\ \emph {et~al.}(2020)\citenamefont {Wang},
  \citenamefont {Huang},\ and\ \citenamefont {Zhang}}]{Wang:2019pet}%
  \BibitemOpen
  \bibfield  {author} {\bibinfo {author} {\bibfnamefont {X.}~\bibnamefont
  {Wang}}, \bibinfo {author} {\bibfnamefont {F.~P.}\ \bibnamefont {Huang}},\
  and\ \bibinfo {author} {\bibfnamefont {X.}~\bibnamefont {Zhang}},\ }\href
  {https://doi.org/10.1103/PhysRevD.101.015015} {\bibfield  {journal} {\bibinfo
   {journal} {Phys. Rev. D}\ }\textbf {\bibinfo {volume} {101}},\ \bibinfo
  {pages} {015015} (\bibinfo {year} {2020})},\ \Eprint
  {https://arxiv.org/abs/1909.02978} {arXiv:1909.02978 [hep-ph]} \BibitemShut
  {NoStop}%
\bibitem [{\citenamefont {Gon{\c{c}}alves}\ \emph {et~al.}(2023)\citenamefont
  {Gon{\c{c}}alves}, \citenamefont {Kaladharan},\ and\ \citenamefont
  {Wu}}]{Goncalves:2023svb}%
  \BibitemOpen
  \bibfield  {author} {\bibinfo {author} {\bibfnamefont {D.}~\bibnamefont
  {Gon{\c{c}}alves}}, \bibinfo {author} {\bibfnamefont {A.}~\bibnamefont
  {Kaladharan}},\ and\ \bibinfo {author} {\bibfnamefont {Y.}~\bibnamefont
  {Wu}},\ }\href {https://doi.org/10.1103/PhysRevD.108.075010} {\bibfield
  {journal} {\bibinfo  {journal} {Phys. Rev. D}\ }\textbf {\bibinfo {volume}
  {108}},\ \bibinfo {pages} {075010} (\bibinfo {year} {2023})},\ \Eprint
  {https://arxiv.org/abs/2307.03224} {arXiv:2307.03224 [hep-ph]} \BibitemShut
  {NoStop}%
\bibitem [{\citenamefont {Kozaczuk}\ \emph {et~al.}(2015)\citenamefont
  {Kozaczuk}, \citenamefont {Profumo}, \citenamefont {Haskins},\ and\
  \citenamefont {Wainwright}}]{Kozaczuk:2014kva}%
  \BibitemOpen
  \bibfield  {author} {\bibinfo {author} {\bibfnamefont {J.}~\bibnamefont
  {Kozaczuk}}, \bibinfo {author} {\bibfnamefont {S.}~\bibnamefont {Profumo}},
  \bibinfo {author} {\bibfnamefont {L.~S.}\ \bibnamefont {Haskins}},\ and\
  \bibinfo {author} {\bibfnamefont {C.~L.}\ \bibnamefont {Wainwright}},\ }\href
  {https://doi.org/10.1007/JHEP01(2015)144} {\bibfield  {journal} {\bibinfo
  {journal} {JHEP}\ }\textbf {\bibinfo {volume} {2015}}\bibfield  {number}
  {\bibinfo  {number} { (01)},\ \bibinfo {pages} {144}},\ }\Eprint
  {https://arxiv.org/abs/1407.4134} {arXiv:1407.4134 [hep-ph]} \BibitemShut
  {NoStop}%
\bibitem [{\citenamefont {Athron}\ \emph {et~al.}(2019)\citenamefont {Athron},
  \citenamefont {Balazs}, \citenamefont {Fowlie}, \citenamefont {Pozzo},
  \citenamefont {White},\ and\ \citenamefont {Zhang}}]{Athron:2019teq}%
  \BibitemOpen
  \bibfield  {author} {\bibinfo {author} {\bibfnamefont {P.}~\bibnamefont
  {Athron}}, \bibinfo {author} {\bibfnamefont {C.}~\bibnamefont {Balazs}},
  \bibinfo {author} {\bibfnamefont {A.}~\bibnamefont {Fowlie}}, \bibinfo
  {author} {\bibfnamefont {G.}~\bibnamefont {Pozzo}}, \bibinfo {author}
  {\bibfnamefont {G.}~\bibnamefont {White}},\ and\ \bibinfo {author}
  {\bibfnamefont {Y.}~\bibnamefont {Zhang}},\ }\href
  {https://doi.org/10.1007/JHEP11(2019)151} {\bibfield  {journal} {\bibinfo
  {journal} {JHEP}\ }\textbf {\bibinfo {volume} {2019}}\bibfield  {number}
  {\bibinfo  {number} { (11)},\ \bibinfo {pages} {151}},\ }\Eprint
  {https://arxiv.org/abs/1908.11847} {arXiv:1908.11847 [hep-ph]} \BibitemShut
  {NoStop}%
\bibitem [{\citenamefont {Baum}\ \emph {et~al.}(2021)\citenamefont {Baum},
  \citenamefont {Carena}, \citenamefont {Shah}, \citenamefont {Wagner},\ and\
  \citenamefont {Wang}}]{Baum:2020vfl}%
  \BibitemOpen
  \bibfield  {author} {\bibinfo {author} {\bibfnamefont {S.}~\bibnamefont
  {Baum}}, \bibinfo {author} {\bibfnamefont {M.}~\bibnamefont {Carena}},
  \bibinfo {author} {\bibfnamefont {N.~R.}\ \bibnamefont {Shah}}, \bibinfo
  {author} {\bibfnamefont {C.~E.~M.}\ \bibnamefont {Wagner}},\ and\ \bibinfo
  {author} {\bibfnamefont {Y.}~\bibnamefont {Wang}},\ }\href
  {https://doi.org/10.1007/JHEP03(2021)055} {\bibfield  {journal} {\bibinfo
  {journal} {JHEP}\ }\textbf {\bibinfo {volume} {2021}}\bibfield  {number}
  {\bibinfo  {number} { (03)},\ \bibinfo {pages} {055}},\ }\Eprint
  {https://arxiv.org/abs/2009.10743} {arXiv:2009.10743 [hep-ph]} \BibitemShut
  {NoStop}%
\bibitem [{\citenamefont {Bian}\ \emph {et~al.}(2019)\citenamefont {Bian},
  \citenamefont {Wu},\ and\ \citenamefont {Xie}}]{Bian:2019kmg}%
  \BibitemOpen
  \bibfield  {author} {\bibinfo {author} {\bibfnamefont {L.}~\bibnamefont
  {Bian}}, \bibinfo {author} {\bibfnamefont {Y.}~\bibnamefont {Wu}},\ and\
  \bibinfo {author} {\bibfnamefont {K.-P.}\ \bibnamefont {Xie}},\ }\href
  {https://doi.org/10.1007/JHEP12(2019)028} {\bibfield  {journal} {\bibinfo
  {journal} {JHEP}\ }\textbf {\bibinfo {volume} {2019}}\bibfield  {number}
  {\bibinfo  {number} { (12)},\ \bibinfo {pages} {028}},\ }\Eprint
  {https://arxiv.org/abs/1909.02014} {arXiv:1909.02014 [hep-ph]} \BibitemShut
  {NoStop}%
\bibitem [{\citenamefont {De~Curtis}\ \emph {et~al.}(2019)\citenamefont
  {De~Curtis}, \citenamefont {Delle~Rose},\ and\ \citenamefont
  {Panico}}]{DeCurtis:2019rxl}%
  \BibitemOpen
  \bibfield  {author} {\bibinfo {author} {\bibfnamefont {S.}~\bibnamefont
  {De~Curtis}}, \bibinfo {author} {\bibfnamefont {L.}~\bibnamefont
  {Delle~Rose}},\ and\ \bibinfo {author} {\bibfnamefont {G.}~\bibnamefont
  {Panico}},\ }\href {https://doi.org/10.1007/JHEP12(2019)149} {\bibfield
  {journal} {\bibinfo  {journal} {JHEP}\ }\textbf {\bibinfo {volume}
  {2019}}\bibfield  {number} {\bibinfo  {number} { (12)},\ \bibinfo {pages}
  {149}},\ }\Eprint {https://arxiv.org/abs/1909.07894} {arXiv:1909.07894
  [hep-ph]} \BibitemShut {NoStop}%
\bibitem [{\citenamefont {Alonso}\ \emph
  {et~al.}(2016{\natexlab{a}})\citenamefont {Alonso}, \citenamefont {Jenkins},\
  and\ \citenamefont {Manohar}}]{Alonso:2015fsp}%
  \BibitemOpen
  \bibfield  {author} {\bibinfo {author} {\bibfnamefont {R.}~\bibnamefont
  {Alonso}}, \bibinfo {author} {\bibfnamefont {E.~E.}\ \bibnamefont
  {Jenkins}},\ and\ \bibinfo {author} {\bibfnamefont {A.~V.}\ \bibnamefont
  {Manohar}},\ }\href {https://doi.org/10.1016/j.physletb.2016.01.041}
  {\bibfield  {journal} {\bibinfo  {journal} {Phys. Lett. B}\ }\textbf
  {\bibinfo {volume} {754}},\ \bibinfo {pages} {335} (\bibinfo {year}
  {2016}{\natexlab{a}})},\ \Eprint {https://arxiv.org/abs/1511.00724}
  {arXiv:1511.00724 [hep-ph]} \BibitemShut {NoStop}%
\bibitem [{\citenamefont {Alonso}\ \emph
  {et~al.}(2016{\natexlab{b}})\citenamefont {Alonso}, \citenamefont {Jenkins},\
  and\ \citenamefont {Manohar}}]{Alonso:2016oah}%
  \BibitemOpen
  \bibfield  {author} {\bibinfo {author} {\bibfnamefont {R.}~\bibnamefont
  {Alonso}}, \bibinfo {author} {\bibfnamefont {E.~E.}\ \bibnamefont
  {Jenkins}},\ and\ \bibinfo {author} {\bibfnamefont {A.~V.}\ \bibnamefont
  {Manohar}},\ }\href {https://doi.org/10.1007/JHEP08(2016)101} {\bibfield
  {journal} {\bibinfo  {journal} {JHEP}\ }\textbf {\bibinfo {volume}
  {2016}}\bibfield  {number} {\bibinfo  {number} { (08)},\ \bibinfo {pages}
  {101}},\ }\Eprint {https://arxiv.org/abs/1605.03602} {arXiv:1605.03602
  [hep-ph]} \BibitemShut {NoStop}%
\bibitem [{\citenamefont {Binetruy}\ \emph {et~al.}(2001)\citenamefont
  {Binetruy}, \citenamefont {Girardi},\ and\ \citenamefont
  {Grimm}}]{Binetruy:2000zx}%
  \BibitemOpen
  \bibfield  {author} {\bibinfo {author} {\bibfnamefont {P.}~\bibnamefont
  {Binetruy}}, \bibinfo {author} {\bibfnamefont {G.}~\bibnamefont {Girardi}},\
  and\ \bibinfo {author} {\bibfnamefont {R.}~\bibnamefont {Grimm}},\ }\href
  {https://doi.org/10.1016/S0370-1573(00)00085-5} {\bibfield  {journal}
  {\bibinfo  {journal} {Phys. Rept.}\ }\textbf {\bibinfo {volume} {343}},\
  \bibinfo {pages} {255} (\bibinfo {year} {2001})},\ \Eprint
  {https://arxiv.org/abs/hep-th/0005225} {arXiv:hep-th/0005225} \BibitemShut
  {NoStop}%
\bibitem [{\citenamefont {Cicoli}\ and\ \citenamefont
  {Quevedo}(2011)}]{Cicoli:2011zz}%
  \BibitemOpen
  \bibfield  {author} {\bibinfo {author} {\bibfnamefont {M.}~\bibnamefont
  {Cicoli}}\ and\ \bibinfo {author} {\bibfnamefont {F.}~\bibnamefont
  {Quevedo}},\ }\href {https://doi.org/10.1088/0264-9381/28/20/204001}
  {\bibfield  {journal} {\bibinfo  {journal} {Class. Quant. Grav.}\ }\textbf
  {\bibinfo {volume} {28}},\ \bibinfo {pages} {204001} (\bibinfo {year}
  {2011})},\ \Eprint {https://arxiv.org/abs/1108.2659} {arXiv:1108.2659
  [hep-th]} \BibitemShut {NoStop}%
\bibitem [{\citenamefont {Weinberg}(1993)}]{Weinberg:1992ds}%
  \BibitemOpen
  \bibfield  {author} {\bibinfo {author} {\bibfnamefont {E.~J.}\ \bibnamefont
  {Weinberg}},\ }\href {https://doi.org/10.1103/PhysRevD.47.4614} {\bibfield
  {journal} {\bibinfo  {journal} {Phys. Rev. D}\ }\textbf {\bibinfo {volume}
  {47}},\ \bibinfo {pages} {4614} (\bibinfo {year} {1993})},\ \Eprint
  {https://arxiv.org/abs/hep-ph/9211314} {arXiv:hep-ph/9211314} \BibitemShut
  {NoStop}%
\bibitem [{\citenamefont {Jungnickel}\ and\ \citenamefont
  {Walliser}(1994)}]{Jungnickel:1993te}%
  \BibitemOpen
  \bibfield  {author} {\bibinfo {author} {\bibfnamefont {D.-U.}\ \bibnamefont
  {Jungnickel}}\ and\ \bibinfo {author} {\bibfnamefont {D.}~\bibnamefont
  {Walliser}},\ }\href {https://doi.org/10.1103/PhysRevD.49.3869} {\bibfield
  {journal} {\bibinfo  {journal} {Phys. Rev. D}\ }\textbf {\bibinfo {volume}
  {49}},\ \bibinfo {pages} {3869} (\bibinfo {year} {1994})},\ \Eprint
  {https://arxiv.org/abs/hep-ph/9309320} {arXiv:hep-ph/9309320} \BibitemShut
  {NoStop}%
\bibitem [{\citenamefont {Bodeker}\ \emph {et~al.}(1994)\citenamefont
  {Bodeker}, \citenamefont {Buchmuller}, \citenamefont {Fodor},\ and\
  \citenamefont {Helbig}}]{Bodeker:1993kj}%
  \BibitemOpen
  \bibfield  {author} {\bibinfo {author} {\bibfnamefont {D.}~\bibnamefont
  {Bodeker}}, \bibinfo {author} {\bibfnamefont {W.}~\bibnamefont {Buchmuller}},
  \bibinfo {author} {\bibfnamefont {Z.}~\bibnamefont {Fodor}},\ and\ \bibinfo
  {author} {\bibfnamefont {T.}~\bibnamefont {Helbig}},\ }\href
  {https://doi.org/10.1016/0550-3213(94)90569-X} {\bibfield  {journal}
  {\bibinfo  {journal} {Nucl. Phys. B}\ }\textbf {\bibinfo {volume} {423}},\
  \bibinfo {pages} {171} (\bibinfo {year} {1994})},\ \Eprint
  {https://arxiv.org/abs/hep-ph/9311346} {arXiv:hep-ph/9311346} \BibitemShut
  {NoStop}%
\bibitem [{\citenamefont {Baacke}\ and\ \citenamefont
  {Surig}(1996)}]{Baacke:1995mj}%
  \BibitemOpen
  \bibfield  {author} {\bibinfo {author} {\bibfnamefont {J.}~\bibnamefont
  {Baacke}}\ and\ \bibinfo {author} {\bibfnamefont {A.}~\bibnamefont {Surig}},\
  }\href {https://doi.org/10.1103/PhysRevD.53.4499} {\bibfield  {journal}
  {\bibinfo  {journal} {Phys. Rev. D}\ }\textbf {\bibinfo {volume} {53}},\
  \bibinfo {pages} {4499} (\bibinfo {year} {1996})},\ \Eprint
  {https://arxiv.org/abs/hep-ph/9505435} {arXiv:hep-ph/9505435} \BibitemShut
  {NoStop}%
\bibitem [{\citenamefont {Metaxas}\ and\ \citenamefont
  {Weinberg}(1996)}]{Metaxas:1995ab}%
  \BibitemOpen
  \bibfield  {author} {\bibinfo {author} {\bibfnamefont {D.}~\bibnamefont
  {Metaxas}}\ and\ \bibinfo {author} {\bibfnamefont {E.~J.}\ \bibnamefont
  {Weinberg}},\ }\href {https://doi.org/10.1103/PhysRevD.53.836} {\bibfield
  {journal} {\bibinfo  {journal} {Phys. Rev. D}\ }\textbf {\bibinfo {volume}
  {53}},\ \bibinfo {pages} {836} (\bibinfo {year} {1996})},\ \Eprint
  {https://arxiv.org/abs/hep-ph/9507381} {arXiv:hep-ph/9507381} \BibitemShut
  {NoStop}%
\bibitem [{\citenamefont {Moore}\ and\ \citenamefont
  {Rummukainen}(2001)}]{Moore:2000jw}%
  \BibitemOpen
  \bibfield  {author} {\bibinfo {author} {\bibfnamefont {G.~D.}\ \bibnamefont
  {Moore}}\ and\ \bibinfo {author} {\bibfnamefont {K.}~\bibnamefont
  {Rummukainen}},\ }\href {https://doi.org/10.1103/PhysRevD.63.045002}
  {\bibfield  {journal} {\bibinfo  {journal} {Phys. Rev. D}\ }\textbf {\bibinfo
  {volume} {63}},\ \bibinfo {pages} {045002} (\bibinfo {year} {2001})},\
  \Eprint {https://arxiv.org/abs/hep-ph/0009132} {arXiv:hep-ph/0009132}
  \BibitemShut {NoStop}%
\bibitem [{\citenamefont {Ai}\ \emph {et~al.}(2020)\citenamefont {Ai},
  \citenamefont {Cruz}, \citenamefont {Garbrecht},\ and\ \citenamefont
  {Tamarit}}]{Ai:2020sru}%
  \BibitemOpen
  \bibfield  {author} {\bibinfo {author} {\bibfnamefont {W.-Y.}\ \bibnamefont
  {Ai}}, \bibinfo {author} {\bibfnamefont {J.~S.}\ \bibnamefont {Cruz}},
  \bibinfo {author} {\bibfnamefont {B.}~\bibnamefont {Garbrecht}},\ and\
  \bibinfo {author} {\bibfnamefont {C.}~\bibnamefont {Tamarit}},\ }\href
  {https://doi.org/10.1103/PhysRevD.102.085001} {\bibfield  {journal} {\bibinfo
   {journal} {Phys. Rev. D}\ }\textbf {\bibinfo {volume} {102}},\ \bibinfo
  {pages} {085001} (\bibinfo {year} {2020})},\ \Eprint
  {https://arxiv.org/abs/2006.04886} {arXiv:2006.04886 [hep-th]} \BibitemShut
  {NoStop}%
\bibitem [{\citenamefont {L{\"o}fgren}\ \emph {et~al.}(2023)\citenamefont
  {L{\"o}fgren}, \citenamefont {Ramsey-Musolf}, \citenamefont {Schicho},\ and\
  \citenamefont {Tenkanen}}]{Lofgren:2021ogg}%
  \BibitemOpen
  \bibfield  {author} {\bibinfo {author} {\bibfnamefont {J.}~\bibnamefont
  {L{\"o}fgren}}, \bibinfo {author} {\bibfnamefont {M.~J.}\ \bibnamefont
  {Ramsey-Musolf}}, \bibinfo {author} {\bibfnamefont {P.}~\bibnamefont
  {Schicho}},\ and\ \bibinfo {author} {\bibfnamefont {T.~V.~I.}\ \bibnamefont
  {Tenkanen}},\ }\href {https://doi.org/10.1103/PhysRevLett.130.251801}
  {\bibfield  {journal} {\bibinfo  {journal} {Phys. Rev. Lett.}\ }\textbf
  {\bibinfo {volume} {130}},\ \bibinfo {pages} {251801} (\bibinfo {year}
  {2023})},\ \Eprint {https://arxiv.org/abs/2112.05472} {arXiv:2112.05472
  [hep-ph]} \BibitemShut {NoStop}%
\bibitem [{\citenamefont {Brown}\ \emph {et~al.}(2007)\citenamefont {Brown},
  \citenamefont {Sarangi}, \citenamefont {Shlaer},\ and\ \citenamefont
  {Weltman}}]{Brown:2007zzh}%
  \BibitemOpen
  \bibfield  {author} {\bibinfo {author} {\bibfnamefont {A.~R.}\ \bibnamefont
  {Brown}}, \bibinfo {author} {\bibfnamefont {S.}~\bibnamefont {Sarangi}},
  \bibinfo {author} {\bibfnamefont {B.}~\bibnamefont {Shlaer}},\ and\ \bibinfo
  {author} {\bibfnamefont {A.}~\bibnamefont {Weltman}},\ }\href
  {https://doi.org/10.1103/PhysRevLett.99.161601} {\bibfield  {journal}
  {\bibinfo  {journal} {Phys. Rev. Lett.}\ }\textbf {\bibinfo {volume} {99}},\
  \bibinfo {pages} {161601} (\bibinfo {year} {2007})},\ \Eprint
  {https://arxiv.org/abs/0706.0485} {arXiv:0706.0485 [hep-th]} \BibitemShut
  {NoStop}%
\bibitem [{\citenamefont {Carrillo~Gonz{\'a}lez}\ \emph
  {et~al.}(2017)\citenamefont {Carrillo~Gonz{\'a}lez}, \citenamefont {Masoumi},
  \citenamefont {Solomon},\ and\ \citenamefont
  {Trodden}}]{CarrilloGonzalez:2017eii}%
  \BibitemOpen
  \bibfield  {author} {\bibinfo {author} {\bibfnamefont {M.}~\bibnamefont
  {Carrillo~Gonz{\'a}lez}}, \bibinfo {author} {\bibfnamefont {A.}~\bibnamefont
  {Masoumi}}, \bibinfo {author} {\bibfnamefont {A.~R.}\ \bibnamefont
  {Solomon}},\ and\ \bibinfo {author} {\bibfnamefont {M.}~\bibnamefont
  {Trodden}},\ }\href {https://doi.org/10.1103/PhysRevD.96.056021} {\bibfield
  {journal} {\bibinfo  {journal} {Phys. Rev. D}\ }\textbf {\bibinfo {volume}
  {96}},\ \bibinfo {pages} {056021} (\bibinfo {year} {2017})},\ \Eprint
  {https://arxiv.org/abs/1703.00909} {arXiv:1703.00909 [hep-th]} \BibitemShut
  {NoStop}%
\bibitem [{\citenamefont {Chala}\ \emph {et~al.}(2024)\citenamefont {Chala},
  \citenamefont {Criado}, \citenamefont {Gil},\ and\ \citenamefont
  {L{\'o}pez~Miras}}]{Chala:2024xll}%
  \BibitemOpen
  \bibfield  {author} {\bibinfo {author} {\bibfnamefont {M.}~\bibnamefont
  {Chala}}, \bibinfo {author} {\bibfnamefont {J.~C.}\ \bibnamefont {Criado}},
  \bibinfo {author} {\bibfnamefont {L.}~\bibnamefont {Gil}},\ and\ \bibinfo
  {author} {\bibfnamefont {J.}~\bibnamefont {L{\'o}pez~Miras}},\ }\href
  {https://doi.org/10.1007/JHEP10(2024)025} {\bibfield  {journal} {\bibinfo
  {journal} {JHEP}\ }\textbf {\bibinfo {volume} {2024}}\bibfield  {number}
  {\bibinfo  {number} { (10)},\ \bibinfo {pages} {025}},\ }\Eprint
  {https://arxiv.org/abs/2406.02667} {arXiv:2406.02667 [hep-ph]} \BibitemShut
  {NoStop}%
\bibitem [{\citenamefont {Alonso}\ \emph {et~al.}(2024)\citenamefont {Alonso},
  \citenamefont {Criado}, \citenamefont {Houtz},\ and\ \citenamefont
  {West}}]{Alonso:2023jsi}%
  \BibitemOpen
  \bibfield  {author} {\bibinfo {author} {\bibfnamefont {R.}~\bibnamefont
  {Alonso}}, \bibinfo {author} {\bibfnamefont {J.~C.}\ \bibnamefont {Criado}},
  \bibinfo {author} {\bibfnamefont {R.}~\bibnamefont {Houtz}},\ and\ \bibinfo
  {author} {\bibfnamefont {M.}~\bibnamefont {West}},\ }\href
  {https://doi.org/10.1007/JHEP05(2024)049} {\bibfield  {journal} {\bibinfo
  {journal} {JHEP}\ }\textbf {\bibinfo {volume} {2024}}\bibfield  {number}
  {\bibinfo  {number} { (05)},\ \bibinfo {pages} {049}},\ }\Eprint
  {https://arxiv.org/abs/2312.00881} {arXiv:2312.00881 [hep-ph]} \BibitemShut
  {NoStop}%
\bibitem [{\citenamefont {Ahlqvist}\ \emph {et~al.}(2011)\citenamefont
  {Ahlqvist}, \citenamefont {Greene}, \citenamefont {Kagan}, \citenamefont
  {Lim}, \citenamefont {Sarangi},\ and\ \citenamefont
  {Yang}}]{Ahlqvist:2010ki}%
  \BibitemOpen
  \bibfield  {author} {\bibinfo {author} {\bibfnamefont {P.}~\bibnamefont
  {Ahlqvist}}, \bibinfo {author} {\bibfnamefont {B.~R.}\ \bibnamefont
  {Greene}}, \bibinfo {author} {\bibfnamefont {D.}~\bibnamefont {Kagan}},
  \bibinfo {author} {\bibfnamefont {E.~A.}\ \bibnamefont {Lim}}, \bibinfo
  {author} {\bibfnamefont {S.}~\bibnamefont {Sarangi}},\ and\ \bibinfo {author}
  {\bibfnamefont {I.-S.}\ \bibnamefont {Yang}},\ }\href
  {https://doi.org/10.1007/JHEP03(2011)119} {\bibfield  {journal} {\bibinfo
  {journal} {JHEP}\ }\textbf {\bibinfo {volume} {2011}}\bibfield  {number}
  {\bibinfo  {number} { (03)},\ \bibinfo {pages} {119}},\ }\Eprint
  {https://arxiv.org/abs/1011.6588} {arXiv:1011.6588 [hep-th]} \BibitemShut
  {NoStop}%
\bibitem [{\citenamefont {Hua}\ and\ \citenamefont {Zhu}(2025)}]{Hua:2025fap}%
  \BibitemOpen
  \bibfield  {author} {\bibinfo {author} {\bibfnamefont {B.}~\bibnamefont
  {Hua}}\ and\ \bibinfo {author} {\bibfnamefont {J.}~\bibnamefont {Zhu}},\
  }\href {https://doi.org/10.1016/j.cpc.2025.109764} {\bibfield  {journal}
  {\bibinfo  {journal} {Comput. Phys. Commun.}\ }\textbf {\bibinfo {volume}
  {316}},\ \bibinfo {pages} {109764} (\bibinfo {year} {2025})},\ \Eprint
  {https://arxiv.org/abs/2501.15236} {arXiv:2501.15236 [hep-ph]} \BibitemShut
  {NoStop}%
\bibitem [{\citenamefont {Alonso}\ \emph
  {et~al.}(2016{\natexlab{c}})\citenamefont {Alonso}, \citenamefont {Jenkins},\
  and\ \citenamefont {Manohar}}]{Alonso:2016btr}%
  \BibitemOpen
  \bibfield  {author} {\bibinfo {author} {\bibfnamefont {R.}~\bibnamefont
  {Alonso}}, \bibinfo {author} {\bibfnamefont {E.~E.}\ \bibnamefont
  {Jenkins}},\ and\ \bibinfo {author} {\bibfnamefont {A.~V.}\ \bibnamefont
  {Manohar}},\ }\href {https://doi.org/10.1016/j.physletb.2016.03.032}
  {\bibfield  {journal} {\bibinfo  {journal} {Phys. Lett. B}\ }\textbf
  {\bibinfo {volume} {756}},\ \bibinfo {pages} {358} (\bibinfo {year}
  {2016}{\natexlab{c}})},\ \Eprint {https://arxiv.org/abs/1602.00706}
  {arXiv:1602.00706 [hep-ph]} \BibitemShut {NoStop}%
\bibitem [{\citenamefont {Coleman}(1988)}]{Coleman:1987rm}%
  \BibitemOpen
  \bibfield  {author} {\bibinfo {author} {\bibfnamefont {S.~R.}\ \bibnamefont
  {Coleman}},\ }\href {https://doi.org/10.1016/0550-3213(88)90308-2} {\bibfield
   {journal} {\bibinfo  {journal} {Nucl. Phys. B}\ }\textbf {\bibinfo {volume}
  {298}},\ \bibinfo {pages} {178} (\bibinfo {year} {1988})}\BibitemShut
  {NoStop}%
\bibitem [{\citenamefont {Markkanen}\ \emph {et~al.}(2018)\citenamefont
  {Markkanen}, \citenamefont {Rajantie},\ and\ \citenamefont
  {Stopyra}}]{Markkanen:2018pdo}%
  \BibitemOpen
  \bibfield  {author} {\bibinfo {author} {\bibfnamefont {T.}~\bibnamefont
  {Markkanen}}, \bibinfo {author} {\bibfnamefont {A.}~\bibnamefont
  {Rajantie}},\ and\ \bibinfo {author} {\bibfnamefont {S.}~\bibnamefont
  {Stopyra}},\ }\href {https://doi.org/10.3389/fspas.2018.00040} {\bibfield
  {journal} {\bibinfo  {journal} {Front. Astron. Space Sci.}\ }\textbf
  {\bibinfo {volume} {5}},\ \bibinfo {pages} {40} (\bibinfo {year} {2018})},\
  \Eprint {https://arxiv.org/abs/1809.06923} {arXiv:1809.06923 [astro-ph.CO]}
  \BibitemShut {NoStop}%
\bibitem [{\citenamefont {Briaud}\ \emph {et~al.}(2022)\citenamefont {Briaud},
  \citenamefont {Shkerin},\ and\ \citenamefont {Sibiryakov}}]{Briaud:2022few}%
  \BibitemOpen
  \bibfield  {author} {\bibinfo {author} {\bibfnamefont {V.}~\bibnamefont
  {Briaud}}, \bibinfo {author} {\bibfnamefont {A.}~\bibnamefont {Shkerin}},\
  and\ \bibinfo {author} {\bibfnamefont {S.}~\bibnamefont {Sibiryakov}},\
  }\href {https://doi.org/10.1103/PhysRevD.106.125001} {\bibfield  {journal}
  {\bibinfo  {journal} {Phys. Rev. D}\ }\textbf {\bibinfo {volume} {106}},\
  \bibinfo {pages} {125001} (\bibinfo {year} {2022})},\ \Eprint
  {https://arxiv.org/abs/2210.08028} {arXiv:2210.08028 [gr-qc]} \BibitemShut
  {NoStop}%
\bibitem [{\citenamefont {Battarra}\ \emph {et~al.}(2012)\citenamefont
  {Battarra}, \citenamefont {Lavrelashvili},\ and\ \citenamefont
  {Lehners}}]{Battarra:2012vu}%
  \BibitemOpen
  \bibfield  {author} {\bibinfo {author} {\bibfnamefont {L.}~\bibnamefont
  {Battarra}}, \bibinfo {author} {\bibfnamefont {G.}~\bibnamefont
  {Lavrelashvili}},\ and\ \bibinfo {author} {\bibfnamefont {J.-L.}\
  \bibnamefont {Lehners}},\ }\href {https://doi.org/10.1103/PhysRevD.86.124001}
  {\bibfield  {journal} {\bibinfo  {journal} {Phys. Rev. D}\ }\textbf {\bibinfo
  {volume} {86}},\ \bibinfo {pages} {124001} (\bibinfo {year} {2012})},\
  \Eprint {https://arxiv.org/abs/1208.2182} {arXiv:1208.2182 [hep-th]}
  \BibitemShut {NoStop}%
\bibitem [{\citenamefont {Gong}\ and\ \citenamefont
  {Tanaka}(2011)}]{Gong:2011uw}%
  \BibitemOpen
  \bibfield  {author} {\bibinfo {author} {\bibfnamefont {J.-O.}\ \bibnamefont
  {Gong}}\ and\ \bibinfo {author} {\bibfnamefont {T.}~\bibnamefont {Tanaka}},\
  }\href {https://doi.org/10.1088/1475-7516/2011/03/015} {\bibfield  {journal}
  {\bibinfo  {journal} {JCAP}\ }\textbf {\bibinfo {volume} {2011}}\bibfield
  {number} {\bibinfo  {number} { (03)},\ \bibinfo {pages} {015}},\ }\bibinfo
  {note} {[Erratum: JCAP 02, E01 (2012)]},\ \Eprint
  {https://arxiv.org/abs/1101.4809} {arXiv:1101.4809 [astro-ph.CO]}
  \BibitemShut {NoStop}%
\bibitem [{\citenamefont {Alonso}\ and\ \citenamefont
  {West}(2023)}]{Alonso:2022ffe}%
  \BibitemOpen
  \bibfield  {author} {\bibinfo {author} {\bibfnamefont {R.}~\bibnamefont
  {Alonso}}\ and\ \bibinfo {author} {\bibfnamefont {M.}~\bibnamefont {West}},\
  }\href {https://doi.org/10.1016/j.physletb.2023.137937} {\bibfield  {journal}
  {\bibinfo  {journal} {Phys. Lett. B}\ }\textbf {\bibinfo {volume} {841}},\
  \bibinfo {pages} {137937} (\bibinfo {year} {2023})},\ \Eprint
  {https://arxiv.org/abs/2207.02050} {arXiv:2207.02050 [hep-th]} \BibitemShut
  {NoStop}%
\bibitem [{\citenamefont {Elliston}\ \emph {et~al.}(2012)\citenamefont
  {Elliston}, \citenamefont {Seery},\ and\ \citenamefont
  {Tavakol}}]{Elliston:2012ab}%
  \BibitemOpen
  \bibfield  {author} {\bibinfo {author} {\bibfnamefont {J.}~\bibnamefont
  {Elliston}}, \bibinfo {author} {\bibfnamefont {D.}~\bibnamefont {Seery}},\
  and\ \bibinfo {author} {\bibfnamefont {R.}~\bibnamefont {Tavakol}},\ }\href
  {https://doi.org/10.1088/1475-7516/2012/11/060} {\bibfield  {journal}
  {\bibinfo  {journal} {JCAP}\ }\textbf {\bibinfo {volume} {2012}}\bibfield
  {number} {\bibinfo  {number} { (11)},\ \bibinfo {pages} {060}},\ }\Eprint
  {https://arxiv.org/abs/1208.6011} {arXiv:1208.6011 [astro-ph.CO]}
  \BibitemShut {NoStop}%
\bibitem [{\citenamefont {Renaux-Petel}\ and\ \citenamefont
  {Turzy{\'n}ski}(2016)}]{Renaux-Petel:2015mga}%
  \BibitemOpen
  \bibfield  {author} {\bibinfo {author} {\bibfnamefont {S.}~\bibnamefont
  {Renaux-Petel}}\ and\ \bibinfo {author} {\bibfnamefont {K.}~\bibnamefont
  {Turzy{\'n}ski}},\ }\href {https://doi.org/10.1103/PhysRevLett.117.141301}
  {\bibfield  {journal} {\bibinfo  {journal} {Phys. Rev. Lett.}\ }\textbf
  {\bibinfo {volume} {117}},\ \bibinfo {pages} {141301} (\bibinfo {year}
  {2016})},\ \Eprint {https://arxiv.org/abs/1510.01281} {arXiv:1510.01281
  [astro-ph.CO]} \BibitemShut {NoStop}%
\bibitem [{\citenamefont {Garcia-Saenz}\ \emph {et~al.}(2018)\citenamefont
  {Garcia-Saenz}, \citenamefont {Renaux-Petel},\ and\ \citenamefont
  {Ronayne}}]{Garcia-Saenz:2018ifx}%
  \BibitemOpen
  \bibfield  {author} {\bibinfo {author} {\bibfnamefont {S.}~\bibnamefont
  {Garcia-Saenz}}, \bibinfo {author} {\bibfnamefont {S.}~\bibnamefont
  {Renaux-Petel}},\ and\ \bibinfo {author} {\bibfnamefont {J.}~\bibnamefont
  {Ronayne}},\ }\href {https://doi.org/10.1088/1475-7516/2018/07/057}
  {\bibfield  {journal} {\bibinfo  {journal} {JCAP}\ }\textbf {\bibinfo
  {volume} {2018}}\bibfield  {number} {\bibinfo  {number} { (07)},\ \bibinfo
  {pages} {057}},\ }\Eprint {https://arxiv.org/abs/1804.11279}
  {arXiv:1804.11279 [astro-ph.CO]} \BibitemShut {NoStop}%
\bibitem [{\citenamefont {Brown}\ and\ \citenamefont
  {Dahlen}(2011)}]{Brown:2011um}%
  \BibitemOpen
  \bibfield  {author} {\bibinfo {author} {\bibfnamefont {A.~R.}\ \bibnamefont
  {Brown}}\ and\ \bibinfo {author} {\bibfnamefont {A.}~\bibnamefont {Dahlen}},\
  }\href {https://doi.org/10.1103/PhysRevD.84.105004} {\bibfield  {journal}
  {\bibinfo  {journal} {Phys. Rev. D}\ }\textbf {\bibinfo {volume} {84}},\
  \bibinfo {pages} {105004} (\bibinfo {year} {2011})},\ \Eprint
  {https://arxiv.org/abs/1106.0527} {arXiv:1106.0527 [hep-th]} \BibitemShut
  {NoStop}%
\bibitem [{\citenamefont {Battarra}\ \emph {et~al.}(2013)\citenamefont
  {Battarra}, \citenamefont {Lavrelashvili},\ and\ \citenamefont
  {Lehners}}]{Battarra:2013rba}%
  \BibitemOpen
  \bibfield  {author} {\bibinfo {author} {\bibfnamefont {L.}~\bibnamefont
  {Battarra}}, \bibinfo {author} {\bibfnamefont {G.}~\bibnamefont
  {Lavrelashvili}},\ and\ \bibinfo {author} {\bibfnamefont {J.-L.}\
  \bibnamefont {Lehners}},\ }\href {https://doi.org/10.1103/PhysRevD.88.104012}
  {\bibfield  {journal} {\bibinfo  {journal} {Phys. Rev. D}\ }\textbf {\bibinfo
  {volume} {88}},\ \bibinfo {pages} {104012} (\bibinfo {year} {2013})},\
  \Eprint {https://arxiv.org/abs/1307.7954} {arXiv:1307.7954 [hep-th]}
  \BibitemShut {NoStop}%
\bibitem [{\citenamefont {Schwarz}\ and\ \citenamefont
  {West}(1983)}]{Schwarz:1983wa}%
  \BibitemOpen
  \bibfield  {author} {\bibinfo {author} {\bibfnamefont {J.~H.}\ \bibnamefont
  {Schwarz}}\ and\ \bibinfo {author} {\bibfnamefont {P.~C.}\ \bibnamefont
  {West}},\ }\href {https://doi.org/10.1016/0370-2693(83)90168-5} {\bibfield
  {journal} {\bibinfo  {journal} {Phys. Lett. B}\ }\textbf {\bibinfo {volume}
  {126}},\ \bibinfo {pages} {301} (\bibinfo {year} {1983})}\BibitemShut
  {NoStop}%
\bibitem [{\citenamefont {Grana}(2006)}]{Grana:2005jc}%
  \BibitemOpen
  \bibfield  {author} {\bibinfo {author} {\bibfnamefont {M.}~\bibnamefont
  {Grana}},\ }\href {https://doi.org/10.1016/j.physrep.2005.10.008} {\bibfield
  {journal} {\bibinfo  {journal} {Phys. Rept.}\ }\textbf {\bibinfo {volume}
  {423}},\ \bibinfo {pages} {91} (\bibinfo {year} {2006})},\ \Eprint
  {https://arxiv.org/abs/hep-th/0509003} {arXiv:hep-th/0509003} \BibitemShut
  {NoStop}%
\bibitem [{\citenamefont {Kallosh}(2008)}]{Kallosh:2007ig}%
  \BibitemOpen
  \bibfield  {author} {\bibinfo {author} {\bibfnamefont {R.}~\bibnamefont
  {Kallosh}},\ }\href {https://doi.org/10.1007/978-3-540-74353-8_4} {\bibfield
  {journal} {\bibinfo  {journal} {Lect. Notes Phys.}\ }\textbf {\bibinfo
  {volume} {738}},\ \bibinfo {pages} {119} (\bibinfo {year} {2008})},\ \Eprint
  {https://arxiv.org/abs/hep-th/0702059} {arXiv:hep-th/0702059} \BibitemShut
  {NoStop}%
\bibitem [{\citenamefont {Kallosh}\ and\ \citenamefont
  {Linde}(2022)}]{Kallosh:2022vha}%
  \BibitemOpen
  \bibfield  {author} {\bibinfo {author} {\bibfnamefont {R.}~\bibnamefont
  {Kallosh}}\ and\ \bibinfo {author} {\bibfnamefont {A.}~\bibnamefont
  {Linde}},\ }\href {https://doi.org/10.1088/1475-7516/2022/08/037} {\bibfield
  {journal} {\bibinfo  {journal} {JCAP}\ }\textbf {\bibinfo {volume}
  {2022}}\bibfield  {number} {\bibinfo  {number} { (08)},\ \bibinfo {pages}
  {037}},\ }\Eprint {https://arxiv.org/abs/2203.10437} {arXiv:2203.10437
  [hep-th]} \BibitemShut {NoStop}%
\bibitem [{\citenamefont {Czerny}\ \emph {et~al.}(2014)\citenamefont {Czerny},
  \citenamefont {Higaki},\ and\ \citenamefont {Takahashi}}]{Czerny:2014xja}%
  \BibitemOpen
  \bibfield  {author} {\bibinfo {author} {\bibfnamefont {M.}~\bibnamefont
  {Czerny}}, \bibinfo {author} {\bibfnamefont {T.}~\bibnamefont {Higaki}},\
  and\ \bibinfo {author} {\bibfnamefont {F.}~\bibnamefont {Takahashi}},\ }\href
  {https://doi.org/10.1007/JHEP05(2014)144} {\bibfield  {journal} {\bibinfo
  {journal} {JHEP}\ }\textbf {\bibinfo {volume} {2014}}\bibfield  {number}
  {\bibinfo  {number} { (05)},\ \bibinfo {pages} {144}},\ }\Eprint
  {https://arxiv.org/abs/1403.0410} {arXiv:1403.0410 [hep-ph]} \BibitemShut
  {NoStop}%
\bibitem [{\citenamefont {Coleman}\ and\ \citenamefont
  {Weinberg}(1973)}]{Coleman:1973jx}%
  \BibitemOpen
  \bibfield  {author} {\bibinfo {author} {\bibfnamefont {S.~R.}\ \bibnamefont
  {Coleman}}\ and\ \bibinfo {author} {\bibfnamefont {E.~J.}\ \bibnamefont
  {Weinberg}},\ }\href {https://doi.org/10.1103/PhysRevD.7.1888} {\bibfield
  {journal} {\bibinfo  {journal} {Phys. Rev. D}\ }\textbf {\bibinfo {volume}
  {7}},\ \bibinfo {pages} {1888} (\bibinfo {year} {1973})}\BibitemShut
  {NoStop}%
\bibitem [{\citenamefont {Dolan}\ and\ \citenamefont
  {Jackiw}(1974)}]{Dolan:1973qd}%
  \BibitemOpen
  \bibfield  {author} {\bibinfo {author} {\bibfnamefont {L.}~\bibnamefont
  {Dolan}}\ and\ \bibinfo {author} {\bibfnamefont {R.}~\bibnamefont {Jackiw}},\
  }\href {https://doi.org/10.1103/PhysRevD.9.3320} {\bibfield  {journal}
  {\bibinfo  {journal} {Phys. Rev. D}\ }\textbf {\bibinfo {volume} {9}},\
  \bibinfo {pages} {3320} (\bibinfo {year} {1974})}\BibitemShut {NoStop}%
\bibitem [{\citenamefont {Quiros}(1999)}]{Quiros:1999jp}%
  \BibitemOpen
  \bibfield  {author} {\bibinfo {author} {\bibfnamefont {M.}~\bibnamefont
  {Quiros}},\ }in\ \href@noop {} {\emph {\bibinfo {booktitle} {{ICTP Summer
  School in High-Energy Physics and Cosmology}}}}\ (\bibinfo {year} {1999})\
  pp.\ \bibinfo {pages} {187--259},\ \Eprint
  {https://arxiv.org/abs/hep-ph/9901312} {arXiv:hep-ph/9901312} \BibitemShut
  {NoStop}%
\bibitem [{\citenamefont {Carrington}(1992)}]{Carrington:1991hz}%
  \BibitemOpen
  \bibfield  {author} {\bibinfo {author} {\bibfnamefont {M.~E.}\ \bibnamefont
  {Carrington}},\ }\href {https://doi.org/10.1103/PhysRevD.45.2933} {\bibfield
  {journal} {\bibinfo  {journal} {Phys. Rev. D}\ }\textbf {\bibinfo {volume}
  {45}},\ \bibinfo {pages} {2933} (\bibinfo {year} {1992})}\BibitemShut
  {NoStop}%
\bibitem [{\citenamefont {Schicho}\ \emph {et~al.}(2021)\citenamefont
  {Schicho}, \citenamefont {Tenkanen},\ and\ \citenamefont
  {{\"O}sterman}}]{Schicho:2021gca}%
  \BibitemOpen
  \bibfield  {author} {\bibinfo {author} {\bibfnamefont {P.~M.}\ \bibnamefont
  {Schicho}}, \bibinfo {author} {\bibfnamefont {T.~V.~I.}\ \bibnamefont
  {Tenkanen}},\ and\ \bibinfo {author} {\bibfnamefont {J.}~\bibnamefont
  {{\"O}sterman}},\ }\href {https://doi.org/10.1007/JHEP06(2021)130} {\bibfield
   {journal} {\bibinfo  {journal} {JHEP}\ }\textbf {\bibinfo {volume}
  {2021}}\bibfield  {number} {\bibinfo  {number} { (06)},\ \bibinfo {pages}
  {130}},\ }\Eprint {https://arxiv.org/abs/2102.11145} {arXiv:2102.11145
  [hep-ph]} \BibitemShut {NoStop}%
\bibitem [{\citenamefont {Arnold}\ and\ \citenamefont
  {Espinosa}(1993)}]{Arnold:1992rz}%
  \BibitemOpen
  \bibfield  {author} {\bibinfo {author} {\bibfnamefont {P.~B.}\ \bibnamefont
  {Arnold}}\ and\ \bibinfo {author} {\bibfnamefont {O.}~\bibnamefont
  {Espinosa}},\ }\href {https://doi.org/10.1103/PhysRevD.47.3546} {\bibfield
  {journal} {\bibinfo  {journal} {Phys. Rev. D}\ }\textbf {\bibinfo {volume}
  {47}},\ \bibinfo {pages} {3546} (\bibinfo {year} {1993})},\ \bibinfo {note}
  {[Erratum: Phys.Rev.D 50, 6662 (1994)]},\ \Eprint
  {https://arxiv.org/abs/hep-ph/9212235} {arXiv:hep-ph/9212235} \BibitemShut
  {NoStop}%
\bibitem [{\citenamefont {Gould}\ and\ \citenamefont
  {Hirvonen}(2021)}]{Gould:2021ccf}%
  \BibitemOpen
  \bibfield  {author} {\bibinfo {author} {\bibfnamefont {O.}~\bibnamefont
  {Gould}}\ and\ \bibinfo {author} {\bibfnamefont {J.}~\bibnamefont
  {Hirvonen}},\ }\href {https://doi.org/10.1103/PhysRevD.104.096015} {\bibfield
   {journal} {\bibinfo  {journal} {Phys. Rev. D}\ }\textbf {\bibinfo {volume}
  {104}},\ \bibinfo {pages} {096015} (\bibinfo {year} {2021})},\ \Eprint
  {https://arxiv.org/abs/2108.04377} {arXiv:2108.04377 [hep-ph]} \BibitemShut
  {NoStop}%
\bibitem [{\citenamefont {Ekstedt}(2022)}]{Ekstedt:2022tqk}%
  \BibitemOpen
  \bibfield  {author} {\bibinfo {author} {\bibfnamefont {A.}~\bibnamefont
  {Ekstedt}},\ }\href {https://doi.org/10.1007/JHEP08(2022)115} {\bibfield
  {journal} {\bibinfo  {journal} {JHEP}\ }\textbf {\bibinfo {volume}
  {2022}}\bibfield  {number} {\bibinfo  {number} { (08)},\ \bibinfo {pages}
  {115}},\ }\Eprint {https://arxiv.org/abs/2201.07331} {arXiv:2201.07331
  [hep-ph]} \BibitemShut {NoStop}%
\bibitem [{\citenamefont {Bernardo}\ \emph {et~al.}(2026)\citenamefont
  {Bernardo}, \citenamefont {Kierkla}, \citenamefont {Leister}, \citenamefont
  {Schicho},\ and\ \citenamefont {Schwaller}}]{Bernardo:2026tki}%
  \BibitemOpen
  \bibfield  {author} {\bibinfo {author} {\bibfnamefont {F.}~\bibnamefont
  {Bernardo}}, \bibinfo {author} {\bibfnamefont {M.}~\bibnamefont {Kierkla}},
  \bibinfo {author} {\bibfnamefont {N.}~\bibnamefont {Leister}}, \bibinfo
  {author} {\bibfnamefont {P.}~\bibnamefont {Schicho}},\ and\ \bibinfo {author}
  {\bibfnamefont {P.}~\bibnamefont {Schwaller}},\ }\href@noop {} {\bibinfo
  {title} {{Bubble nucleation with thermal higher-dimensional operators}}}
  (\bibinfo {year} {2026}),\ \Eprint {https://arxiv.org/abs/2610.12284}
  {arXiv:2610.12284 [hep-ph]} \BibitemShut {NoStop}%
\bibitem [{\citenamefont {Nielsen}(1975)}]{Nielsen:1975fs}%
  \BibitemOpen
  \bibfield  {author} {\bibinfo {author} {\bibfnamefont {N.~K.}\ \bibnamefont
  {Nielsen}},\ }\href {https://doi.org/10.1016/0550-3213(75)90301-6} {\bibfield
   {journal} {\bibinfo  {journal} {Nucl. Phys. B}\ }\textbf {\bibinfo {volume}
  {101}},\ \bibinfo {pages} {173} (\bibinfo {year} {1975})}\BibitemShut
  {NoStop}%
\bibitem [{\citenamefont {Hirvonen}\ \emph {et~al.}(2022)\citenamefont
  {Hirvonen}, \citenamefont {L{\"o}fgren}, \citenamefont {Ramsey-Musolf},
  \citenamefont {Schicho},\ and\ \citenamefont {Tenkanen}}]{Hirvonen:2021zej}%
  \BibitemOpen
  \bibfield  {author} {\bibinfo {author} {\bibfnamefont {J.}~\bibnamefont
  {Hirvonen}}, \bibinfo {author} {\bibfnamefont {J.}~\bibnamefont
  {L{\"o}fgren}}, \bibinfo {author} {\bibfnamefont {M.~J.}\ \bibnamefont
  {Ramsey-Musolf}}, \bibinfo {author} {\bibfnamefont {P.}~\bibnamefont
  {Schicho}},\ and\ \bibinfo {author} {\bibfnamefont {T.~V.~I.}\ \bibnamefont
  {Tenkanen}},\ }\href {https://doi.org/10.1007/JHEP07(2022)135} {\bibfield
  {journal} {\bibinfo  {journal} {JHEP}\ }\textbf {\bibinfo {volume}
  {2022}}\bibfield  {number} {\bibinfo  {number} { (07)},\ \bibinfo {pages}
  {135}},\ }\Eprint {https://arxiv.org/abs/2112.08912} {arXiv:2112.08912
  [hep-ph]} \BibitemShut {NoStop}%
\bibitem [{\citenamefont {Profumo}\ \emph {et~al.}(2007)\citenamefont
  {Profumo}, \citenamefont {Ramsey-Musolf},\ and\ \citenamefont
  {Shaughnessy}}]{Profumo:2007wc}%
  \BibitemOpen
  \bibfield  {author} {\bibinfo {author} {\bibfnamefont {S.}~\bibnamefont
  {Profumo}}, \bibinfo {author} {\bibfnamefont {M.~J.}\ \bibnamefont
  {Ramsey-Musolf}},\ and\ \bibinfo {author} {\bibfnamefont {G.}~\bibnamefont
  {Shaughnessy}},\ }\href {https://doi.org/10.1088/1126-6708/2007/08/010}
  {\bibfield  {journal} {\bibinfo  {journal} {JHEP}\ }\textbf {\bibinfo
  {volume} {2007}}\bibfield  {number} {\bibinfo  {number} { (08)},\ \bibinfo
  {pages} {010}},\ }\Eprint {https://arxiv.org/abs/0705.2425} {arXiv:0705.2425
  [hep-ph]} \BibitemShut {NoStop}%
\bibitem [{\citenamefont {Espinosa}\ \emph {et~al.}(2012)\citenamefont
  {Espinosa}, \citenamefont {Konstandin},\ and\ \citenamefont
  {Riva}}]{Espinosa:2011ax}%
  \BibitemOpen
  \bibfield  {author} {\bibinfo {author} {\bibfnamefont {J.~R.}\ \bibnamefont
  {Espinosa}}, \bibinfo {author} {\bibfnamefont {T.}~\bibnamefont
  {Konstandin}},\ and\ \bibinfo {author} {\bibfnamefont {F.}~\bibnamefont
  {Riva}},\ }\href {https://doi.org/10.1016/j.nuclphysb.2011.09.010} {\bibfield
   {journal} {\bibinfo  {journal} {Nucl. Phys. B}\ }\textbf {\bibinfo {volume}
  {854}},\ \bibinfo {pages} {592} (\bibinfo {year} {2012})},\ \Eprint
  {https://arxiv.org/abs/1107.5441} {arXiv:1107.5441 [hep-ph]} \BibitemShut
  {NoStop}%
\bibitem [{\citenamefont {Curtin}\ \emph {et~al.}(2014)\citenamefont {Curtin},
  \citenamefont {Meade},\ and\ \citenamefont {Yu}}]{Curtin:2014jma}%
  \BibitemOpen
  \bibfield  {author} {\bibinfo {author} {\bibfnamefont {D.}~\bibnamefont
  {Curtin}}, \bibinfo {author} {\bibfnamefont {P.}~\bibnamefont {Meade}},\ and\
  \bibinfo {author} {\bibfnamefont {C.-T.}\ \bibnamefont {Yu}},\ }\href
  {https://doi.org/10.1007/JHEP11(2014)127} {\bibfield  {journal} {\bibinfo
  {journal} {JHEP}\ }\textbf {\bibinfo {volume} {2014}}\bibfield  {number}
  {\bibinfo  {number} { (11)},\ \bibinfo {pages} {127}},\ }\Eprint
  {https://arxiv.org/abs/1409.0005} {arXiv:1409.0005 [hep-ph]} \BibitemShut
  {NoStop}%
\bibitem [{\citenamefont {Profumo}\ \emph {et~al.}(2015)\citenamefont
  {Profumo}, \citenamefont {Ramsey-Musolf}, \citenamefont {Wainwright},\ and\
  \citenamefont {Winslow}}]{Profumo:2014opa}%
  \BibitemOpen
  \bibfield  {author} {\bibinfo {author} {\bibfnamefont {S.}~\bibnamefont
  {Profumo}}, \bibinfo {author} {\bibfnamefont {M.~J.}\ \bibnamefont
  {Ramsey-Musolf}}, \bibinfo {author} {\bibfnamefont {C.~L.}\ \bibnamefont
  {Wainwright}},\ and\ \bibinfo {author} {\bibfnamefont {P.}~\bibnamefont
  {Winslow}},\ }\href {https://doi.org/10.1103/PhysRevD.91.035018} {\bibfield
  {journal} {\bibinfo  {journal} {Phys. Rev. D}\ }\textbf {\bibinfo {volume}
  {91}},\ \bibinfo {pages} {035018} (\bibinfo {year} {2015})},\ \Eprint
  {https://arxiv.org/abs/1407.5342} {arXiv:1407.5342 [hep-ph]} \BibitemShut
  {NoStop}%
\bibitem [{\citenamefont {Gould}\ \emph {et~al.}(2019)\citenamefont {Gould},
  \citenamefont {Kozaczuk}, \citenamefont {Niemi}, \citenamefont
  {Ramsey-Musolf}, \citenamefont {Tenkanen},\ and\ \citenamefont
  {Weir}}]{Gould:2019qek}%
  \BibitemOpen
  \bibfield  {author} {\bibinfo {author} {\bibfnamefont {O.}~\bibnamefont
  {Gould}}, \bibinfo {author} {\bibfnamefont {J.}~\bibnamefont {Kozaczuk}},
  \bibinfo {author} {\bibfnamefont {L.}~\bibnamefont {Niemi}}, \bibinfo
  {author} {\bibfnamefont {M.~J.}\ \bibnamefont {Ramsey-Musolf}}, \bibinfo
  {author} {\bibfnamefont {T.~V.~I.}\ \bibnamefont {Tenkanen}},\ and\ \bibinfo
  {author} {\bibfnamefont {D.~J.}\ \bibnamefont {Weir}},\ }\href
  {https://doi.org/10.1103/PhysRevD.100.115024} {\bibfield  {journal} {\bibinfo
   {journal} {Phys. Rev. D}\ }\textbf {\bibinfo {volume} {100}},\ \bibinfo
  {pages} {115024} (\bibinfo {year} {2019})},\ \Eprint
  {https://arxiv.org/abs/1903.11604} {arXiv:1903.11604 [hep-ph]} \BibitemShut
  {NoStop}%
\bibitem [{\citenamefont {Niemi}\ \emph {et~al.}(2021)\citenamefont {Niemi},
  \citenamefont {Schicho},\ and\ \citenamefont {Tenkanen}}]{Niemi:2021qvp}%
  \BibitemOpen
  \bibfield  {author} {\bibinfo {author} {\bibfnamefont {L.}~\bibnamefont
  {Niemi}}, \bibinfo {author} {\bibfnamefont {P.}~\bibnamefont {Schicho}},\
  and\ \bibinfo {author} {\bibfnamefont {T.~V.~I.}\ \bibnamefont {Tenkanen}},\
  }\href {https://doi.org/10.1103/PhysRevD.103.115035} {\bibfield  {journal}
  {\bibinfo  {journal} {Phys. Rev. D}\ }\textbf {\bibinfo {volume} {103}},\
  \bibinfo {pages} {115035} (\bibinfo {year} {2021})},\ \bibinfo {note}
  {[Erratum: Phys.Rev.D 109, 039902 (2024)]},\ \Eprint
  {https://arxiv.org/abs/2103.07467} {arXiv:2103.07467 [hep-ph]} \BibitemShut
  {NoStop}%
\bibitem [{\citenamefont {Niemi}\ \emph {et~al.}(2024)\citenamefont {Niemi},
  \citenamefont {Ramsey-Musolf},\ and\ \citenamefont {Xia}}]{Niemi:2024axp}%
  \BibitemOpen
  \bibfield  {author} {\bibinfo {author} {\bibfnamefont {L.}~\bibnamefont
  {Niemi}}, \bibinfo {author} {\bibfnamefont {M.~J.}\ \bibnamefont
  {Ramsey-Musolf}},\ and\ \bibinfo {author} {\bibfnamefont {G.}~\bibnamefont
  {Xia}},\ }\href {https://doi.org/10.1103/PhysRevD.110.115016} {\bibfield
  {journal} {\bibinfo  {journal} {Phys. Rev. D}\ }\textbf {\bibinfo {volume}
  {110}},\ \bibinfo {pages} {115016} (\bibinfo {year} {2024})},\ \Eprint
  {https://arxiv.org/abs/2405.01191} {arXiv:2405.01191 [hep-ph]} \BibitemShut
  {NoStop}%
\bibitem [{\citenamefont {Niemi}\ and\ \citenamefont
  {Tenkanen}(2025)}]{Niemi:2024vzw}%
  \BibitemOpen
  \bibfield  {author} {\bibinfo {author} {\bibfnamefont {L.}~\bibnamefont
  {Niemi}}\ and\ \bibinfo {author} {\bibfnamefont {T.~V.~I.}\ \bibnamefont
  {Tenkanen}},\ }\href {https://doi.org/10.1103/PhysRevD.111.075034} {\bibfield
   {journal} {\bibinfo  {journal} {Phys. Rev. D}\ }\textbf {\bibinfo {volume}
  {111}},\ \bibinfo {pages} {075034} (\bibinfo {year} {2025})},\ \Eprint
  {https://arxiv.org/abs/2408.15912} {arXiv:2408.15912 [hep-ph]} \BibitemShut
  {NoStop}%
\bibitem [{\citenamefont {Braathen}\ \emph {et~al.}(2026)\citenamefont
  {Braathen}, \citenamefont {Heinemeyer}, \citenamefont {Pulido~Boatella},\
  and\ \citenamefont {Verduras~Schaeidt}}]{Braathen:2025svl}%
  \BibitemOpen
  \bibfield  {author} {\bibinfo {author} {\bibfnamefont {J.}~\bibnamefont
  {Braathen}}, \bibinfo {author} {\bibfnamefont {S.}~\bibnamefont
  {Heinemeyer}}, \bibinfo {author} {\bibfnamefont {C.}~\bibnamefont
  {Pulido~Boatella}},\ and\ \bibinfo {author} {\bibfnamefont {A.}~\bibnamefont
  {Verduras~Schaeidt}},\ }\href {https://doi.org/10.1007/JHEP06(2026)035}
  {\bibfield  {journal} {\bibinfo  {journal} {JHEP}\ }\textbf {\bibinfo
  {volume} {2026}}\bibfield  {number} {\bibinfo  {number} { (06)},\ \bibinfo
  {pages} {035}},\ }\Eprint {https://arxiv.org/abs/2510.12569}
  {arXiv:2510.12569 [hep-ph]} \BibitemShut {NoStop}%
\bibitem [{\citenamefont {Kannike}(2012)}]{Kannike:2012pe}%
  \BibitemOpen
  \bibfield  {author} {\bibinfo {author} {\bibfnamefont {K.}~\bibnamefont
  {Kannike}},\ }\href {https://doi.org/10.1140/epjc/s10052-012-2093-z}
  {\bibfield  {journal} {\bibinfo  {journal} {Eur. Phys. J. C}\ }\textbf
  {\bibinfo {volume} {72}},\ \bibinfo {pages} {2093} (\bibinfo {year}
  {2012})},\ \Eprint {https://arxiv.org/abs/1205.3781} {arXiv:1205.3781
  [hep-ph]} \BibitemShut {NoStop}%
\bibitem [{\citenamefont {Robens}\ and\ \citenamefont
  {Stefaniak}(2015)}]{Robens:2015gla}%
  \BibitemOpen
  \bibfield  {author} {\bibinfo {author} {\bibfnamefont {T.}~\bibnamefont
  {Robens}}\ and\ \bibinfo {author} {\bibfnamefont {T.}~\bibnamefont
  {Stefaniak}},\ }\href {https://doi.org/10.1140/epjc/s10052-015-3323-y}
  {\bibfield  {journal} {\bibinfo  {journal} {Eur. Phys. J. C}\ }\textbf
  {\bibinfo {volume} {75}},\ \bibinfo {pages} {104} (\bibinfo {year} {2015})},\
  \Eprint {https://arxiv.org/abs/1501.02234} {arXiv:1501.02234 [hep-ph]}
  \BibitemShut {NoStop}%
\bibitem [{\citenamefont {Chen}\ \emph {et~al.}(2017)\citenamefont {Chen},
  \citenamefont {Kozaczuk},\ and\ \citenamefont {Lewis}}]{Chen:2017qcz}%
  \BibitemOpen
  \bibfield  {author} {\bibinfo {author} {\bibfnamefont {C.-Y.}\ \bibnamefont
  {Chen}}, \bibinfo {author} {\bibfnamefont {J.}~\bibnamefont {Kozaczuk}},\
  and\ \bibinfo {author} {\bibfnamefont {I.~M.}\ \bibnamefont {Lewis}},\ }\href
  {https://doi.org/10.1007/JHEP08(2017)096} {\bibfield  {journal} {\bibinfo
  {journal} {JHEP}\ }\textbf {\bibinfo {volume} {2017}}\bibfield  {number}
  {\bibinfo  {number} { (08)},\ \bibinfo {pages} {096}},\ }\Eprint
  {https://arxiv.org/abs/1704.05844} {arXiv:1704.05844 [hep-ph]} \BibitemShut
  {NoStop}%
\bibitem [{\citenamefont {Martin}(2014)}]{Martin:2014bca}%
  \BibitemOpen
  \bibfield  {author} {\bibinfo {author} {\bibfnamefont {S.~P.}\ \bibnamefont
  {Martin}},\ }\href {https://doi.org/10.1103/PhysRevD.90.016013} {\bibfield
  {journal} {\bibinfo  {journal} {Phys. Rev. D}\ }\textbf {\bibinfo {volume}
  {90}},\ \bibinfo {pages} {016013} (\bibinfo {year} {2014})},\ \Eprint
  {https://arxiv.org/abs/1406.2355} {arXiv:1406.2355 [hep-ph]} \BibitemShut
  {NoStop}%
\bibitem [{\citenamefont {Elias-Miro}\ \emph {et~al.}(2014)\citenamefont
  {Elias-Miro}, \citenamefont {Espinosa},\ and\ \citenamefont
  {Konstandin}}]{Elias-Miro:2014pca}%
  \BibitemOpen
  \bibfield  {author} {\bibinfo {author} {\bibfnamefont {J.}~\bibnamefont
  {Elias-Miro}}, \bibinfo {author} {\bibfnamefont {J.~R.}\ \bibnamefont
  {Espinosa}},\ and\ \bibinfo {author} {\bibfnamefont {T.}~\bibnamefont
  {Konstandin}},\ }\href {https://doi.org/10.1007/JHEP08(2014)034} {\bibfield
  {journal} {\bibinfo  {journal} {JHEP}\ }\textbf {\bibinfo {volume}
  {2014}}\bibfield  {number} {\bibinfo  {number} { (08)},\ \bibinfo {pages}
  {034}},\ }\Eprint {https://arxiv.org/abs/1406.2652} {arXiv:1406.2652
  [hep-ph]} \BibitemShut {NoStop}%
\bibitem [{\citenamefont {Friedlander}\ \emph {et~al.}(2021)\citenamefont
  {Friedlander}, \citenamefont {Banta}, \citenamefont {Cline},\ and\
  \citenamefont {Tucker-Smith}}]{Friedlander:2020tnq}%
  \BibitemOpen
  \bibfield  {author} {\bibinfo {author} {\bibfnamefont {A.}~\bibnamefont
  {Friedlander}}, \bibinfo {author} {\bibfnamefont {I.}~\bibnamefont {Banta}},
  \bibinfo {author} {\bibfnamefont {J.~M.}\ \bibnamefont {Cline}},\ and\
  \bibinfo {author} {\bibfnamefont {D.}~\bibnamefont {Tucker-Smith}},\ }\href
  {https://doi.org/10.1103/PhysRevD.103.055020} {\bibfield  {journal} {\bibinfo
   {journal} {Phys. Rev. D}\ }\textbf {\bibinfo {volume} {103}},\ \bibinfo
  {pages} {055020} (\bibinfo {year} {2021})},\ \Eprint
  {https://arxiv.org/abs/2009.14295} {arXiv:2009.14295 [hep-ph]} \BibitemShut
  {NoStop}%
\bibitem [{\citenamefont {Zhou}\ \emph {et~al.}(2022)\citenamefont {Zhou},
  \citenamefont {Bian},\ and\ \citenamefont {Du}}]{Zhou:2022mlz}%
  \BibitemOpen
  \bibfield  {author} {\bibinfo {author} {\bibfnamefont {R.}~\bibnamefont
  {Zhou}}, \bibinfo {author} {\bibfnamefont {L.}~\bibnamefont {Bian}},\ and\
  \bibinfo {author} {\bibfnamefont {Y.}~\bibnamefont {Du}},\ }\href
  {https://doi.org/10.1007/JHEP08(2022)205} {\bibfield  {journal} {\bibinfo
  {journal} {JHEP}\ }\textbf {\bibinfo {volume} {2022}}\bibfield  {number}
  {\bibinfo  {number} { (08)},\ \bibinfo {pages} {205}},\ }\Eprint
  {https://arxiv.org/abs/2203.01561} {arXiv:2203.01561 [hep-ph]} \BibitemShut
  {NoStop}%
\bibitem [{\citenamefont {Oikonomou}\ and\ \citenamefont
  {Giovanakis}(2024)}]{Oikonomou:2024jms}%
  \BibitemOpen
  \bibfield  {author} {\bibinfo {author} {\bibfnamefont {V.~K.}\ \bibnamefont
  {Oikonomou}}\ and\ \bibinfo {author} {\bibfnamefont {A.}~\bibnamefont
  {Giovanakis}},\ }\href {https://doi.org/10.1103/PhysRevD.109.055044}
  {\bibfield  {journal} {\bibinfo  {journal} {Phys. Rev. D}\ }\textbf {\bibinfo
  {volume} {109}},\ \bibinfo {pages} {055044} (\bibinfo {year} {2024})},\
  \Eprint {https://arxiv.org/abs/2403.01591} {arXiv:2403.01591 [hep-ph]}
  \BibitemShut {NoStop}%
\bibitem [{\citenamefont {Megevand}\ and\ \citenamefont
  {Ramirez}(2017)}]{Megevand:2016lpr}%
  \BibitemOpen
  \bibfield  {author} {\bibinfo {author} {\bibfnamefont {A.}~\bibnamefont
  {Megevand}}\ and\ \bibinfo {author} {\bibfnamefont {S.}~\bibnamefont
  {Ramirez}},\ }\href {https://doi.org/10.1016/j.nuclphysb.2017.03.009}
  {\bibfield  {journal} {\bibinfo  {journal} {Nucl. Phys. B}\ }\textbf
  {\bibinfo {volume} {919}},\ \bibinfo {pages} {74} (\bibinfo {year} {2017})},\
  \Eprint {https://arxiv.org/abs/1611.05853} {arXiv:1611.05853 [astro-ph.CO]}
  \BibitemShut {NoStop}%
\bibitem [{\citenamefont {Kanemura}\ \emph {et~al.}(2024)\citenamefont
  {Kanemura}, \citenamefont {Tanaka},\ and\ \citenamefont
  {Xie}}]{Kanemura:2024pae}%
  \BibitemOpen
  \bibfield  {author} {\bibinfo {author} {\bibfnamefont {S.}~\bibnamefont
  {Kanemura}}, \bibinfo {author} {\bibfnamefont {M.}~\bibnamefont {Tanaka}},\
  and\ \bibinfo {author} {\bibfnamefont {K.-P.}\ \bibnamefont {Xie}},\ }\href
  {https://doi.org/10.1007/JHEP06(2024)036} {\bibfield  {journal} {\bibinfo
  {journal} {JHEP}\ }\textbf {\bibinfo {volume} {2024}}\bibfield  {number}
  {\bibinfo  {number} { (06)},\ \bibinfo {pages} {036}},\ }\Eprint
  {https://arxiv.org/abs/2404.00646} {arXiv:2404.00646 [hep-ph]} \BibitemShut
  {NoStop}%
\bibitem [{\citenamefont {Guth}\ and\ \citenamefont {Tye}(1980)}]{Guth:1979bh}%
  \BibitemOpen
  \bibfield  {author} {\bibinfo {author} {\bibfnamefont {A.~H.}\ \bibnamefont
  {Guth}}\ and\ \bibinfo {author} {\bibfnamefont {S.~H.~H.}\ \bibnamefont
  {Tye}},\ }\href {https://doi.org/10.1103/PhysRevLett.44.631} {\bibfield
  {journal} {\bibinfo  {journal} {Phys. Rev. Lett.}\ }\textbf {\bibinfo
  {volume} {44}},\ \bibinfo {pages} {631} (\bibinfo {year} {1980})},\ \bibinfo
  {note} {[Erratum: Phys.Rev.Lett. 44, 963 (1980)]}\BibitemShut {NoStop}%
\bibitem [{\citenamefont {Guth}\ and\ \citenamefont
  {Weinberg}(1981)}]{Guth:1981uk}%
  \BibitemOpen
  \bibfield  {author} {\bibinfo {author} {\bibfnamefont {A.~H.}\ \bibnamefont
  {Guth}}\ and\ \bibinfo {author} {\bibfnamefont {E.~J.}\ \bibnamefont
  {Weinberg}},\ }\href {https://doi.org/10.1103/PhysRevD.23.876} {\bibfield
  {journal} {\bibinfo  {journal} {Phys. Rev. D}\ }\textbf {\bibinfo {volume}
  {23}},\ \bibinfo {pages} {876} (\bibinfo {year} {1981})}\BibitemShut
  {NoStop}%
\bibitem [{\citenamefont {Guth}\ and\ \citenamefont
  {Weinberg}(1983)}]{Guth:1982pn}%
  \BibitemOpen
  \bibfield  {author} {\bibinfo {author} {\bibfnamefont {A.~H.}\ \bibnamefont
  {Guth}}\ and\ \bibinfo {author} {\bibfnamefont {E.~J.}\ \bibnamefont
  {Weinberg}},\ }\href {https://doi.org/10.1016/0550-3213(83)90307-3}
  {\bibfield  {journal} {\bibinfo  {journal} {Nucl. Phys. B}\ }\textbf
  {\bibinfo {volume} {212}},\ \bibinfo {pages} {321} (\bibinfo {year}
  {1983})}\BibitemShut {NoStop}%
\bibitem [{\citenamefont {Enqvist}\ \emph {et~al.}(1992)\citenamefont
  {Enqvist}, \citenamefont {Ignatius}, \citenamefont {Kajantie},\ and\
  \citenamefont {Rummukainen}}]{Enqvist:1991xw}%
  \BibitemOpen
  \bibfield  {author} {\bibinfo {author} {\bibfnamefont {K.}~\bibnamefont
  {Enqvist}}, \bibinfo {author} {\bibfnamefont {J.}~\bibnamefont {Ignatius}},
  \bibinfo {author} {\bibfnamefont {K.}~\bibnamefont {Kajantie}},\ and\
  \bibinfo {author} {\bibfnamefont {K.}~\bibnamefont {Rummukainen}},\ }\href
  {https://doi.org/10.1103/PhysRevD.45.3415} {\bibfield  {journal} {\bibinfo
  {journal} {Phys. Rev. D}\ }\textbf {\bibinfo {volume} {45}},\ \bibinfo
  {pages} {3415} (\bibinfo {year} {1992})}\BibitemShut {NoStop}%
\bibitem [{\citenamefont {Turner}\ \emph {et~al.}(1992)\citenamefont {Turner},
  \citenamefont {Weinberg},\ and\ \citenamefont {Widrow}}]{Turner:1992tz}%
  \BibitemOpen
  \bibfield  {author} {\bibinfo {author} {\bibfnamefont {M.~S.}\ \bibnamefont
  {Turner}}, \bibinfo {author} {\bibfnamefont {E.~J.}\ \bibnamefont
  {Weinberg}},\ and\ \bibinfo {author} {\bibfnamefont {L.~M.}\ \bibnamefont
  {Widrow}},\ }\href {https://doi.org/10.1103/PhysRevD.46.2384} {\bibfield
  {journal} {\bibinfo  {journal} {Phys. Rev. D}\ }\textbf {\bibinfo {volume}
  {46}},\ \bibinfo {pages} {2384} (\bibinfo {year} {1992})}\BibitemShut
  {NoStop}%
\bibitem [{\citenamefont {Rintoul}\ and\ \citenamefont
  {Torquato}(1997)}]{Rintoul:1997tze}%
  \BibitemOpen
  \bibfield  {author} {\bibinfo {author} {\bibfnamefont {M.~D.}\ \bibnamefont
  {Rintoul}}\ and\ \bibinfo {author} {\bibfnamefont {S.}~\bibnamefont
  {Torquato}},\ }\href {https://doi.org/10.1088/0305-4470/30/16/005} {\bibfield
   {journal} {\bibinfo  {journal} {J. Phys. A}\ }\textbf {\bibinfo {volume}
  {30}},\ \bibinfo {pages} {L585} (\bibinfo {year} {1997})}\BibitemShut
  {NoStop}%
\bibitem [{\citenamefont {Ellis}\ \emph {et~al.}(2019)\citenamefont {Ellis},
  \citenamefont {Lewicki},\ and\ \citenamefont {No}}]{Ellis:2018mja}%
  \BibitemOpen
  \bibfield  {author} {\bibinfo {author} {\bibfnamefont {J.}~\bibnamefont
  {Ellis}}, \bibinfo {author} {\bibfnamefont {M.}~\bibnamefont {Lewicki}},\
  and\ \bibinfo {author} {\bibfnamefont {J.~M.}\ \bibnamefont {No}},\ }\href
  {https://doi.org/10.1088/1475-7516/2019/04/003} {\bibfield  {journal}
  {\bibinfo  {journal} {JCAP}\ }\textbf {\bibinfo {volume} {2019}}\bibfield
  {number} {\bibinfo  {number} { (04)},\ \bibinfo {pages} {003}},\ }\Eprint
  {https://arxiv.org/abs/1809.08242} {arXiv:1809.08242 [hep-ph]} \BibitemShut
  {NoStop}%
\bibitem [{\citenamefont {Athron}\ \emph
  {et~al.}(2024{\natexlab{b}})\citenamefont {Athron}, \citenamefont {Fowlie},
  \citenamefont {Lu}, \citenamefont {Morris}, \citenamefont {Wu}, \citenamefont
  {Wu},\ and\ \citenamefont {Xu}}]{Athron:2023mer}%
  \BibitemOpen
  \bibfield  {author} {\bibinfo {author} {\bibfnamefont {P.}~\bibnamefont
  {Athron}}, \bibinfo {author} {\bibfnamefont {A.}~\bibnamefont {Fowlie}},
  \bibinfo {author} {\bibfnamefont {C.-T.}\ \bibnamefont {Lu}}, \bibinfo
  {author} {\bibfnamefont {L.}~\bibnamefont {Morris}}, \bibinfo {author}
  {\bibfnamefont {L.}~\bibnamefont {Wu}}, \bibinfo {author} {\bibfnamefont
  {Y.}~\bibnamefont {Wu}},\ and\ \bibinfo {author} {\bibfnamefont
  {Z.}~\bibnamefont {Xu}},\ }\href
  {https://doi.org/10.1103/PhysRevLett.132.221001} {\bibfield  {journal}
  {\bibinfo  {journal} {Phys. Rev. Lett.}\ }\textbf {\bibinfo {volume} {132}},\
  \bibinfo {pages} {221001} (\bibinfo {year} {2024}{\natexlab{b}})},\ \Eprint
  {https://arxiv.org/abs/2306.17239} {arXiv:2306.17239 [hep-ph]} \BibitemShut
  {NoStop}%
\bibitem [{\citenamefont {Athron}\ \emph {et~al.}(2023)\citenamefont {Athron},
  \citenamefont {Bal{\'a}zs},\ and\ \citenamefont {Morris}}]{Athron:2022mmm}%
  \BibitemOpen
  \bibfield  {author} {\bibinfo {author} {\bibfnamefont {P.}~\bibnamefont
  {Athron}}, \bibinfo {author} {\bibfnamefont {C.}~\bibnamefont {Bal{\'a}zs}},\
  and\ \bibinfo {author} {\bibfnamefont {L.}~\bibnamefont {Morris}},\ }\href
  {https://doi.org/10.1088/1475-7516/2023/03/006} {\bibfield  {journal}
  {\bibinfo  {journal} {JCAP}\ }\textbf {\bibinfo {volume} {2023}}\bibfield
  {number} {\bibinfo  {number} { (03)},\ \bibinfo {pages} {006}},\ }\Eprint
  {https://arxiv.org/abs/2212.07559} {arXiv:2212.07559 [hep-ph]} \BibitemShut
  {NoStop}%
\bibitem [{\citenamefont {Hindmarsh}\ \emph {et~al.}(2014)\citenamefont
  {Hindmarsh}, \citenamefont {Huber}, \citenamefont {Rummukainen},\ and\
  \citenamefont {Weir}}]{Hindmarsh:2013xza}%
  \BibitemOpen
  \bibfield  {author} {\bibinfo {author} {\bibfnamefont {M.}~\bibnamefont
  {Hindmarsh}}, \bibinfo {author} {\bibfnamefont {S.~J.}\ \bibnamefont
  {Huber}}, \bibinfo {author} {\bibfnamefont {K.}~\bibnamefont {Rummukainen}},\
  and\ \bibinfo {author} {\bibfnamefont {D.~J.}\ \bibnamefont {Weir}},\ }\href
  {https://doi.org/10.1103/PhysRevLett.112.041301} {\bibfield  {journal}
  {\bibinfo  {journal} {Phys. Rev. Lett.}\ }\textbf {\bibinfo {volume} {112}},\
  \bibinfo {pages} {041301} (\bibinfo {year} {2014})},\ \Eprint
  {https://arxiv.org/abs/1304.2433} {arXiv:1304.2433 [hep-ph]} \BibitemShut
  {NoStop}%
\bibitem [{\citenamefont {Hindmarsh}\ \emph {et~al.}(2015)\citenamefont
  {Hindmarsh}, \citenamefont {Huber}, \citenamefont {Rummukainen},\ and\
  \citenamefont {Weir}}]{Hindmarsh:2015qta}%
  \BibitemOpen
  \bibfield  {author} {\bibinfo {author} {\bibfnamefont {M.}~\bibnamefont
  {Hindmarsh}}, \bibinfo {author} {\bibfnamefont {S.~J.}\ \bibnamefont
  {Huber}}, \bibinfo {author} {\bibfnamefont {K.}~\bibnamefont {Rummukainen}},\
  and\ \bibinfo {author} {\bibfnamefont {D.~J.}\ \bibnamefont {Weir}},\ }\href
  {https://doi.org/10.1103/PhysRevD.92.123009} {\bibfield  {journal} {\bibinfo
  {journal} {Phys. Rev. D}\ }\textbf {\bibinfo {volume} {92}},\ \bibinfo
  {pages} {123009} (\bibinfo {year} {2015})},\ \Eprint
  {https://arxiv.org/abs/1504.03291} {arXiv:1504.03291 [astro-ph.CO]}
  \BibitemShut {NoStop}%
\bibitem [{\citenamefont {Athron}\ \emph
  {et~al.}(2024{\natexlab{c}})\citenamefont {Athron}, \citenamefont {Morris},\
  and\ \citenamefont {Xu}}]{Athron:2023rfq}%
  \BibitemOpen
  \bibfield  {author} {\bibinfo {author} {\bibfnamefont {P.}~\bibnamefont
  {Athron}}, \bibinfo {author} {\bibfnamefont {L.}~\bibnamefont {Morris}},\
  and\ \bibinfo {author} {\bibfnamefont {Z.}~\bibnamefont {Xu}},\ }\href
  {https://doi.org/10.1088/1475-7516/2024/05/075} {\bibfield  {journal}
  {\bibinfo  {journal} {JCAP}\ }\textbf {\bibinfo {volume} {2024}}\bibfield
  {number} {\bibinfo  {number} { (05)},\ \bibinfo {pages} {075}},\ }\Eprint
  {https://arxiv.org/abs/2309.05474} {arXiv:2309.05474 [hep-ph]} \BibitemShut
  {NoStop}%
\bibitem [{\citenamefont {Hindmarsh}\ \emph {et~al.}(2017)\citenamefont
  {Hindmarsh}, \citenamefont {Huber}, \citenamefont {Rummukainen},\ and\
  \citenamefont {Weir}}]{Hindmarsh:2017gnf}%
  \BibitemOpen
  \bibfield  {author} {\bibinfo {author} {\bibfnamefont {M.}~\bibnamefont
  {Hindmarsh}}, \bibinfo {author} {\bibfnamefont {S.~J.}\ \bibnamefont
  {Huber}}, \bibinfo {author} {\bibfnamefont {K.}~\bibnamefont {Rummukainen}},\
  and\ \bibinfo {author} {\bibfnamefont {D.~J.}\ \bibnamefont {Weir}},\ }\href
  {https://doi.org/10.1103/PhysRevD.96.103520} {\bibfield  {journal} {\bibinfo
  {journal} {Phys. Rev. D}\ }\textbf {\bibinfo {volume} {96}},\ \bibinfo
  {pages} {103520} (\bibinfo {year} {2017})},\ \bibinfo {note} {[Erratum:
  Phys.Rev.D 101, 089902 (2020)]},\ \Eprint {https://arxiv.org/abs/1704.05871}
  {arXiv:1704.05871 [astro-ph.CO]} \BibitemShut {NoStop}%
\bibitem [{\citenamefont {Hindmarsh}\ and\ \citenamefont
  {Hijazi}(2019)}]{Hindmarsh:2019phv}%
  \BibitemOpen
  \bibfield  {author} {\bibinfo {author} {\bibfnamefont {M.}~\bibnamefont
  {Hindmarsh}}\ and\ \bibinfo {author} {\bibfnamefont {M.}~\bibnamefont
  {Hijazi}},\ }\href {https://doi.org/10.1088/1475-7516/2019/12/062} {\bibfield
   {journal} {\bibinfo  {journal} {JCAP}\ }\textbf {\bibinfo {volume}
  {2019}}\bibfield  {number} {\bibinfo  {number} { (12)},\ \bibinfo {pages}
  {062}},\ }\Eprint {https://arxiv.org/abs/1909.10040} {arXiv:1909.10040
  [astro-ph.CO]} \BibitemShut {NoStop}%
\bibitem [{\citenamefont {Kamionkowski}\ \emph {et~al.}(1994)\citenamefont
  {Kamionkowski}, \citenamefont {Kosowsky},\ and\ \citenamefont
  {Turner}}]{Kamionkowski:1993fg}%
  \BibitemOpen
  \bibfield  {author} {\bibinfo {author} {\bibfnamefont {M.}~\bibnamefont
  {Kamionkowski}}, \bibinfo {author} {\bibfnamefont {A.}~\bibnamefont
  {Kosowsky}},\ and\ \bibinfo {author} {\bibfnamefont {M.~S.}\ \bibnamefont
  {Turner}},\ }\href {https://doi.org/10.1103/PhysRevD.49.2837} {\bibfield
  {journal} {\bibinfo  {journal} {Phys. Rev. D}\ }\textbf {\bibinfo {volume}
  {49}},\ \bibinfo {pages} {2837} (\bibinfo {year} {1994})},\ \Eprint
  {https://arxiv.org/abs/astro-ph/9310044} {arXiv:astro-ph/9310044}
  \BibitemShut {NoStop}%
\bibitem [{\citenamefont {Espinosa}\ \emph {et~al.}(2010)\citenamefont
  {Espinosa}, \citenamefont {Konstandin}, \citenamefont {No},\ and\
  \citenamefont {Servant}}]{Espinosa:2010hh}%
  \BibitemOpen
  \bibfield  {author} {\bibinfo {author} {\bibfnamefont {J.~R.}\ \bibnamefont
  {Espinosa}}, \bibinfo {author} {\bibfnamefont {T.}~\bibnamefont
  {Konstandin}}, \bibinfo {author} {\bibfnamefont {J.~M.}\ \bibnamefont {No}},\
  and\ \bibinfo {author} {\bibfnamefont {G.}~\bibnamefont {Servant}},\ }\href
  {https://doi.org/10.1088/1475-7516/2010/06/028} {\bibfield  {journal}
  {\bibinfo  {journal} {JCAP}\ }\textbf {\bibinfo {volume} {2010}}\bibfield
  {number} {\bibinfo  {number} { (06)},\ \bibinfo {pages} {028}},\ }\Eprint
  {https://arxiv.org/abs/1004.4187} {arXiv:1004.4187 [hep-ph]} \BibitemShut
  {NoStop}%
\bibitem [{\citenamefont {Giese}\ \emph {et~al.}(2021)\citenamefont {Giese},
  \citenamefont {Konstandin}, \citenamefont {Schmitz},\ and\ \citenamefont
  {van~de Vis}}]{Giese:2020znk}%
  \BibitemOpen
  \bibfield  {author} {\bibinfo {author} {\bibfnamefont {F.}~\bibnamefont
  {Giese}}, \bibinfo {author} {\bibfnamefont {T.}~\bibnamefont {Konstandin}},
  \bibinfo {author} {\bibfnamefont {K.}~\bibnamefont {Schmitz}},\ and\ \bibinfo
  {author} {\bibfnamefont {J.}~\bibnamefont {van~de Vis}},\ }\href
  {https://doi.org/10.1088/1475-7516/2021/01/072} {\bibfield  {journal}
  {\bibinfo  {journal} {JCAP}\ }\textbf {\bibinfo {volume} {2021}}\bibfield
  {number} {\bibinfo  {number} { (01)},\ \bibinfo {pages} {072}},\ }\Eprint
  {https://arxiv.org/abs/2010.09744} {arXiv:2010.09744 [astro-ph.CO]}
  \BibitemShut {NoStop}%
\bibitem [{\citenamefont {Guo}\ \emph {et~al.}(2021)\citenamefont {Guo},
  \citenamefont {Sinha}, \citenamefont {Vagie},\ and\ \citenamefont
  {White}}]{Guo:2020grp}%
  \BibitemOpen
  \bibfield  {author} {\bibinfo {author} {\bibfnamefont {H.-K.}\ \bibnamefont
  {Guo}}, \bibinfo {author} {\bibfnamefont {K.}~\bibnamefont {Sinha}}, \bibinfo
  {author} {\bibfnamefont {D.}~\bibnamefont {Vagie}},\ and\ \bibinfo {author}
  {\bibfnamefont {G.}~\bibnamefont {White}},\ }\href
  {https://doi.org/10.1088/1475-7516/2021/01/001} {\bibfield  {journal}
  {\bibinfo  {journal} {JCAP}\ }\textbf {\bibinfo {volume} {2021}}\bibfield
  {number} {\bibinfo  {number} { (01)},\ \bibinfo {pages} {001}},\ }\Eprint
  {https://arxiv.org/abs/2007.08537} {arXiv:2007.08537 [hep-ph]} \BibitemShut
  {NoStop}%
\bibitem [{\citenamefont {Pen}\ and\ \citenamefont
  {Turok}(2016)}]{Pen:2015qta}%
  \BibitemOpen
  \bibfield  {author} {\bibinfo {author} {\bibfnamefont {U.-L.}\ \bibnamefont
  {Pen}}\ and\ \bibinfo {author} {\bibfnamefont {N.}~\bibnamefont {Turok}},\
  }\href {https://doi.org/10.1103/PhysRevLett.117.131301} {\bibfield  {journal}
  {\bibinfo  {journal} {Phys. Rev. Lett.}\ }\textbf {\bibinfo {volume} {117}},\
  \bibinfo {pages} {131301} (\bibinfo {year} {2016})},\ \Eprint
  {https://arxiv.org/abs/1510.02985} {arXiv:1510.02985 [astro-ph.CO]}
  \BibitemShut {NoStop}%
\bibitem [{\citenamefont {Ellis}\ \emph {et~al.}(2020)\citenamefont {Ellis},
  \citenamefont {Lewicki},\ and\ \citenamefont {No}}]{Ellis:2020awk}%
  \BibitemOpen
  \bibfield  {author} {\bibinfo {author} {\bibfnamefont {J.}~\bibnamefont
  {Ellis}}, \bibinfo {author} {\bibfnamefont {M.}~\bibnamefont {Lewicki}},\
  and\ \bibinfo {author} {\bibfnamefont {J.~M.}\ \bibnamefont {No}},\ }\href
  {https://doi.org/10.1088/1475-7516/2020/07/050} {\bibfield  {journal}
  {\bibinfo  {journal} {JCAP}\ }\textbf {\bibinfo {volume} {2020}}\bibfield
  {number} {\bibinfo  {number} { (07)},\ \bibinfo {pages} {050}},\ }\Eprint
  {https://arxiv.org/abs/2003.07360} {arXiv:2003.07360 [hep-ph]} \BibitemShut
  {NoStop}%
\bibitem [{\citenamefont {Kierzenka}\ and\ \citenamefont
  {Shampine}(2001)}]{Kierzenka:2001bvp}%
  \BibitemOpen
  \bibfield  {author} {\bibinfo {author} {\bibfnamefont {J.}~\bibnamefont
  {Kierzenka}}\ and\ \bibinfo {author} {\bibfnamefont {L.~F.}\ \bibnamefont
  {Shampine}},\ }\href {https://doi.org/10.1145/502800.502801} {\bibfield
  {journal} {\bibinfo  {journal} {ACM Trans. Math. Softw.}\ }\textbf {\bibinfo
  {volume} {27}},\ \bibinfo {pages} {299} (\bibinfo {year} {2001})}\BibitemShut
  {NoStop}%
\bibitem [{\citenamefont {Arkani-Hamed}\ \emph {et~al.}(2008)\citenamefont
  {Arkani-Hamed}, \citenamefont {Dubovsky}, \citenamefont {Senatore},\ and\
  \citenamefont {Villadoro}}]{Arkani-Hamed:2008mpk}%
  \BibitemOpen
  \bibfield  {author} {\bibinfo {author} {\bibfnamefont {N.}~\bibnamefont
  {Arkani-Hamed}}, \bibinfo {author} {\bibfnamefont {S.}~\bibnamefont
  {Dubovsky}}, \bibinfo {author} {\bibfnamefont {L.}~\bibnamefont {Senatore}},\
  and\ \bibinfo {author} {\bibfnamefont {G.}~\bibnamefont {Villadoro}},\ }\href
  {https://doi.org/10.1088/1126-6708/2008/03/075} {\bibfield  {journal}
  {\bibinfo  {journal} {JHEP}\ }\textbf {\bibinfo {volume} {2008}}\bibfield
  {number} {\bibinfo  {number} { (03)},\ \bibinfo {pages} {075}},\ }\Eprint
  {https://arxiv.org/abs/0801.2399} {arXiv:0801.2399 [hep-ph]} \BibitemShut
  {NoStop}%
\bibitem [{\citenamefont {Aad}\ \emph {et~al.}(2026)\citenamefont {Aad} \emph
  {et~al.}}]{ATLAS:2026pdi}%
  \BibitemOpen
  \bibfield  {author} {\bibinfo {author} {\bibfnamefont {G.}~\bibnamefont
  {Aad}} \emph {et~al.} (\bibinfo {collaboration} {ATLAS}),\ }\href@noop {}
  {\bibinfo {title} {{Combination of Higgs boson measurements at $\sqrt{s} =$
  13 TeV and their interpretations by the ATLAS experiment}}} (\bibinfo {year}
  {2026}),\ \Eprint {https://arxiv.org/abs/2608.07332} {arXiv:2608.07332
  [hep-ex]} \BibitemShut {NoStop}%
\bibitem [{\citenamefont {Grimus}\ \emph {et~al.}(2008)\citenamefont {Grimus},
  \citenamefont {Lavoura}, \citenamefont {Ogreid},\ and\ \citenamefont
  {Osland}}]{Grimus:2008nb}%
  \BibitemOpen
  \bibfield  {author} {\bibinfo {author} {\bibfnamefont {W.}~\bibnamefont
  {Grimus}}, \bibinfo {author} {\bibfnamefont {L.}~\bibnamefont {Lavoura}},
  \bibinfo {author} {\bibfnamefont {O.~M.}\ \bibnamefont {Ogreid}},\ and\
  \bibinfo {author} {\bibfnamefont {P.}~\bibnamefont {Osland}},\ }\href
  {https://doi.org/10.1016/j.nuclphysb.2008.04.019} {\bibfield  {journal}
  {\bibinfo  {journal} {Nucl. Phys. B}\ }\textbf {\bibinfo {volume} {801}},\
  \bibinfo {pages} {81} (\bibinfo {year} {2008})},\ \Eprint
  {https://arxiv.org/abs/0802.4353} {arXiv:0802.4353 [hep-ph]} \BibitemShut
  {NoStop}%
\bibitem [{\citenamefont {Peskin}\ and\ \citenamefont
  {Takeuchi}(1992)}]{Peskin:1991sw}%
  \BibitemOpen
  \bibfield  {author} {\bibinfo {author} {\bibfnamefont {M.~E.}\ \bibnamefont
  {Peskin}}\ and\ \bibinfo {author} {\bibfnamefont {T.}~\bibnamefont
  {Takeuchi}},\ }\href {https://doi.org/10.1103/PhysRevD.46.381} {\bibfield
  {journal} {\bibinfo  {journal} {Phys. Rev. D}\ }\textbf {\bibinfo {volume}
  {46}},\ \bibinfo {pages} {381} (\bibinfo {year} {1992})}\BibitemShut
  {NoStop}%
\bibitem [{\citenamefont {Takahashi}\ \emph {et~al.}(2026)\citenamefont
  {Takahashi} \emph {et~al.}}]{ParticleDataGroup:2026mpi}%
  \BibitemOpen
  \bibfield  {author} {\bibinfo {author} {\bibfnamefont {F.}~\bibnamefont
  {Takahashi}} \emph {et~al.} (\bibinfo {collaboration} {Particle Data
  Group}),\ }\href {https://doi.org/10.1142/s0217751x26300115} {\bibfield
  {journal} {\bibinfo  {journal} {Int. J. Mod. Phys. A}\ }\textbf {\bibinfo
  {volume} {41}},\ \bibinfo {pages} {2630011} (\bibinfo {year}
  {2026})}\BibitemShut {NoStop}%
\bibitem [{\citenamefont {de~Florian}\ \emph {et~al.}(2017)\citenamefont
  {de~Florian} \emph {et~al.}}]{LHCHiggsCrossSectionWorkingGroup:2016ypw}%
  \BibitemOpen
  \bibfield  {author} {\bibinfo {author} {\bibfnamefont {D.}~\bibnamefont
  {de~Florian}} \emph {et~al.} (\bibinfo {collaboration} {LHC Higgs Cross
  Section Working Group}),\ }\href {https://doi.org/10.23731/CYRM-2017-002}
  {\emph {\bibinfo {title} {{Handbook of LHC Higgs Cross Sections: 4.
  Deciphering the Nature of the Higgs Sector}}}},\ \bibinfo {series} {CERN
  Yellow Reports: Monographs}, Vol.~\bibinfo {volume} {2}\ (\bibinfo
  {publisher} {CERN},\ \bibinfo {year} {2017})\ \Eprint
  {https://arxiv.org/abs/1610.07922} {arXiv:1610.07922 [hep-ph]} \BibitemShut
  {NoStop}%
\bibitem [{\citenamefont {Hayrapetyan}\ \emph {et~al.}(2026)\citenamefont
  {Hayrapetyan} \emph {et~al.}}]{CMS:2026xbb}%
  \BibitemOpen
  \bibfield  {author} {\bibinfo {author} {\bibfnamefont {A.}~\bibnamefont
  {Hayrapetyan}} \emph {et~al.} (\bibinfo {collaboration} {CMS}),\ }\href
  {https://doi.org/10.1007/JHEP10(2026)006} {\bibfield  {journal} {\bibinfo
  {journal} {JHEP}\ }\textbf {\bibinfo {volume} {2026}}\bibfield  {number}
  {\bibinfo  {number} { (10)},\ \bibinfo {pages} {006}},\ }\Eprint
  {https://arxiv.org/abs/2605.26462} {arXiv:2605.26462 [hep-ex]} \BibitemShut
  {NoStop}%
\bibitem [{\citenamefont {Aaboud}\ \emph {et~al.}(2019)\citenamefont {Aaboud}
  \emph {et~al.}}]{ATLAS:2018ili}%
  \BibitemOpen
  \bibfield  {author} {\bibinfo {author} {\bibfnamefont {M.}~\bibnamefont
  {Aaboud}} \emph {et~al.} (\bibinfo {collaboration} {ATLAS}),\ }\href
  {https://doi.org/10.1007/JHEP05(2019)124} {\bibfield  {journal} {\bibinfo
  {journal} {JHEP}\ }\textbf {\bibinfo {volume} {2019}}\bibfield  {number}
  {\bibinfo  {number} { (05)},\ \bibinfo {pages} {124}},\ }\Eprint
  {https://arxiv.org/abs/1811.11028} {arXiv:1811.11028 [hep-ex]} \BibitemShut
  {NoStop}%
\end{thebibliography}%
\end{document}